\documentclass[onecolumn,sort&compress,numbers]{els-mrw} 

\usepackage{amsmath,amssymb,amsfonts,amsthm,makeidx,graphicx}
\usepackage{txfonts}
\usepackage{helvet}

\usepackage{pifont}
\newcommand{\boldcmark}{\ding{52}} 
\newcommand{\boldxmark}{\ding{56}} 

\definecolor{dimred}{rgb}{1.0, 0.6, 0.6}
\definecolor{olivegreen}{rgb}{0.42, 0.56, 0.14}

\usepackage{threeparttable}

\usepackage{graphicx}
\usepackage{epsfig}
\usepackage{longtable}
\usepackage{amsmath,amssymb}
\usepackage{hyperref}
\usepackage{wrapfig}
\usepackage{dsfont} 
\usepackage{multirow}   
\usepackage{color}
\usepackage{verbatim}
\usepackage{rotating}
\usepackage{subfig}
\usepackage{colortbl}
\usepackage[dvipsnames]{xcolor}
\usepackage{url}
\usepackage{bm}
\usepackage{slashed}
\usepackage{placeins}
\usepackage{makecell}
\usepackage{slashed}
\usepackage[normalem]{ulem}
\usepackage{hhline}
\usepackage{tikz}
\usepackage[mathscr]{eucal}  

\definecolor{lightgray}{gray}{0.93} 
\definecolor{headergray}{gray}{0.85}

\newcommand{\bt}{{b}_T}
\newcommand{\bts}{{b}_{*}}
\newcommand{\kt}{\mathbf{k}_T}
\newcommand{\pt}{\mathbf{p}_T}
\newcommand{\eps}{\epsilon}
\newcommand{\nn}{\nonumber}
\newcommand{\img}{i}
\newcommand{\df}{\mathrm{d}}
\newcommand{\xbj}{\ensuremath{x}}
\newcommand{\zh}{\ensuremath{z_{h}}}
\def\bfPhperp{{\bm P}_{hT}}
\def\Phperp{P_{hT}}
\def\bfkperp{{\bm k}_T}
\def\bfpperp{{\bm p}_T}

\newcommand{\tf}{\tilde{f}}
\newcommand\mubstar{\mu_{\bstarsc}}
\newcommand\bstarsc{b_*}
\newcommand\bmax{b_{max}}
\newcommand{\bsc}{b_T}

\begin{document}

\chapter{Transverse momentum dependent distributions: phenomenology }\label{chap1}

\author[1,2]{Alexei Prokudin}%

\address[1]{\orgname{Penn State University Berks}, \orgdiv{Division of Science}, \orgaddress{Reading, Pennsylvania 19610, USA}}
\address[2]{\orgname{Jefferson Lab}, \orgdiv{Theory Center}, \orgaddress{Virginia 23606, USA}}

\articletag{Encyclopedia of Nuclear Physics, Hadron Structure and High Energy QCD}

\maketitle

\begin{quote}
\quotehead{}
``We
finally constructed a theory -- I didn’t do it by myself; it was the
result of several of us put together. We constructed the right theory,
called Quantum Chromodynamics, which I named."
\source{-- Murray Gell-Mann~\cite{gellmann}}
\end{quote} 

\begin{quote}
\quotehead{}
``Quantum Chromodynamics is our most perfect physical theory."
\source{--- Frank Wilczek,  Ref.~\cite{Wilczek:1999id}}
\end{quote} 

\begin{abstract}[Abstract]
This chapter reviews the present status of the phenomenology of transverse momentum dependent parton distribution and fragmentation functions (TMD PDFs and FFs), emphasizing their role in uncovering the three-dimensional momentum structure of hadrons in Quantum Chromodynamics (QCD). We discuss the theoretical foundations of TMD factorization and evolution, and summarize phenomenological extractions from Semi-Inclusive Deep Inelastic Scattering (SIDIS), Drell-Yan, electroweak boson production, electron-positron annihilation, and proton-proton collisions. Particular attention is devoted to spin and azimuthal asymmetries, including the Sivers, Collins, Boer--Mulders, worm-gear, and pretzelosity effects, as well as the emerging phenomenology of gluon and nuclear TMDs. We also review recent advances in high-precision global QCD analyses, the interplay between perturbative and nonperturbative dynamics, and the growing role of lattice QCD, machine learning, existing and future experimental facilities. Together, these developments establish TMD phenomenology as a central framework for understanding the emergent multidimensional structure of hadronic matter.
\end{abstract}

\begin{BoxTypeA}[]{Key points}
\begin{itemize}
\item TMDs provide access to the three-dimensional momentum structure of hadrons and reveal how quarks and gluons generate observable nucleon properties such as spin and momentum.
\item Modern TMD phenomenology combines data from SIDIS, Drell--Yan, $e^+e^-$ annihilation, electroweak boson production, and proton-proton scattering within a unified QCD framework.
\item High-precision analyses now reach unprecedented  perturbative accuracy and include sophisticated TMD evolution and nonperturbative modeling.
\item Spin-dependent TMDs, such as the Sivers function, provide access to spin–orbit correlations and offer insight into the role of partonic orbital motion in nucleon structure. 
\item The predicted sign change of $T$-odd TMDs between SIDIS and Drell--Yan processes represents a fundamental test of QCD gauge-link structure and color interactions.
\item TMD studies are increasingly connected with collinear factorization, lattice QCD calculations, and multidimensional imaging approaches.
\item Existing and future experimental facilities such as the Electron-Ion Collider, RHIC, Jefferson Lab, COMPASS, BELLE II, and the LHC provide crucial data sets for the exploration of the structure of the nucleon.
\item Machine learning and AI-driven approaches are becoming important tools for global QCD analyses and multidimensional hadron tomography.
\end{itemize}
\end{BoxTypeA}

\begin{glossary}[Glossary]
\term{Quantum Chromodynamics (QCD)} is the fundamental quantum field theory describing the strong interaction.

\term{Nucleon tomography} is the multidimensional imaging of the internal structure of the nucleon through the distributions of quarks and gluons in momentum and/or position space.

\term{The three-dimensional (3D) momentum structure} of the nucleon describes the distribution of quarks and gluons inside the nucleon as functions of both their longitudinal momentum fraction $x$ and their intrinsic transverse momentum $\kt$, providing a multidimensional picture of partonic motion inside hadronic matter.

\term{Parton distribution functions (PDFs)} describe the distribution of quarks and gluons inside a hadron as a function of the longitudinal momentum fraction $x$ carried by the parton. They encode the one-dimensional momentum structure of hadrons and are fundamental nonperturbative inputs in QCD factorization.

\term{Fragmentation functions (FFs)} describe the formation of hadrons from quarks and gluons as a function of the longitudinal momentum fraction $z$ carried by the observed hadron. They encode the one-dimensional dynamics of hadronization.

\term{Transverse momentum dependent parton distribution functions (TMD PDFs)} are nonperturbative functions that describe the distribution of quarks and gluons inside a hadron, nucleon, or nucleus as a function of the longitudinal momentum fraction $x$ and the intrinsic transverse momentum $\kt$ of the parton. Similarly, 
\term{transverse momentum dependent fragmentation functions (TMD FFs)} describe the hadronization of quarks and gluons into final-state hadrons as a function of the hadron momentum fraction $z$ and transverse momentum. Collectively, TMD PDFs and TMD FFs are referred to as \term{transverse momentum dependent distributions (TMDs)}. In contrast to collinear distributions, TMDs encode the three-dimensional momentum structure of hadrons and provide access to nucleon tomography in momentum space.

\term{Unpolarized TMD PDF}, $f_1$, describes an unpolarized quark inside an unpolarized  spin-$1/2$ hadron. 

\term{Helicity TMD PDF}, $g_{1}$,   describes a longitudinally polarized quark inside a longitudinally polarized  spin-$1/2$ hadron. 

\term{Transversity TMD PDF},  $h_1$, describes a transversely polarized quark inside a transversely polarized  spin-$1/2$ hadron.

\term{Sivers function}, $f_{1T}^{\perp}$, is a TMD PDF that describes the distribution of unpolarized quarks in a transversely polarized target. Non zero Sivers function induces dipole deformation in the 3D tomographic picture of the nucleon. It is predicted to change sign from SIDIS to DY process.

\term{``Worm-gear" functions}, $g_{1T}^\perp$, is a TMD PDF that describes longitudinally polarized quarks in a transversely polarized hadron, and vice versa, $h_{1L}^\perp$, that describes transversely polarized quarks in a longitudinally polarized hadron. The name stems from mixing longitudinal and transverse polarizations.

\term{Boer-Mulders function} , $h_1^\perp$, is a TMD PDF that   describes a transversely polarized quark in an unpolarized spin-$1/2$ hadron.
Like the Sivers function $f_{1T}^\perp$, it is time-reversal odd and predicted to change sign between DY and SIDIS

\term{``Pretzelosity'' function}, $h_{1T}^\perp$, is a TMD PDF that contributes, together with the transversity distribution $h_1$, to the distribution of transversely polarized quarks inside a transversely polarized spin-$1/2$ hadron. The name originates from the characteristic quadrupole deformation generated by this function, whose shape resembles that of a pretzel.

\term{Unpolarized TMD FF}, $D_1$, describes fragmentation of an unpolarized quark into an unpolarized or spin-0 hadron, such as the pion.

\term{Collins function}, $H_1^{\perp}$, is a TMD FF that describes fragmentation of a transversely polarized quark into  an unpolarized or spin-0 hadron, such as the pion.

 \term{Drell-Yan process (DY)} occurs in high energy hadron–hadron scattering. It takes place when a quark of one hadron and an antiquark of another hadron annihilate, creating a virtual photon or $Z$ boson which then decays into a pair of oppositely-charged leptons.

\term{Semi-inclusive deep inelastic scattering (SIDIS)} is a 
process in which a high-energy lepton scatters off a hadron 
or nucleus, and both the scattered lepton and at least one 
identified hadron in the final state are detected, while the 
measurement remains inclusive over the rest of the hadronic 
final state.

\term{Semi-Inclusive $e^+e^-$ annihilation (SIA)} a process of annihilation of high-energy oppositely charged leptons, i.e. $e^+e^-$, and detection of a hadron pair in the opposite hemispheres, which is a particular two-hadron channel relevant to TMD phenomenology.

\end{glossary}

\begin{glossary}[Nomenclature]
\begin{tabular}{@{}lp{34pc}@{}}
QCD & Quantum Chromodynamics\\
PDF & Parton distribution function \\
FF & Fragmentation function\\
TMDs & Transverse momentum dependent distribution and fragmentation functions\\
TMD factorization & Transverse momentum dependent factorization\\
TMD PDF & Transverse momentum dependent parton distribution function \\
TMD FF & Transverse momentum dependent fragmentation function\\
DY & Drell-Yan process \\
SIDIS & Semi-Inclusive Deep Inelastic Scattering \\
SIA & Semi-Inclusive $e^+e^-$ annihilation\\
GPD & Generalized parton distribution\\
CSS & Collins-Soper-Sterman (formalism)\\
CS kernel & Collins-Soper (evolution) kernel\\
OPE & Operator product expansion\\
RG & Renormalization group\\
GPM & Generalized Parton Model\\
LL, NLL, NNLL, N$^3$LL, N$^4$LL & Leading, next-to-leading, next-to-next-to-leading, next-to-next-to-next-to-leading, next-to-next-to-next-to-next-to-leading logarithmic accuracy (resummation)\\
LO, NLO, NNLO, N$^3$LO & Leading, next-to-leading, next-to-next-to-leading, next-to-next-to-next-to-leading order (fixed-order perturbative accuracy)\\
nTMD & Nuclear transverse momentum dependent distribution\\
TMM & Transverse momentum moment
\end{tabular}
\end{glossary}

\section{Introduction}
\label{sec:phenoTMDs_intro}
Our understanding of the internal structure of the particles composing the visible Universe relies on studies of high-energy scattering processes in which the object under investigation, a proton, neutron, or nucleus, may either remain intact or be broken apart. Factorization theorems established in QCD allow measured cross sections to be expressed as convolutions of perturbatively calculable hard-scattering coefficients with nonperturbative functions that encode hadron structure, such as collinear parton distribution and fragmentation functions (PDFs and FFs), transverse momentum dependent parton distribution and fragmentation functions (TMD PDFs and FFs), generalized parton distributions (GPDs), and related correlation functions. The phenomenological extraction of these quantities requires solving a highly nontrivial inverse problem. 

In this context, TMD phenomenology occupies a unique role because it provides access to the three-dimensional momentum structure of the nucleon, offering insight into how confined quarks and gluons move inside hadrons and collectively generate their observable properties, such as spin and momentum. It is widely understood that this three-dimensional structure is an emergent phenomenon of QCD, whose properties are far more intricate than those of the elementary degrees of freedom of the theory itself: gluons, massless spin-one gauge bosons, and quarks, massive spin-one-half fermions. TMD phenomenology is central to assessing theoretical concepts related to transverse momentum dependent parton distribution and fragmentation functions (collectively called TMDs), including the validity of QCD factorization, the transition between perturbative and nonperturbative regimes, and, ultimately, the interpretation of current experimental data as well as the formulation of reliable predictions for future measurements.

The phenomenology of TMDs is primarily driven by three cornerstone processes: Semi-Inclusive Deep Inelastic Scattering (SIDIS), Drell--Yan (DY) lepton-pair production, and electron-positron annihilation into hadron pairs. These processes provide complementary and often unique access to the multidimensional dynamics of quarks and gluons inside hadrons. In SIDIS, a lepton scatters off a nucleon through the exchange of a highly virtual photon, while one or more hadrons are detected in the final state. The transverse momentum and angular distributions of the produced hadrons allow access to TMD PDFs and FFs, making SIDIS the primary process for studying spin-orbit correlations and momentum-space tomography of the nucleon. Measurements of azimuthal asymmetries in SIDIS have provided evidence for phenomena such as the Sivers, Collins, Boer--Mulders, worm-gear, and pretzelosity effects.
The Drell-Yan process probes TMD PDFs through the production of a lepton pair in hadron-hadron collisions. In this case, the transverse momentum and angular distribution of the virtual photon or weak boson are sensitive to the intrinsic transverse motion of partons in the colliding hadrons. Drell--Yan measurements play a fundamental role in testing the universality properties of TMDs, including the predicted sign reversal of time-reversal-odd distributions such as the Sivers and Boer--Mulders functions between SIDIS and Drell--Yan processes. Electron-positron annihilation into hadron pairs provides clean access to TMD fragmentation functions, since no hadrons appear in the initial state. In particular, measurements of azimuthal correlations between nearly back-to-back hadrons allow precise extraction of the Collins fragmentation function and therefore provide essential input for the determination of the transversity distribution in global analyses.

The applicability of TMD factorization depends on the scattering process and its color structure~\cite{Collins:2011zzd}. While TMD factorization is established for SIDIS, Drell–Yan lepton-pair production, and nearly back-to-back hadron production in electron–positron annihilation, its extension to more general hadron–hadron scattering processes is nontrivial. In particular, color entanglement can lead to the breakdown~\cite{Collins:2007nk,Rogers:2010dm} of standard TMD factorization in processes involving colored final states. Complementary information on spin-dependent partonic correlations can nevertheless be obtained from such reactions using collinear twist-3 factorization~\cite{Qiu:1991pp,Qiu:1991wg} and phenomenological approaches.

The relevance of intrinsic transverse motion of partons confined within hadrons was already emphasized in the 1970s by Feynman, Field, and Fox~\cite{Feynman:1977yr,Feynman:1978dt}. They argued that the transverse momentum of lepton pairs produced in Drell-Yan reactions may originate either from the nonvanishing {\em intrinsic} transverse momentum of partons (a nonperturbative source) or from perturbative gluon radiation emitted by active partons. Azimuthal asymmetries in unpolarized Drell-Yan  and Semi-Inclusive 
Deep Inelastic Scattering play an important role in testing the perturbative and 
non-perturbative aspects of strong interactions, as it was recognized in the early work by 
Georgi and Politzer~\cite{Georgi:1977tv}, Mendez~\cite{Mendez:1978zx}, and Kane, Pumplin, and 
Repko~\cite{Kane:1978nd}.
Cahn~\cite{Cahn:1978se,Cahn:1989yf} demonstrated that intrinsic transverse motion of quarks can produce a characteristic $\cos\phi_h$ modulation in unpolarized SIDIS, where $\phi_h$ denotes the azimuthal angle between the hadron production plane and the lepton scattering plane. This so-called ``Cahn effect'' 
constitutes a subleading contribution in the TMD expansion.
These early insights laid the groundwork for intuitive approaches such as the Generalized Parton Model, 
developed extensively by the Torino-Cagliari group in their studies of spin asymmetries in hadronic collisions~\cite{Anselmino:1994tv,Anselmino:1999pw,Boglione:1999dq,Anselmino:2004nk}, as well as for the more rigorous QCD factorization framework established by Collins, Soper, and Sterman (CSS)~\cite{Collins:1981uk,Collins:1984kg, Collins:2011zzd}. Contemporary formulations of TMD factorization with well-defined operator structures are extensively discussed in the literature, see e.q. TMD handbook~\cite{Boussarie:2023izj}.

A systematic formulation of SIDIS cross sections in terms of TMDs emerged in the mid-1990s. Kotzinian~\cite{Kotzinian:1994dv}, followed by Mulders and Tangerman~\cite{Tangerman:1995hw} and Boer and Mulders~\cite{Boer:1997nt}, expressed both polarized and unpolarized SIDIS observables in terms of structure functions that, at tree level, can be written as convolutions of TMD distributions and fragmentation functions. TMD factorization for this process was pioneered by Meng, Olness, and Soper  in Refs.~\cite{Meng:1991da,Meng:1995yn} and subsequent proofs for SIDIS including polarizated SIDIS  were given by Ji, Ma, and Yuan in Ref.~\cite{Ji:2004wu, Ji:2004xq}. For a modern treatment of SIDIS see Bacchetta {\em et al.}~\cite{Bacchetta:2006tn}.
Analogous parametrizations for polarized Drell-Yan processes were developed by Mulders and Tangerman~\cite{Tangerman:1994eh} and later completed by Arnold, Metz, and Schlegel~\cite{Arnold:2008kf}. In addition, Boer, Jakob, and Mulders~\cite{Boer:1997mf} analyzed spin-dependent effects in hadron production in $e^+e^-$ annihilation, with further developments by Pitonyak, Schlegel, and Metz~\cite{Pitonyak:2013dsu}.

In parallel, an alternative description of spin asymmetries in terms of multi-parton correlations, commonly referred to as twist-3 functions, was proposed for processes characterized by a single hard scale by Efremov and Teryaev and later developed by Qiu and Sterman. A prominent example is the Efremov-Teryaev-Qiu-Sterman matrix element~\cite{Efremov:1981sh,Efremov:1983eb,Qiu:1991pp,Qiu:1998ia}.
Although such twist-3 contributions are suppressed in unpolarized cross sections, they can play a dominant role in spin-dependent observables and constitute essential ingredients of collinear factorization approaches proven by Qiu and Sterman~\cite{Qiu:1991pp,Qiu:1991wg}. It was later established by Ji, Qiu and Vogelsang that the TMD and twist-3 frameworks are closely connected~\cite{Ji:2006ub}. A first phenomenological analysis demonstrating their common origin in transverse single-spin asymmetries across different processes was presented by Cammarota {\em et al.} in Ref.~\cite{Cammarota:2020qcw}, with a more recent update given by Gamberg {\em et al.} in Ref.~\cite{Gamberg:2022kdb}. The analysis by Vladimirov, Portela and Rodini~\cite{Vladimirov:2025qrh} combines observables described by collinear and transverse momentum dependent factorization theorems and provides the quantitative evidence for quark-gluon-quark correlations within the proton.

Two key TMD functions encoding correlations between spin and transverse momentum were introduced in the 1990s by Sivers~\cite{Sivers:1989cc,Sivers:1990fh} and Collins~\cite{Collins:1992kk}. To explain the large left-right single-spin asymmetries observed in pion production in hadronic collisions, Sivers proposed that such effects could arise at leading power from an asymmetric distribution of unpolarized quarks inside a transversely polarized nucleon, induced by intrinsic transverse motion, the so-called ``Sivers effect''.
This idea led to the introduction of the Sivers function, $f_{1T}^\perp$, which describes the number density of unpolarized partons in a transversely polarized nucleon.

Initially, this mechanism was questioned~\cite{Collins:1992kk} by Collins due to apparent conflicts with time-reversal invariance. However, explicit calculations by Brodsky, Hwang, and Schmidt demonstrated that initial-state interactions in Drell-Yan~\cite{Brodsky:2002rv,Brodsky:2013oya} and final-state interactions in SIDIS~\cite{Brodsky:2002cx}, arising from gluon exchanges between the struck quark and the nucleon remnant, can generate leading-power transverse spin asymmetries. The conceptual understanding was further refined by Collins~\cite{Collins:2002kn}, who showed that when gauge links are properly included in the definition of TMDs, the Sivers function is compatible with time-reversal symmetry but exhibits a process-dependent sign change between SIDIS and Drell-Yan reactions.

A complementary mechanism was proposed by Collins, based on spin-dependent fragmentation of transversely polarized quarks into unpolarized hadrons~\cite{Collins:1992kk}.
This mechanism involves the Collins fragmentation function, $H_1^\perp$, which produces a characteristic azimuthal modulation known as the ``Collins effect''.

The definition of TMDs is gauge invariant and is rooted in QCD factorization theorems, see TMD handbook~\cite{Boussarie:2023izj} for a detailed discussion. A generic unpolarized TMD parton distribution $f(x,k_T)$ in the transverse-momentum ${k_T}$-space is connected to its counterpart $\tilde f(x,b_T)$ in configuration ${b_T}$-space through an inverse Fourier transform. The Fourier-conjugate variable $b_T$ represents the transverse separation entering the TMD correlation function. It should not be confused with the transverse impact parameter appearing in the spatial interpretation of generalized parton distributions, which describes the position of a parton relative to the transverse center of momentum of the hadron.

The extraction of TMDs constitutes an inverse problem in which the measured observables constrain convolutions of several nonperturbative functions rather than individual distributions.  Reliable uncertainty quantification requires consideration of experimental uncertainties, correlations among the extracted functions, parametrization dependence, perturbative truncation, and power corrections. Combined analyses of complementary processes, together with theoretical constraints and lattice-QCD information, are essential for reducing these ambiguities.

From a theoretical perspective, TMDs are most naturally formulated and analyzed in $b_T$-space, for example in the context of operator definitions and evolution equations for $\tilde f(x,{b_T})$. In contrast, experimental observables are measured in momentum space. Quantities such as cross sections are expressed in terms of structure functions that encode the dynamics of confined partons and, within the TMD framework, take the form of convolutions. In momentum space, these convolutions involve integrations over unobserved partonic transverse momenta, whereas in configuration space they reduce to simple products of TMDs in $b_T$-space~\cite{Boer:2011xd}. Consequently, measured cross sections do not provide direct access to individual TMDs, and their extraction requires global QCD analyses that inevitably introduce model assumptions and potential shape biases in the parametrizations.

In this Chapter we survey phenomenological studies of TMDs, including both theoretical predictions and extractions from data. We consider processes such as SIDIS, Drell-Yan scattering, weak gauge boson production, $e^+e^-$ annihilation into hadron pairs, and proton-proton collisions, together with their associated azimuthal and spin-dependent modulations at leading power. For additional topics, we refer the reader to TMD handbook~\cite{Boussarie:2023izj}  for a discussion  of theory, factorization, and evolution of TMDs. A useful review of TMD factorization is found  in Ref.~\cite{Collins:2011zzd}.
A comprehensive review of parton fragmentation functions can be found in Ref.~\cite{Metz:2016swz}. The three-dimensional structure of the nucleon is summarized in a topical issue of the European Physical Journal A~\cite{EPJA,Boglione:2015zyc}.  
Reviews of transverse single-spin asymmetries in proton-proton scattering, transverse-spin phenomenology, and experimental studies of TMDs can be found in Refs.~\cite{Aschenauer:2015ndk,Boglione:2015zyc,Avakian:2016rst}.

\section{Transverse momentum dependent distributions}

We will limit our discussion to the leading-twist quark distributions of a spin-$1/2$ hadron, such as the proton or neutron, since these distributions are presently among the best understood theoretically, experimentally, and phenomenologically. 
Transverse Momentum Dependent parton distributions are defined as gauge-invariant QCD correlation functions~\cite{Ralston:1979ys,Tangerman:1994eh,Boer:1997nt,Mulders:1995dh,Bacchetta:2004jz, Anselmino:2005sh, DAlesio:2007bjf, Anselmino:2011ch} and therefore satisfy the fundamental symmetries of QCD, including Lorentz invariance, parity ($P$), charge conjugation ($C$), time reversal ($T$), and hermiticity. The presence of process-dependent gauge links, however, leads to a distinction between naive $T$-even and naive $T$-odd TMDs~\cite{Mulders:1995dh,Boer:1997nt,Collins:2002kn,Belitsky:2002sm,Boussarie:2023izj}. The latter, such as the Sivers and Boer-Mulders functions, do not violate time-reversal invariance, rather, they originate from the process-dependent initial- and final-state interactions encoded in the Wilson lines. In conventions of TMD handbook~\cite{Boussarie:2023izj} one has:
\begin{align} 
 f_{i/p_S}^{[\gamma^+]}(x,\kt,\mu,\zeta) &
 = f_1(x,k_T^2) - \frac{\eps_T^{\rho\sigma} k_{T\rho} S_{T\sigma}}{M} \kappa  \, f_{1T}^\perp(x,k_T^2)
\,,\nn\\
 f_{i/p_S}^{[\gamma^+\gamma_5]}(x,\kt,\mu,\zeta) &
 = S_L \, g_{1}(x,k_T^2)
 - \frac{k_T \cdot S_T}{M} g_{1T}^\perp(x,k_T^2)
\,,\label{eq:tmd_decomposition}\\ 
 f_{i/p_S}^{[\img \sigma^{\alpha+}\gamma_5]}(x,\kt,\mu,\zeta) &
 = S_T^\alpha h_1(x,k_T^2)
 + \frac{S_L k_T^\alpha}{M} h_{1L}^\perp(x,k_T^2)
 - \frac{\kt^2}{M^2} \biggl(\frac12 g_T^{\alpha\rho} + \frac{k_T^\alpha k_T^\rho}{\kt^2}\biggr) S_{T\,\rho} h_{1T}^\perp(x,k_T^2)
 - \frac{\eps_T^{\alpha\rho} k_{T\rho}}{M} \kappa\,  h_1^\perp(x,k_T^2)
\,.\nn
\end{align}

\begin{figure*}[hb]
 \centering
  \includegraphics[width=0.5\textwidth]{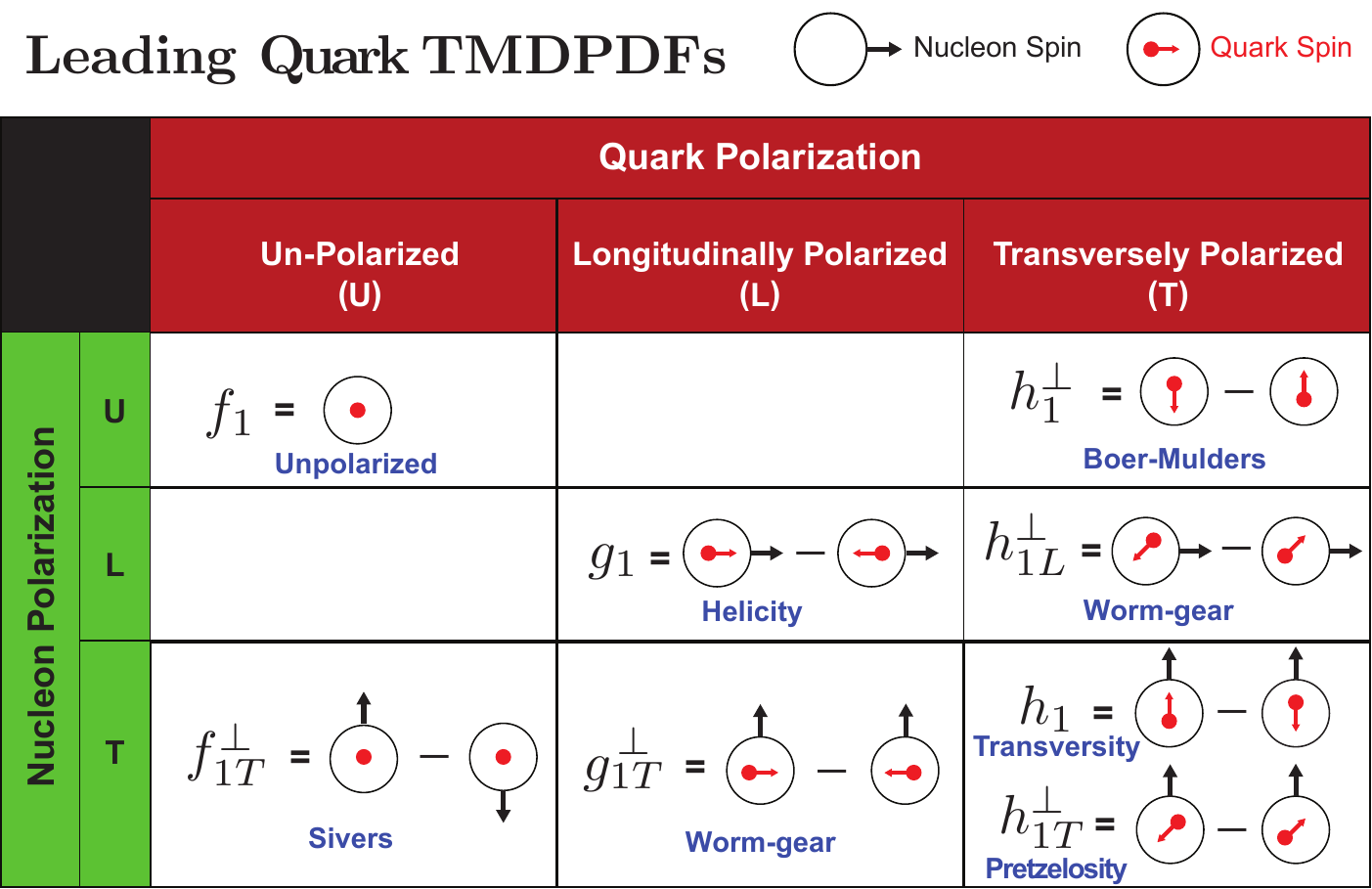}
 \caption{Leading power quark parton distribution functions for the proton or a spin-$1/2$ hadron. The plot is from TMD handbook~\cite{Boussarie:2023izj}}
 \label{fig:qTMDPDFsLP2}
\end{figure*}

Here $x$ is the collinear momentum fraction carried by the quark, $\kt$ is the transverse momentum of the quark, a two-dimensional vector $(k_{x},k_{y})$, and $\mu$ is the ultraviolet renormalization scale and $\zeta$ the rapidity scale, with dimension of energy squared, see i.e. Ref.~\cite{Boussarie:2023izj}, and $M$ denotes the nucleon mass. The variable $\kappa = + 1$ for Drell-Yan and $\kappa = - 1$ for SIDIS is chosen to explicitly indicate the sign change of Sivers functions, $f_{1T}^\perp$, and Boer-Mulders functions, $h_1^\perp$. Standard notations~\cite{Boussarie:2023izj} are used for Dirac structures, $\gamma^+$, $\gamma^+\gamma_5$, and $\img \sigma^{\alpha+}\gamma_5$, that correspond to unpolarized, longitudinally polarized and transversely polarized quarks in the nucleon with spin vector $S^\mu  = (0,{\bf S}_T, S_L)$ in the hadron rest frame, and transverse tensors $g_T^{\alpha\beta}$ and $\eps_T^{\rho\sigma}$. For brevity we  suppressed $\mu$ and $\zeta$ arguments in the functions on the right hand side of Eqs.~\eqref{eq:tmd_decomposition}.

An important classification of TMDs is according to their chirality. The distributions $f_1$, $g_1$, $g_{1T}^{\perp}$, and the Sivers function $f_{1T}^{\perp}$ are \emph{chiral-even}, whereas the transversity distribution $h_1$, the Boer--Mulders function $h_1^{\perp}$, the pretzelosity distribution $h_{1T}^{\perp}$, and the worm-gear function $h_{1L}^{\perp}$ are \emph{chiral-odd}~\cite{Mulders:1995dh,Boer:1997nt,Boussarie:2023izj}. Chirality is conserved in the hard scattering of massless quarks within perturbative QCD, implying that chiral-odd distributions cannot contribute to physical observables by themselves. Instead, they must always be accompanied by another chiral-odd object. For example, in SIDIS the transversity and Boer-Mulders distributions appear in combination with the chiral-odd Collins fragmentation function, while in the Drell-Yan process the Boer-Mulders function contributes through the product of two chiral-odd TMD PDFs. This selection rule has important consequences for the choice of processes suitable for extracting individual TMDs and explains why chiral-odd distributions are generally less well constrained experimentally than their chiral-even counterparts.

One can see that there are eight leading twist functions~\cite{Ralston:1979ys,Tangerman:1994eh,Boer:1997nt,Mulders:1995dh,Bacchetta:2006tn} present in Eq.~\ref{eq:tmd_decomposition}, three of those have corresponding collinear counterparts: unpolarized TMD PDF, $f_1$, that  describes an unpolarized quark inside an unpolarized hadron, 
helicity TMD PDF, $g_{1}$,  which describes a longitudinally polarized quark inside a longitudinally polarized hadron, transversity TMD PDF,  $h_1$,  which describes a transversely polarized quark inside a transversely polarized hadron.

The remaining five TMD PDFs arise when measuring transverse momenta and have no collinear counterpart: Sivers function~\cite{Sivers:1989cc}, $f_{1T}^\perp$,    which describes an unpolarized quark inside a transversely polarized hadron, ``worm-gear" TMD functions, $g_{1T}^\perp$, that  describes longitudinally polarized quarks in a transversely polarized hadron, and vice versa, $h_{1L}^\perp$, that describes transversely polarized quarks in a longitudinally polarized hadron\cite{Tangerman:1994eh,Kotzinian:1995cz}, Boer-Mulders functions~\cite{Boer:1997nt}, $h_1^\perp$  which describes a transversely polarized quark in an unpolarized hadron.
Like the Sivers function $f_{1T}^\perp$, it is time-reversal odd and predicted to change sign between DY and SIDIS, the last one is the ``pretzelosity" function, $h_{1T}^\perp$,  which contributes to the distribution of a transversely polarized quark in a transversely polarized hadron~\cite{Mulders:1995dh}, in addition to the transversity $h_1$. These TMD functions are also presented in the table in Fig.~\ref{fig:qTMDPDFsLP2}.

In the same fashion, transverse momentum dependent fragmentation functions can be defined, here we will consider production of spin-0 hadrons, pions or Kaons, and two TMD FF will be considered: unpolarized TMD FF, also denoted as $D_1(z,p_T^2)$, that describes fragmentation of an unpolarized quark and 
Collins function, also denoted as $H_1^{\perp}(z,p_T^2)$,  that describe fragmentation of a transversely polarized quark into an unpolarized or spin-0 hadron, such as the pion. The variables $z$ and $p_T$ used for fragmentation process are analogous to those used for TMD PDFs, see TMD handbook~\cite{Boussarie:2023izj}.

\subsection{TMDs their relation to the three-dimensional structure and nucleon tomography}

As mentioned in the Introduction, TMDs allow one to explore the three-dimensional structure of the nucleon in momentum space and provide access to nucleon tomography.

Examining Eq.~(\ref{eq:tmd_decomposition}), one can see that TMDs depend on three momentum variables associated with the active quark: the longitudinal momentum fraction $x$ and the two transverse momentum components encoded in $\kt=(k_x,k_y)$. In contrast, the relatively well-known collinear parton distribution functions (PDFs) depend only on the longitudinal momentum fraction $x$, and therefore provide access to one-dimensional structure of the nucleon. The  multidimensional dependence gives rise to the notion of a three-dimensional momentum-space structure of the nucleon. This description is naturally formulated in a light-front framework and should be distinguished from a three-dimensional momentum distribution in the nucleon rest frame. 

The transverse-momentum dependence of TMDs reflects an interplay between perturbative parton radiation and nonperturbative dynamics associated with hadron structure. In particular, the low-$k_T$, or equivalently large-$b_T$, region provides information on long-distance QCD dynamics. 
Therefore, TMDs provide unique insight into the nonperturbative dynamics of confinement and the internal intrinsic motion of quarks and gluons inside hadrons.

In the parton-model interpretation, TMDs describe momentum-space densities and correlations
between the transverse motion of partons and their spin, as well as the spin of the parent nucleon, and
allow for tomographic imaging of the nucleon. In QCD, however, TMDs are renormalized, gauge-invariant correlation functions that depend on ultraviolet and rapidity scales. Their interpretation as probability densities should therefore be understood with appropriate qualifications.

Nucleon tomography refers to the study of two-dimensional momentum-space slices of the nucleon at fixed values of the longitudinal momentum fraction $x$. By examining the transverse momentum distributions of quarks and gluons for different values of $x$, one obtains a tomographic picture of the internal motion of partons inside the nucleon.

The TMDs appearing in Eq.~(\ref{eq:tmd_decomposition}) generate different types of tomographic momentum-space distributions of quarks inside the nucleon, including axially symmetric distributions, dipole deformations, and quadrupole deformations of the quark densities.

\begin{figure}[h]
\centering
\includegraphics[width=0.54
\textwidth]
{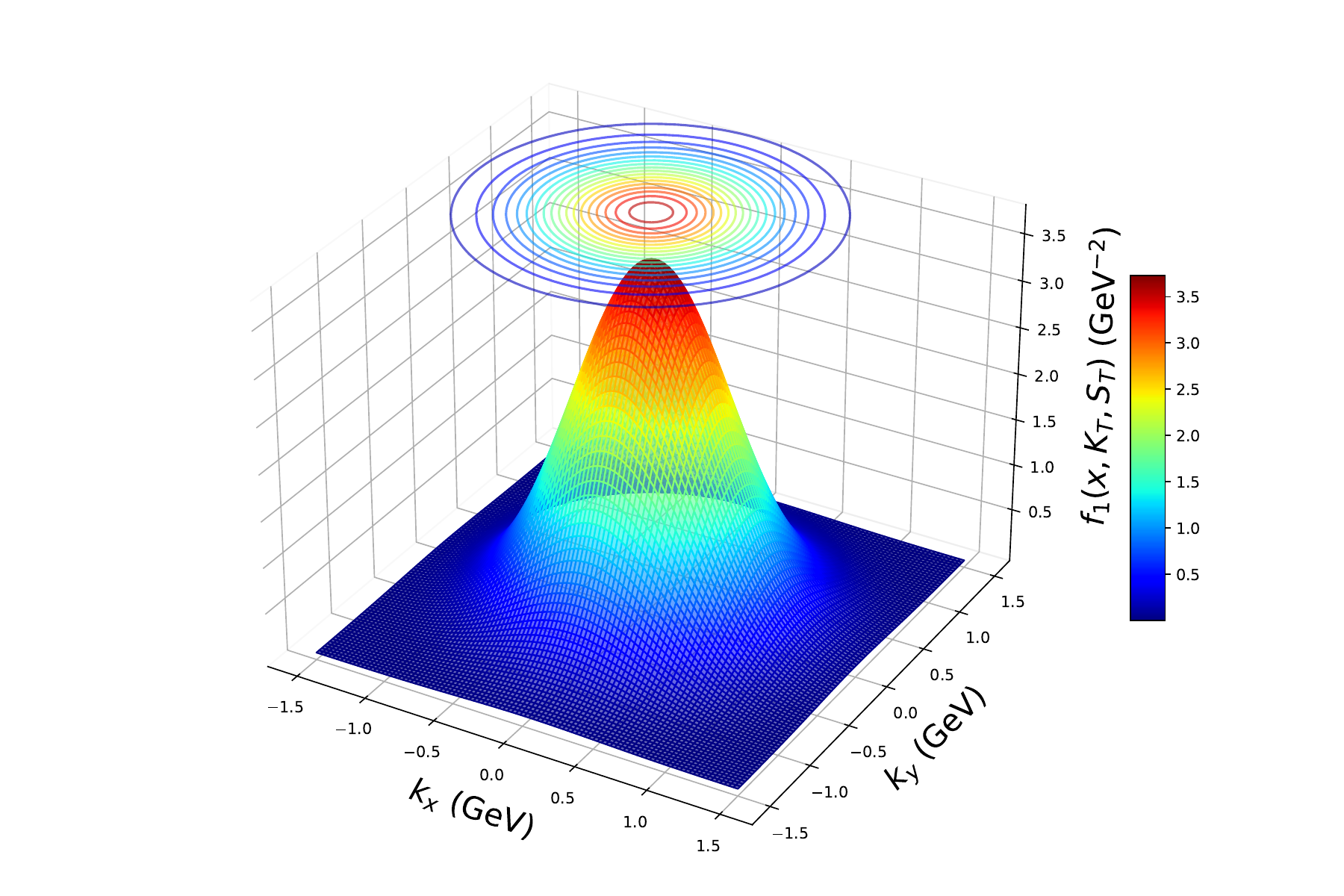}
\hskip -1.6cm
\includegraphics[width=0.54
\textwidth]
{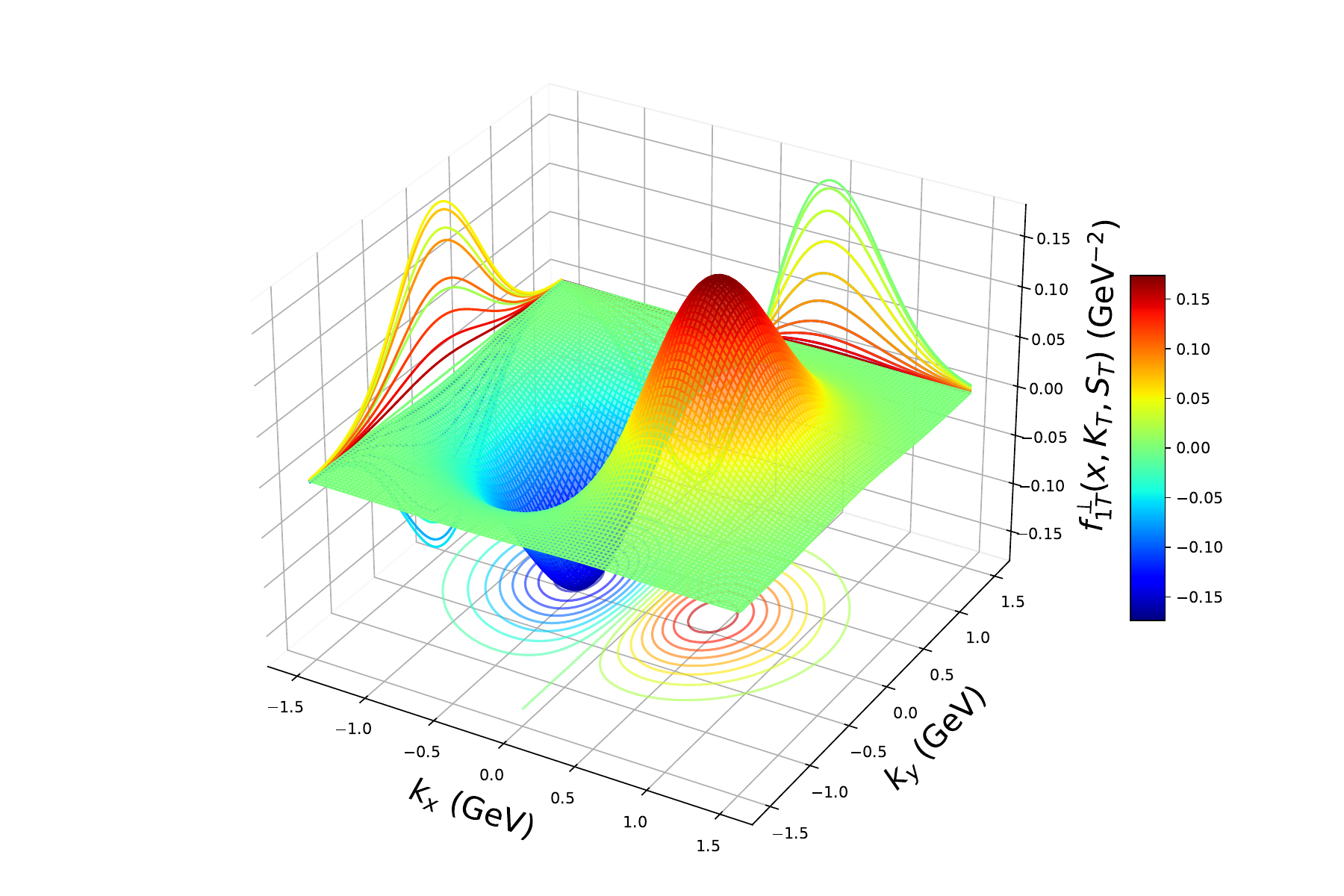}
\caption{\small
{\bf Left panel:} The symmetric density in the transverse-momentum plane of an unpolarized up quark with momentum fraction $x = 0.1$ inside an unpolarized proton. {\bf Right panel:} Dipole contribution to the transverse momentum distribution of unpolarized up quarks in a transversely polarized proton, generated by the Sivers function. In addition to the tomographic slice, 3D profiles are also presented. The plots are based on the results of the global QCD analysis from Ref.~\cite{Cammarota:2020qcw}.
\label{f:f1_new}}
\end{figure}

To present an example of the distortion effect on the unpolarized quarks driven by the hadron polarization, we introduce the momentum space quark density function encoded in the first line of Eq.~(\ref{eq:tmd_decomposition})
\begin{eqnarray}
\rho_{i/p_s}(x,\kt,{\bf S}_T;\mu,\zeta)=f_{1}(x,k_T^2;\mu,\zeta)-\frac{k_{x}}{M} \kappa f_{1T}^\perp(x,k_T^2;\mu,\zeta),
\label{eq:tomography}
\end{eqnarray}
This function reflects the TMD density of unpolarized quark $q$ in the spin-$1/2$ hadron totally polarized in $\hat y$-direction, ${\bf S}_T = (S_x, S_y)$, where $S_x =0$, $S_y =1$.
Examples of the axially symmetric density, $f_1$, generated by the unpolarized TMD PDF  and the dipole-deformed density,  $(-k_x/ M) \kappa f_{1T}^\perp$, generated by the Sivers function  for a transversely polarized proton are shown in Fig.~\ref{f:f1_new}. The densities correspond to the $u$-quark distribution at $x=0.1$ and are based on the results of the global QCD analysis from Ref.~\cite{Cammarota:2020qcw}.

\begin{figure}[htb]
\begin{center}
\includegraphics[width=0.31\textwidth]{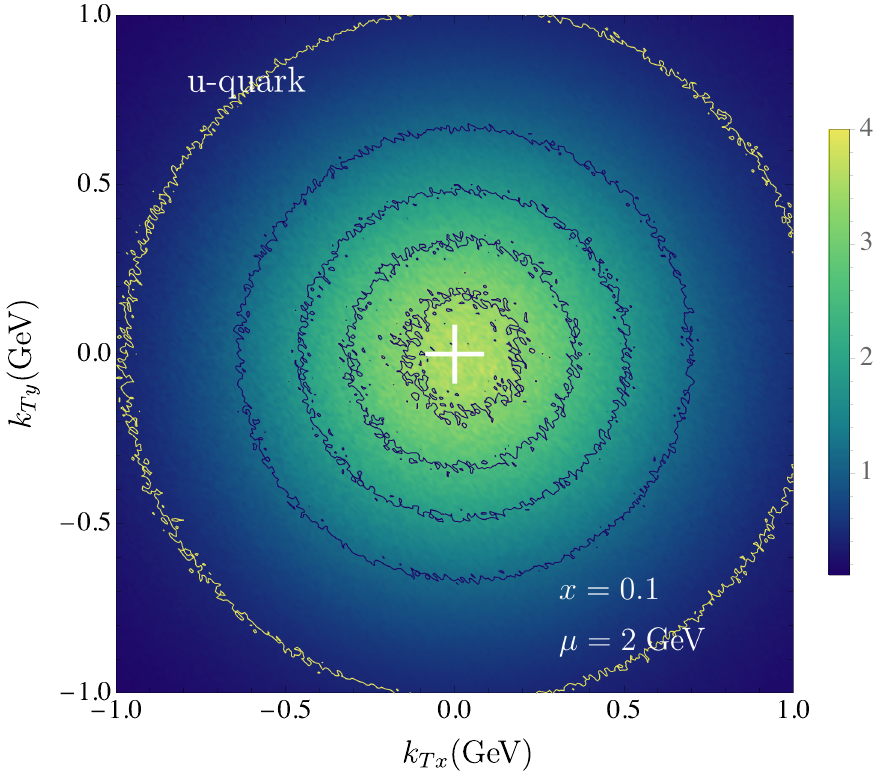}
\includegraphics[width=0.34\textwidth]{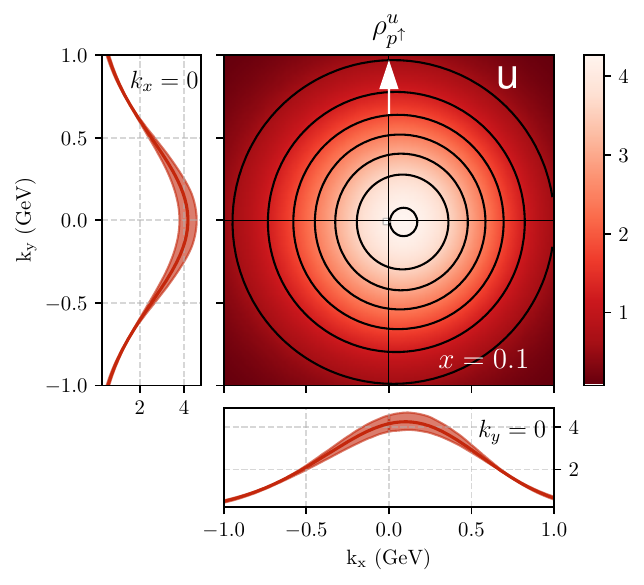}
\includegraphics[width=0.3\textwidth]{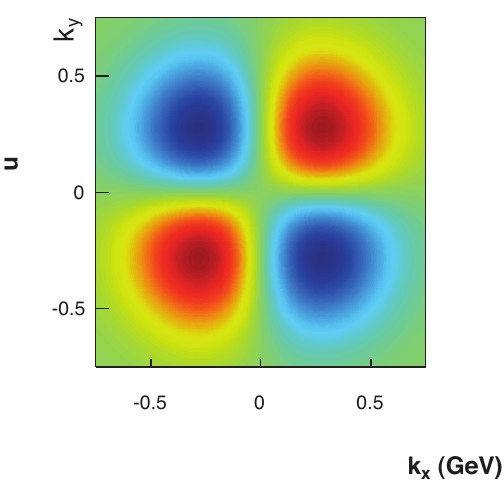}
\end{center}
\caption{\label{fig:tomography} {\bf Left panel}: Tomographic scan of the nucleon via the momentum space quark density  defined in Eq.~(\ref{eq:tomography}) at $x=0.1$ and $\mu=2$ GeV and $\zeta=4$ GeV$^2$. The variation of color in the plot is due to variation of replicas and  illustrates the uncertainty of the extraction. The nucleon polarization vector is along $\hat y$-direction.  White cross indicates the position of the origin $(0,0)$ in order to highlight the shift of the distributions along $\hat x$-direction due to the Sivers function. The figure is from Ref.~\cite{Bury:2021sue}.
{\bf Central panel}: The density distribution of an unpolarized $u$-quark
  in a proton
  polarized along the $+y$ direction and moving towards the
  reader, as a function of $(k_x, k_y)$ at $Q^2 = 4$ GeV$^2$. The figure from Ref.~\cite{Bacchetta:2020gko}.
{\bf Right panel}: Tomographic slice of the pretzelosity distribution at $x = 0.1$ for transversely polarized $u$-quark in a transversely polarized proton. The nucleon polarization vector is along $\hat y$-direction. Red colors indicate positive values of the function, while blue colors indicate negative values. The figure is from Ref.~\cite{Lefky:2014eia}}
\end{figure}

 In the left panel Fig.~\ref{fig:tomography} we plot $\rho_{i/p_s}$ at $x=0.1$ and $\mu=2$ GeV, $\zeta= 4$ GeV$^2$ resulting from N$^3$LO global QCD analysis of the Sivers functions from Ref.~\cite{Bury:2020vhj}. To present the uncertainty in unpolarized and Sivers function, we randomly select one replica for each point of a figure. Thus, the color fluctuation roughly reflects the uncertainty band of the extraction. The presented picture has a shift of the maximum in $k_{x}$, which is the influence of Sivers function that introduces a dipole modulation of the momentum space quark densities. 
The shift, see Fig.~\ref{fig:tomography}, reflects a correlation between the transverse momentum of quarks and the transverse spin of the nucleon. In light-front wave-function representations, such correlations involve interference between components with different orbital angular momenta. A nonzero Sivers function therefore provides evidence of nontrivial spin–orbit dynamics inside the nucleon. However, no general model-independent relation exists between the Sivers function and the net orbital angular momentum carried by quarks.

The central panel of Fig.~\ref{fig:tomography} presents the results of Bacchetta {\it et al.} from Ref.~\cite{Bacchetta:2020gko}, where the Sivers functions were extracted at next-to-leading logarithmic accuracy. The peak position is approximately at $(k_x)_{\text{max}} \approx 0.1$ GeV for up quarks. At lower values of $x$, the distortion gradually disappears. These plots suggest that a virtual photon scattering off a transversely polarized proton effectively ``sees'' more up quarks to its right and more down quarks to its left in momentum space.

Despite differences in theoretical frameworks, parametrizations, and experimental datasets, phenomenological extractions~\cite{Anselmino:2005ea,Collins:2005ie,Vogelsang:2005cs,Anselmino:2008sga,Bacchetta:2011gx,Sun:2013hua,Echevarria:2014xaa,Boglione:2018dqd,Luo:2020hki,Echevarria:2020hpy,Cammarota:2020qcw,Bacchetta:2020gko,Bury:2021sue,Fernando:2023obn} of Sivers functions, including the pioneering parton-model analysis of Anselmino {\it et al.}~\cite{Anselmino:2005ea}, consistently favor opposite signs for the up- and down-quark Sivers functions and consistently support the importance of the correlation between the nucleon spin and quark orbital motion. Their detailed magnitudes, transverse-momentum dependence, and sea-quark contributions remain subject to substantial uncertainties.

These findings indicate that the spin structure of the nucleon is far more intricate than originally envisioned in the naive quark model: not only the intrinsic spins of quarks and gluons, but also their orbital angular momentum, contribute to the spin of the nucleon~\footnote{Notice that a quantitative determination of the orbital angular momentum contributions to the nucleon spin requires studies~\cite{Hatta:2011ku,Lorce:2011kd} of the so-called twist-3 generalized parton distributions (GPDs) or, more generally, Wigner distributions.}.

The pretzelosity TMD PDF generates a characteristic quadrupole deformation of the quark momentum-space density inside a transversely polarized nucleon. Unlike the axially symmetric distribution associated with the unpolarized TMD PDF or the dipole deformation generated by the Sivers function, pretzelosity produces a four-lobed structure reflecting nontrivial spin-orbit correlations and sensitivity to quark orbital angular momentum.   The tomographic slice shown in the right panel of Fig.~\ref{fig:tomography} illustrates this structure, $(-{k}_x{k}_y/{M^2}) 
h_{1T}^{\perp}$, resulting from a global analysis of Lefky and Prokudin~\cite{Lefky:2014eia} for the $u$-quark distribution at $x=0.1$ for the transversely polarized proton.

The usefulness of nucleon tomography is rooted in the powerful connection of TMDs to collinear parton distribution and fragmentation functions, and to twist-3 collinear parton distributions, which can be interpreted as interference between one-parton and two-parton components of the hadron wave function~\cite{Politzer:1980me,Ellis:1982cd,Jaffe:1996zw}. As explored in the first simultaneous analysis of transverse momentum dependent and collinear parton distributions in the proton by Barry {\em et al.}~\cite{Barry:2025glq}, and in the determination of quark-gluon-quark interference within the proton by Vladimirov, Portela, Rodini~\cite{Vladimirov:2025qrh}, these connections open a new frontier in our understanding of the proton’s internal dynamics and the interplay between partonic motion, spin, and quark-gluon correlations. 

\subsection{Evolution of TMDs}
Ultimately, intuitive partonic pictures must be justified within the full framework of QCD. In order to maintain predictive power, it is essential to separate, whenever possible, the long-distance nonperturbative dynamics from the short-distance process-dependent dynamics of QCD into components that can be calculated and interpreted independently, and subsequently recombined into physical observables. This separation is achieved through QCD factorization theorems. Factorization has many important practical consequences, including evolution equations that relate hadronic structure functions at different energy scales.

TMD factorization is applicable to a class of processes 
characterized by two well-separated momentum scales: a hard 
scale $Q$, which justifies the use of perturbative QCD, and a 
measured transverse momentum $q_T$ that is much smaller than 
the hard scale~\cite{Collins:1981uk,Collins:1984kg,Collins:2011zzd,
Boussarie:2023izj},
\begin{equation}
    Q \gg \Lambda_{\rm QCD}, \qquad q_T \ll Q.
\end{equation}
Here, $q_T$ denotes the transverse momentum of the lepton 
pair in Drell--Yan production or, at leading power, the 
rescaled transverse momentum of the detected hadron in 
SIDIS, $q_T = P_{hT}/z_h$. In electron--positron annihilation 
into nearly back-to-back hadrons, the corresponding scale 
is associated with the transverse momentum imbalance of 
the detected hadrons.

Three characteristic transverse momentum regimes can be 
identified. In the region $q_T \sim \Lambda_{\rm QCD}$, 
the observables are sensitive to the nonperturbative 
transverse momentum dependence of TMDs and the 
nonperturbative component of their evolution. In the 
intermediate region $\Lambda_{\rm QCD} \ll q_T \ll Q$, 
the transverse momentum dependence is predominantly 
generated by perturbative parton radiation, and the 
resummation of large logarithms of $Q^2/q_T^2$ is essential 
for reliable theoretical predictions. Finally, in the 
region $q_T \sim Q$, the appropriate description is provided 
by collinear factorization with perturbatively calculable 
transverse momentum dependence. A unified description of the entire 
transverse momentum spectrum requires matching between 
the TMD and collinear factorization regimes, as implemented, 
for example, in the $W+Y$ prescription of the CSS formalism 
and its subsequent generalizations~\cite{Collins:1984kg,
Collins:2016hqq}.

The applicability of TMD  
description in phenomenological analyses is  
assessed through appropriate kinematic selections of 
experimental data and studies of the sensitivity of 
the extracted distributions to these selections.

The hierarchy of momentum scales is a necessary but not 
sufficient condition for TMD factorization. Its validity 
also depends on the color structure of the scattering 
process. While TMD factorization has been established for 
SIDIS in the current fragmentation region, Drell-Yan 
production, and electron-positron annihilation into nearly 
back-to-back hadrons~\cite{Ji:2004wu,Collins:2011zzd,
Boussarie:2023izj}, its extension to more general processes 
involving colored initial and final states is nontrivial. 
In particular, color entanglement can lead to the breakdown 
of TMD factorization in certain hadron--hadron scattering 
processes, such as the production of nearly back-to-back 
hadrons~\cite{Collins:2007nk,Rogers:2010dm}.

The modern formulation of TMD factorization originates from the foundational works of Collins, Soper, and Sterman (CSS)~\cite{Collins:1981uk,Collins:1984kg,Collins:2011zzd}, which established the theoretical basis and rigorous proofs of factorization for processes sensitive to transverse momentum dynamics.

The TMD PDFs and TMD FFs appearing in Eq.~\ref{eq:tmd_decomposition} obey a coupled set of evolution equations~\cite{Collins:2011zzd} diagonal in flavor space.~\footnote{In contrast to the multiplicative evolution of leading-twist TMDs in $b_T$-space, collinear distributions obey convolution-type integrodifferential Dokshitzer-Gribov-Lipatov-Altarelli-Parisi (DGLAP) equations~\cite{Gribov:1972ri, Altarelli:1977zs} or DGLAP-type ones \cite{Kang:2008ey,Vogelsang:2009pj,Braun:2009mi,Braun:2009vc} for higher twist distributions, which generally involve mixing between partonic species in the singlet sector.} These include the Collins-Soper equations for each TMD\footnote{The tilde indicates that TMD PDFs and FFs are in the Fourier conjugate $b_T$-space, see \cite{Boussarie:2023izj}.},
\begin{equation}
\frac{\partial \ln \tilde{f}_1(x,b_T;\mu,\zeta_1)}{\partial \ln \sqrt{\zeta_1} } =
\frac{\partial \ln \tilde{D}_1(z,b_T;\mu,\zeta_2)}{\partial \ln \sqrt{\zeta_2} } =
\tilde{K}(b_T;\mu)\, ,
\label{eq:CS}
\end{equation}
where $\tilde{K}(b_T;\mu)$ is the CS kernel~\cite{Collins:1981uk, Collins:1981va,Collins:2011zzd, Collins:2014jpa, Moos:2023yfa, Boussarie:2023izj} governing the rapidity evolution of TMDs. In addition, the TMDs and the CS kernel satisfy renormalization group (RG) equations,
\begin{align}
\frac{d \tilde{K}(b_T;\mu)}{d \ln \mu}  = & - \gamma_K(\alpha_s(\mu)) \, ,  && \qquad {\rm RG\ evolution\ of\ the\ CS\ kernel}\, ,
\label{eq:RGCS} \\
\frac{d \ln \tilde{f}_1(x,b_T;\mu,\zeta_1)}{d \ln \mu} = & \; \gamma_{q}(\alpha_s(\mu);\zeta_1 /\mu^2)\, ,  && \qquad {\rm RG\ evolution\ of\ the\ TMD\ PDF}\, ,
\label{eq:RGPDF} \\
\frac{d \ln \tilde{D}_1(z,b_T;\mu,\zeta_2)}{d \ln \mu} = & \; \gamma_{q FF}(\alpha_s(\mu);\zeta_2 /\mu^2)\, ,   && \qquad {\rm RG\ evolution\ of\ the\ TMD\ FF}\, .
\label{eq:RGFF}
\end{align}
Here $\gamma_K$ is cusp anomalous dimension~\cite{Polyakov:1980ca, Korchemsky:1985xj, Korchemsky:1987wg, Collins:1989bt, Moch:2004pa, Henn:2019swt}, $\gamma_{q}$ and $\gamma_{q FF}$ are anomalous dimensions~\cite{Moch:2005id, Collins:2017oxh} of quark TMD PDFs and FFs. Together, these equations determine the scale dependence of TMD distributions and allow the consistent evolution of TMD observables across different energy scales. 

For a given partonic color representation, the Collins–Soper kernel $\tilde K$ is independent of the hadron species, parton polarization, longitudinal momentum fraction, and scattering process within the domain of TMD factorization. In particular, the same quark Collins–Soper kernel governs the rapidity evolution of leading-twist quark TMD PDFs and FFs.

In contrast to computations in collinear factorization, where perturbative expansions are organized   in powers of the strong coupling $\alpha_s$ and classified accordingly as leading order (LO), next-to-leading order (NLO), and so on; TMD factorization simultaneously organizes powers of $\alpha_s$ and resums large logarithmic contributions of the form $\alpha_s^n \ln^m(Q^2 b_T^2)$. As a result, the perturbative precision of TMD calculations is commonly classified in terms of logarithmic accuracy, such as leading-logarithmic (LL), next-to-leading-logarithmic (NLL), next-to-next-to-leading-logarithmic (NNLL), and higher orders. These classifications specify the perturbative order to which the anomalous dimensions, matching coefficients, hard factors, and evolution kernels entering TMD cross sections are computed. For a comprehensive review, see the TMD handbook~\cite{Boussarie:2023izj}.

\subsection{Relation of TMDs and collinear parton distributions}

The one-dimensional~\footnote{The description of the nucleon structure in terms of collinear PDFs and FFs.} and three-dimensional descriptions of hadron structure are intimately connected. Experimental measurements from the same hard-scattering processes often provide access to both. For example, inclusive Drell-Yan or vector-boson production at large transverse momentum primarily constrains collinear parton distribution functions, whereas the small transverse momentum region of the same processes is sensitive to transverse momentum dependent distributions and thus to the three-dimensional momentum structure of the nucleon.

In simple parton-model descriptions, collinear PDFs are obtained by integrating TMDs over the transverse momentum of the parton~\cite{Mulders:1995dh,Boer:1997nt}. Such integral relations are widely employed in phenomenological parametrizations of TMDs~\cite{Anselmino:2013lza,Boglione:2018dqd,Cammarota:2020qcw,Gamberg:2022kdb}. In QCD, however, the connection between one- and three-dimensional structure is considerably richer. At small transverse separations, TMDs admit an operator product expansion onto the corresponding collinear PDFs and FFs, providing the theoretical foundation for TMD evolution and perturbative matching~\cite{Collins:1984kg, Collins:2011zzd, Collins:2014jpa, Echevarria:2016scs, Luo:2020epw, Ebert:2020yqt, Ebert:2020qef, Moos:2020wvd}. 
For unpolarized TMD $f_1$, and similarly for $g_1$ and $h_1$, the OPE takes the form
\begin{align} \label{eq:tmdpdf_matching}
 \tilde f_{1\,i}(x, b_T, \mu, \zeta)
 = \sum_j \int_x^1 \frac{\df y}{y} \tilde C_{ij}\left(\frac{x}{y}, b_T, \mu, \zeta\right) f_{j}(y, \mu)
   + \mathcal{O}(b_T^2 \Lambda_{QCD}^2) \equiv \widetilde{C}\otimes f +\mathcal{O}(b_T^2 \Lambda_{QCD}^2)
\,,\end{align}
where we introduce the convolution notation ``$\otimes$'', the sum runs over all parton flavors $j$ and the allowed matching channels depend on the polarization structure; for instance transversity does not match onto gluon PDFs, and the $\tilde C_{ij}$ are perturbative matching kernels, such that the only nonperturbative input on the right hand side of Eq.~(\ref{eq:tmdpdf_matching}) is given by the collinear PDF $f_j(y,\mu)$. This relation between TMDs and collinear distributions has become one of the defining features of modern global QCD analyses, which increasingly aim at the simultaneous extraction of both classes of observables~\cite{Barry:2025glq}.

The naive integral relations between TMDs and collinear functions are known to survive~\cite{Ebert:2022cku,Gonzalez-Hernandez:2023iso,delRio:2024vvq} in QCD and lead to more involved structures, called in Ref.~\cite{delRio:2024vvq} Transverse Momentum Moments,
\begin{eqnarray}\label{def:TMM2}
{\mathcal{M}}_{\nu_1...\nu_n}^{[\Gamma]}(x,\mu)\equiv
\int^{|k_T|<\mu} d^2\vec k_T \, \vec k_{T\nu_1}...\vec k_{T\nu_n} f^{[\Gamma]}(x,k_T;\mu,\mu^2)\;,
\end{eqnarray}
where the integration in the transverse momentum is truncated at $\mu$ and the functions in the RHS are from Eq.~(\ref{eq:tmd_decomposition}).
The case of zeroth moment from Eq.~(\ref{def:TMM2}) establishes the relation of the unpolarized TMD PDF and collinear distribution:
\begin{eqnarray}
(Z^{{\overline{\rm MS}}/\text{TMD}})^{-1} \otimes \int^\mu d^2\vec k_T f_1(x,k_T^2;\mu,\mu^2) = f_1(x,\mu) \; ,
\end{eqnarray}
where $Z$ is a perturbatively calculable function that accounts for the difference between a conventional ${\overline{\rm MS}}$ and the cut-off scheme introduced in Eq.~(\ref{def:TMM2}).

\subsection{Experimental observables}
\label{sec:unpol_observables}
Experimental measurements are essential in our exploration of TMDs. Three main processes, SIDIS, DY, and $e^+e^-$ annihilation into hadron pairs, have been extensively explored in many experimental facilities, HERMES~\cite{HERMES:2004vsf} (DESY), COMPASS~\cite{COMPASS:2007rjf} (CERN), Jefferson Lab~\cite{Dudek:2012vr}, LHC~\cite{Begel:2022kwp, Amoroso:2022eow}, Belle~\cite{Accardi:2022oog, Belle-II:2022cgf}, RHIC~\cite{Aschenauer:2015eha}. Each measurement is typically related to a convolution of TMDs.

Closely following TMD handbook~\cite{Boussarie:2023izj}, let us take as an example Semi-Inclusive Deep Inelastic Scattering process, $\ell(l) + p(P) \to \ell(l') + h(P_h) + X$, where the incoming lepton (an electron, positron or muon) with momentum $l$ scatters off a proton with momentum $P$, which can be polarized, with polarization angle $\phi_S$. The squared center of mass energy of the process is $S=(l+P)^2$.
One measures both the outgoing lepton with momentum $l'$ and a hadron of type $h$ (such as a pion or kaon) with momentum $P_h$, transverse momentum $\Phperp$ and azimuthal angle $\phi_h$ with respect to the lepton scattering plane defined by the incoming and outgoing leptons, $\ell$ and $\ell'$. The process is inclusive over any additional hadronic radiation $X$. This process is one of the most studied by various experimental facilities, such as HERMES~\cite{HERMES:2004vsf} (DESY), COMPASS~\cite{COMPASS:2007rjf} (CERN), Jefferson Lab~\cite{Dudek:2012vr}, and will be one of the main processes of studies of the future Electron-Ion Collider~\cite{Boer:2011fh,Accardi:2012qut,AbdulKhalek:2021gbh}.

The relevant kinematical variables expressed via Lorentz invariants
are:
\begin{align}
   x  = \frac{Q^2}{2\,P\cdot  q}, \;\;
   y = \frac{P \cdot  q}{P \cdot  l}, \;\;
   \zh = \frac{P \cdot  P_h}{P\cdot  q}.\;\;
\label{eq:xyz}\;\;\;\;
\end{align}

Fully differential SIDIS cross section, assuming a one-photon exchange with virtuality $q^2 \equiv (l-l')^2 = -Q^2$ between the lepton and the nucleon, and an unpolarized produced hadron detected in the final state, can be decomposed into 18 structure functions~\cite{Diehl:2005pc, Bacchetta:2006tn}. 
For a low transverse momentum of the final-state hadron, eight of those structure functions are leading in a $\Lambda/Q$ expansion~\footnote{$\Lambda$ is the fundamental dimensionful scale in 
QCD typically in the range of 100--400 MeV.}; and can be written as~\cite{Bacchetta:2006tn, Bastami:2018xqd}
\begin{align} \label{eq:SIDIS-leading}
 \frac{\df^6\sigma_{\rm SIDIS}}{\df\xbj \, \df y \, \df \zh \, \df \phi_S \, \df\phi_h \, \df\Phperp^2} &
 = \frac{\alpha_{\rm em}^2}{\xbj\,y\,Q^2} \biggl(1-y+\frac12y^2\biggr) \, \biggl[
   F_{UU,T} +  \cos(2\phi_h)\,   p_1\,F_{UU}^{\cos(2\phi_h)}
\nn\\&\quad
   + S_L \sin(2\phi_h)\,p_1\,F_{UL}^{\sin(2\phi_h)} + S_L \, \lambda p_2\,F_{LL}
\nn\\&\quad
   + S_T\sin( \phi_h-\phi_S)\, F_{UT,T}^{\sin( \phi_h-\phi_S)}  
\nn\\&\quad
   + S_T\sin( \phi_h+\phi_S)\,p_1\,F_{UT}^{\sin( \phi_h+\phi_S)}
   + \lambda\,S_T\cos(\phi_h-\phi_S)\,p_2\,F_{LT}^{\cos( \phi_h-\phi_S)}
\nn\\&\quad
   + S_T\sin(3\phi_h-\phi_S)\,p_1\,F_{UT}^{\sin(3\phi_h-\phi_S)} \biggr]
\,,\end{align}

The remaining ten structure functions have leading contributions suppressed by one or two powers of the hard scale. Their contributions to the cross section are given below. This classification concerns the leading power of each structure function and does not constitute a complete expansion of the cross section through order $\Lambda^2/Q^2$, since the structure functions appearing in Eq.~\eqref{eq:SIDIS-leading} also receive power-suppressed corrections.
Focusing on the ten subleading contributions we have, in the notation of Refs.~\cite{Bacchetta:2006tn, Bastami:2018xqd},
\begin{align} \label{e:SIDIS_subleading}
\frac{\df^6\sigma_{\rm SIDIS \; subleading}}{\df\xbj \, \df y \, \df \zh \, \df \phi_S \, \df\phi_h \, \df\Phperp^2}
   & =
   	\frac{\alpha_{em}^2}{x\,y\,Q^2}\biggl(1-y+\frac12y^2\biggr)
        \biggl\{p_1 F_{UU,L}+
          \cos(\phi_h)\,p_3 \, F_{UU}^{\cos(\phi_h)}
	\nonumber\\
   & + \lambda\sin(\phi_h) \, p_4 \, F_{LU}^{\sin(\phi_h)}
	+ S_L\sin(\phi_h) \, p_3 \, F_{UL}^{\sin(\phi_h)}
	+ \lambda\, S_L \cos(\phi_h) \, p_4 \, F_{LL}^{\cos(\phi_h)}\phantom{\frac11}
	\nonumber\\
   & + S_T\sin(2\phi_h-\phi_S)\,p_3\,F_{UT}^{\sin(2\phi_h-\phi_S)}
        + S_T\sin(\phi_S)\,p_3\,F_{UT}^{\sin(\phi_S)} 
        \nonumber\\
   & + S_T \sin( \phi_h-\phi_S) \,p_1\, F_{UT,L}^{\sin( \phi_h-\phi_S)} \phantom{\frac11}\nonumber\\
   &  	+ \lambda\,S_T\cos(\phi_S)\,p_4\,F_{LT}^{\cos(\phi_S)}
        + \lambda\,S_T\cos(2\phi_h-\phi_S)\,p_4\,F_{LT}^{\cos(2\phi_h-\phi_S)}
	\biggr\} \,,
\end{align}

Up to corrections suppressed as $1/Q^2$, the kinematic prefactors $p_i$ in Eqs.~(\eqref{eq:SIDIS-leading},\eqref{e:SIDIS_subleading}) are given by~\cite{Bastami:2018xqd}
\begin{align} \label{eq:y-prefactors}
 p_1 &= \frac{1-y}{1-y+\frac12\,y^2}
\,,\quad
 p_2 = \frac{y(1-\frac12\,y)}{1-y+\frac12\,y^2}
\,,\quad
 p_3 = \frac{(2-y)\sqrt{1-y}}{1-y+\frac12\,y^2}
\,,\quad
 p_4 = \frac{y\sqrt{1-y}}{1-y+\frac12\,y^2}
\,.\end{align}

The structure functions $F_{XY}^{\rm weight}$ in Eqs.~(\ref{eq:SIDIS-leading},\ref{e:SIDIS_subleading}) implicitly depend on $\xbj$, $\zh$, $\Phperp^2$ and $Q^2\simeq \xbj y S$.
Their superscripts indicate the azimuthal dependence, while the subscripts encode the beam  and target polarizations.
The first subscript $U$ ($L$) denotes the unpolarized beam (longitudinally polarized beam with twice helicity $\lambda$ ).
The second subscript $U(L\text{ or }T)$ refers to the target, which can be unpolarized (longitudinally ($S_L$) or transversely ($S_T$) polarized with respect to virtual photon).
$F_{UU,T}$ and $F_{UU,L}$ are the structure function due to transverse or longitudinal polarization of the virtual photon (indicated by the third sub-index $T$ and $L$).

Although there has been significant recent interest in subleading-power TMDs and power corrections in SIDIS, including next-to-leading and next-to-next-to-leading power contributions~\cite{Ebert:2021jhy,Gamberg:2022lju,Rodini:2023plb,Vladimirov:2021hdn,Vladimirov:2023aot,Piloneta:2025jjb,Jaarsma:2025ksf,Balitsky:2026nux}, we will focus primarily on leading-twist TMD distributions. Subleading-power effects can become phenomenologically important for precision studies, especially for observables such as $F_{UU,L}$, $\cos\phi_h$, and $\cos2\phi_h$ asymmetries, and they provide valuable information on quark-gluon correlations and the multidimensional structure of the nucleon. Nevertheless, the theoretical description of such effects is still under active development, while leading-twist TMD factorization presently provides the most established and systematically understood framework for the extraction and interpretation of three-dimensional nucleon structure from experimental data. Notice that in addition to the structure functions in Eq.~\eqref{e:SIDIS_subleading} that are usually used as benchmark observables for subleading-power TMDs, many additional observables of this type exist in the literature. For instance, Ref.~\cite{Yang:2016qsf} investigates the production of polarized hadrons, such as lambda baryons, in SIDIS within the TMD formalism up to $\mathcal{O}(\Lambda/Q)$. Furthermore, Ref.~\cite{Wei:2016far} studies effects of order $\mathcal{O}(\Lambda^2/Q^2)$ in SIDIS within the same framework. Observables sensitive to subleading TMDs also arise in other processes, including Drell--Yan dilepton production~\cite{Lu:2011th} and electron-positron annihilation into nearly back-to-back hadrons~\cite{Boer:1997mf,Boer:2008fr,Wei:2014pma,Chen:2016moq}.

The structure functions in Eq.~\eqref{eq:SIDIS-leading} are described in terms of convolutions of TMDs and FFs.
They are given at leading power by~\cite{Bacchetta:2006tn,Boussarie:2023izj}
\begin{align} \label{eq:def-convolution-integral}
 {\cal C}\left[\omega\;f\;D\right] &
 = x \sum_i H_{ii}(Q^2,\mu)\int d^2\bfkperp \, d^2\bfpperp
 	\; \delta^{(2)}(\zh \bfkperp+ \bfpperp-\bfPhperp)
   \;\omega \,f_{i/p_S}(x,k_T^2,\mu,\zeta_1)\ D_{h/i}(\zh,p_T^2,\mu,\zeta_2)
\,,\end{align}
where $\omega$ is a weight function, which generally depends on $\bfkperp$ and $\bfpperp$, and the sum runs over all quark and anti-quark flavors $i=u,\bar u, d, \bar d$, etc. 
Here, the hard function for the SIDIS process is denoted by $H_{ii}(Q^2,\mu)$ and includes quark charges $e_i^2$. Rapidity regulators are usually chosen such that $\zeta_1 \zeta_2 = Q^4$, see Ref.~\cite{Collins:2011zzd}. Table~\ref{tab:eight-sidis-modulations} presents eight SIDIS structure functions and corresponding TMDs that give rise to those modulations.

\begin{table}
\centering
\caption{Eight SIDIS structure functions and related TMD PDFs and TMD FFs.}
\label{tab:eight-sidis-modulations}
\begin{tabular}{lll}
\hline
SIDIS structure function & TMD PDF & TMD FF \\
\hline
$F_{UU,T}$ & Unpolarized $f_1$ & Unpolarized $D_1$ \\
$F_{LL}$ & Helicity $g_1$ & Unpolarized $D_1$ \\
$F_{UT}^{\sin(\phi_h+\phi_S)}$ & Transversity $h_1$ & Collins $H_1^\perp$ \\
$F_{UT,T}^{\sin(\phi_h-\phi_S)}$ & Sivers $f_{1T}^\perp$ & Unpolarized $D_1$ \\
$F_{UU}^{\cos 2\phi_h}$ & Boer--Mulders $h_1^\perp$ & Collins $H_1^\perp$ \\
$F_{LT}^{\cos(\phi_h-\phi_S)}$ & Worm-gear $g_{1T}^\perp$ & Unpolarized $D_1$ \\
$F_{UL}^{\sin 2\phi_h}$ & Worm-gear $h_{1L}^\perp$ & Collins $H_1^\perp$ \\
$F_{UT}^{\sin(3\phi_h-\phi_S)}$ & Pretzelosity $h_{1T}^\perp$ & Collins $H_1^\perp$ \\
\hline
\end{tabular}
\end{table}

An example for the unpolarized structure functions reads $F_{UU,T}	= {\cal C} \bigl[ f_1 D_1 \bigr]$. It is important to notice that the convolution in Eq.~\eqref{eq:def-convolution-integral} mixes contributions from all transverse-momentum regions, both perturbative and nonperturbative. A theoretically cleaner description is achieved~\cite{Boussarie:2023izj} by expressing the convolution in the Fourier-conjugate $b_T$-space, where the convolutions in transverse momentum become simple products of TMDs in coordinate space.

Analogous descriptions in terms of TMDs also hold for the Drell--Yan process and for $e^+e^-$ annihilation into hadron pairs. In the Drell--Yan case, the structure functions involve convolutions of two TMD PDFs associated with the incoming hadrons, while in electron-positron annihilation the corresponding structure functions are expressed through convolutions of two TMD FFs, see TMD handbook~\cite{Boussarie:2023izj} for the detailed description of those processes.

\section{Unpolarized, helicity, and transversity TMDs}
\label{sec:unpol}

Traditionally, phenomenological extractions of TMDs have employed collinear PDFs and FFs determined in independent global analyses as external inputs to the perturbative matching expressions. Simultaneous analyses of collinear and Transverse Momentum Dependent distributions, such as the work of Barry {\em et al.}~\cite{Barry:2025glq}, provide a framework for propagating correlations between these quantities, testing the consistency of the two factorization regimes, and assessing the sensitivity of transverse momentum dependent observables to collinear parton structure.

At the same time, modern analyses are rapidly incorporating advanced Artificial Intelligence and Machine Learning techniques, as demonstrated in the MAP 2025 study~\cite{Bacchetta:2025ara} and the work of Kang {\em et al.}~\cite{Kang:2026mod}. These approaches employ neural networks, Bayesian inference, Monte Carlo sampling, and AI-assisted optimization to efficiently explore high-dimensional parameter spaces, quantify uncertainties, and automate complex fitting procedures. In the coming years, AI-driven methodologies are expected to play an increasingly important role in precision nucleon tomography, enabling more flexible parametrizations, improved uncertainty quantification, faster global analyses, and potentially uncovering new patterns and correlations in hadronic structure data that are difficult to identify with traditional methods alone.

A key observable in SIDIS relevant for TMD studies is the unpolarized cross section differential in $\Phperp$, obtained by integrating Eq.~\eqref{eq:SIDIS-leading} over the azimuthal angle $\phi_h$ and averaging over polarizations:
\begin{equation}
    \frac{d^4\sigma_{\rm SIDIS}}{d\xbj\,dy\,d\zh\,d \Phperp}
   =	 4\pi \Phperp \frac{\alpha_{em}^2}{x\,y\,Q^2}\biggl(1-y+\frac12y^2\biggr)\;F_{UU,T} 
	\,. \hspace{12mm} \label{Eq:SIDIS-averaged}
\end{equation}
The explicit dependence on $\Phperp$ makes this observable directly sensitive to the transverse momentum structure of TMDs. If terms suppressed by $1/Q^2$ are retained, an additional contribution proportional to $p_1 F_{UU,L}$ appears in Eq.~\eqref{Eq:SIDIS-averaged}. Experimental results for this observable have been reported by the HERMES and COMPASS collaborations~\cite{Airapetian:2012ki,Aghasyan:2017ctw}, typically presented in terms of multiplicities.

Early phenomenological studies of unpolarized SIDIS multiplicities were based on parton-model descriptions of TMDs~\cite{Anselmino:2005nn,Schweitzer:2010tt,Anselmino:2013lza,Signori:2013mda}. Within the Generalized Parton Model (GPM), the longitudinal momentum dependence on $x$ or $z$ is assumed to factorize from the transverse-momentum dependence on $\kt$ or $\pt$, which is commonly modeled by Gaussian distributions~\cite{Gardiner:1970wy}. Although this approach does not incorporate the full QCD evolution and factorization structure of TMDs, it successfully captured~\cite{Schweitzer:2010tt,Anselmino:2013lza,Cammarota:2020qcw,Gamberg:2022kdb} many qualitative features of SIDIS data and laid the foundation for subsequent precision studies based on TMD factorization.

\begin{figure}[h]
\centering

\begin{minipage}[t]{0.47\textwidth}
\vspace{0pt}
The kinematic coverage of the datasets included in the ART25 analysis~\cite{Moos:2025sal} is shown in Fig.~\ref{fig:kinematicRange}. Existing SIDIS, Drell-Yan, and vector-boson production experiments already provide extensive coverage in $x$ and $Q$. The future Electron--Ion Collider will complement these measurements by extending the SIDIS reach to lower values of $x$ and higher values of $Q$~\cite{Boer:2011fh,Accardi:2012qut,AbdulKhalek:2021gbh}, opening new opportunities to investigate the three-dimensional structure of the nucleon and to better constrain TMD evolution.

A representative selection of analyses of the experimental data and extractions of unpolarized TMDs is in Table~\ref{tab:TMD_global_fits} in the chronological order. Notice that historically Drell-Yan data presented a unique opportunity to explore unpolarized TMD PDFs while with the growth of experiments in SIDIS also analyses of TMD PDFs together with TMD FFs became possible. SIDIS measurements from HERMES~\cite{Airapetian:2012ki}, COMPASS~\cite{Aghasyan:2017ctw}, and Jefferson Lab have provided much of the experimental foundation for TMD phenomenology. With the ongoing 12~GeV Jefferson Lab program and the future Electron-Ion Collider placing a strong emphasis on SIDIS measurements, this process will remain one of the principal tools for exploring the three-dimensional momentum structure of hadrons. For this reason, we will focus primarily on SIDIS phenomenology.

\end{minipage}
\hfill
\begin{minipage}[t]{0.50\textwidth}
\vspace{0pt}
\centering
\includegraphics[width=\linewidth]{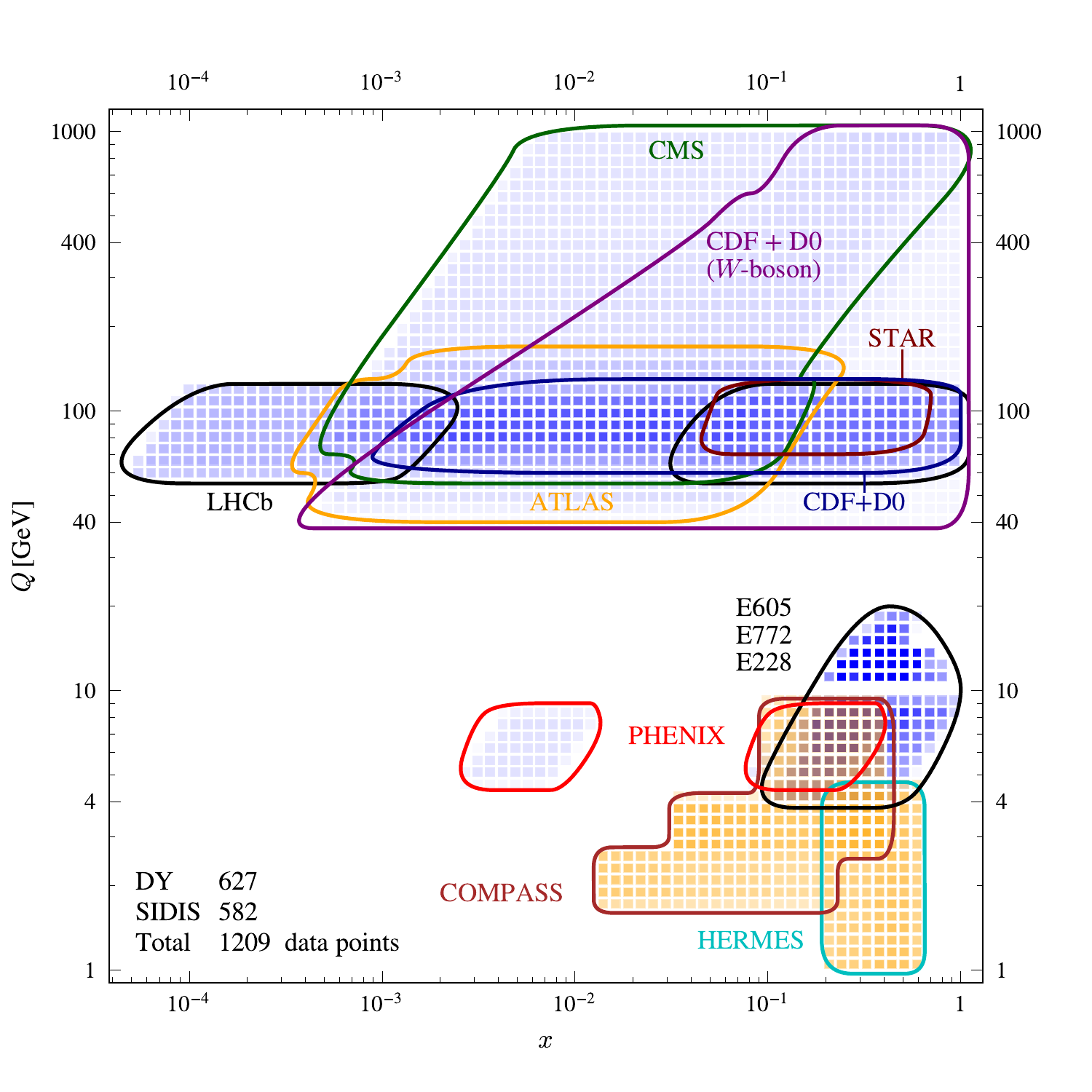}
\caption{The kinematic coverage in the $(x,Q)$ plane of the experimental data used in the ART25~\cite{Moos:2025sal} global analysis.}
\label{fig:kinematicRange}
\end{minipage}

\end{figure}

\begin{table*}[t]
\centering
\begin{threeparttable}
\scriptsize
\renewcommand{\arraystretch}{1.15}

\begin{tabular}{|c|c|c|c|c|c|c|}
\hline
\rowcolor{headergray}
\textbf{Analysis} &
\textbf{Accuracy} &
\textbf{SIDIS} &
\textbf{DY} &
\textbf{$Z$} &
\textbf{$W$} &
\textbf{\# points} \\
\hline
\rowcolor{lightgray}
Anselmino et al. 2005
\cite{Anselmino:2005nn}
& parton model  
& {\color{olivegreen}\boldcmark}
& {\color{dimred}\boldxmark}
& {\color{dimred}\boldxmark}
& {\color{dimred}\boldxmark}
& $\sim$ 50 \\
\hline
\rowcolor{lightgray}
KN 2006
\cite{Konychev:2005iy}
& LO-NLL  
& {\color{dimred}\boldxmark}
& {\color{olivegreen}\boldcmark}
& {\color{olivegreen}\boldcmark}
& {\color{dimred}\boldxmark}
& 98 \\
\hline
\rowcolor{lightgray}
QZ 2001
\cite{Qiu:2000hf}
& NLO-NLL 
& {\color{dimred}\boldxmark}
& {\color{olivegreen}\boldcmark}
& {\color{olivegreen}\boldcmark}
& {\color{dimred}\boldxmark}
& $\sim$ 28 \\
\hline
\rowcolor{lightgray}
RESBOS
\cite{Landry:2002ix}
& NLO-NNLL 
& {\color{dimred}\boldxmark}
& {\color{olivegreen}\boldcmark}
& {\color{olivegreen}\boldcmark}
& {\color{dimred}\boldxmark}
& $>$ 100 \\
\hline
\rowcolor{lightgray}
Pavia 2013
\cite{Signori:2013mda}
& parton model 
& {\color{olivegreen}\boldcmark}
& {\color{dimred}\boldxmark}
& {\color{dimred}\boldxmark}
& {\color{dimred}\boldxmark}
& 1538 \\
\hline
\rowcolor{lightgray}
Torino 2014
\cite{Anselmino:2013lza}
& parton model 
& {\color{olivegreen}\boldcmark} 
& {\color{dimred}\boldxmark}
& {\color{dimred}\boldxmark}
& {\color{dimred}\boldxmark}
& 576 (H) / 6284 (C)\tnote{a} \\
\hline
\rowcolor{lightgray}
DEMS 2014
\cite{DAlesio:2014mrz}
& NLO-NNLL 
& {\color{dimred}\boldxmark}
& {\color{olivegreen}\boldcmark}
& {\color{olivegreen}\boldcmark}
& {\color{dimred}\boldxmark}
& 223 \\
\hline
\rowcolor{lightgray}
EIKV 2014
\cite{Echevarria:2014xaa}
& LO-NLL 
& {\color{olivegreen}\boldcmark} 
& {\color{olivegreen}\boldcmark}
& {\color{olivegreen}\boldcmark}
& {\color{dimred}\boldxmark}
& $\sim$ 500  \\
\hline
\rowcolor{lightgray}
SIYY 2014
\cite{Sun:2014dqm}
& NLO-NLL 
& {\color{olivegreen}\boldcmark}
& {\color{olivegreen}\boldcmark}
& {\color{olivegreen}\boldcmark}
& {\color{dimred}\boldxmark}
& $\sim$ 200  \\
\hline
\rowcolor{lightgray}
Pavia 2017
\cite{Bacchetta:2017gcc}
& LO-NLL 
& {\color{olivegreen}\boldcmark}
& {\color{olivegreen}\boldcmark}
& {\color{olivegreen}\boldcmark}
& {\color{dimred}\boldxmark}
& 8059 \\
\hline
\rowcolor{lightgray}
SV 2017
\cite{Scimemi:2017etj}
& NNLO-NNLL 
& {\color{dimred}\boldxmark}
& {\color{olivegreen}\boldcmark}
& {\color{olivegreen}\boldcmark}
& {\color{dimred}\boldxmark}
& 309 \\
\hline
\rowcolor{lightgray}
BSV 2019
\cite{Bertone:2019nxa}
& NNLO-NNLL 
& {\color{dimred}\boldxmark}
& {\color{olivegreen}\boldcmark}
& {\color{olivegreen}\boldcmark}
& {\color{dimred}\boldxmark}
& 457 \\
\hline
\rowcolor{lightgray}
Pavia 2019
\cite{Bacchetta:2019sam}
& NNLO-N3LL 
& {\color{dimred}\boldxmark}
& {\color{olivegreen}\boldcmark}
& {\color{olivegreen}\boldcmark}
& {\color{dimred}\boldxmark}
& 353 \\
\hline
\rowcolor{lightgray}
SV 2019
\cite{Scimemi:2019cmh}
& NNLO-N3LL 
& {\color{olivegreen}\boldcmark}
& {\color{olivegreen}\boldcmark}
& {\color{olivegreen}\boldcmark}
& {\color{dimred}\boldxmark}
& 1039 \\
\hline
\rowcolor{lightgray}
AV19
\cite{Vladimirov:2019bfa}
& NNLO-N3LL  
& {\color{dimred}\boldxmark}
& {\color{olivegreen}\boldcmark}
& {\color{dimred}\boldxmark}
& {\color{dimred}\boldxmark}
& 311 \\
\hline
\rowcolor{lightgray}
MAP pion 2022
\cite{Cerutti:2022lmb}
& NLO-N3LL 
& {\color{dimred}\boldxmark}
& {\color{olivegreen}\boldcmark}
& {\color{dimred}\boldxmark}
& {\color{dimred}\boldxmark}
& 138 \\
\hline
\rowcolor{lightgray}
MAP 2022
\cite{Bacchetta:2022awv}
& NNLO-N3LL 
& {\color{olivegreen}\boldcmark}
& {\color{olivegreen}\boldcmark}
& {\color{olivegreen}\boldcmark}
& {\color{dimred}\boldxmark}
& 2031 \\
\hline
\rowcolor{lightgray}
JAMpion23
\cite{Barry:2023qqh}
& NLO-NNLL 
& {\color{dimred}\boldxmark}
& {\color{olivegreen}\boldcmark}
& {\color{dimred}\boldxmark}
& {\color{dimred}\boldxmark}
& 67 \\
\hline
\rowcolor{lightgray}
JAM 2023
\cite{Barry:2023qqh}
& NLO-NNLL 
& {\color{dimred}\boldxmark}
& {\color{olivegreen}\boldcmark}
& {\color{dimred}\boldxmark}
& {\color{dimred}\boldxmark}
& 524 \\
\hline
\rowcolor{lightgray}
ART 2023
\cite{Moos:2023yfa}
& N3LO-N4LL 
& {\color{dimred}\boldxmark}
& {\color{olivegreen}\boldcmark}
& {\color{olivegreen}\boldcmark}
& {\color{olivegreen}\boldcmark}
& 627 \\
\hline
\rowcolor{lightgray}
RESBOS 2023
\cite{Isaacson:2023iui}
& NNLO-N3LL 
& {\color{dimred}\boldxmark}
& {\color{olivegreen}\boldcmark}
& {\color{olivegreen}\boldcmark}
& {\color{dimred}\boldxmark}
& 384 \\
\hline
\rowcolor{lightgray}
Aslan et al. 2024
\cite{Aslan:2024nqg}
& NLO-NLL 
& {\color{dimred}\boldxmark}
& {\color{olivegreen}\boldcmark}
& {\color{dimred}\boldxmark}
& {\color{dimred}\boldxmark}
& 130 \\
\hline
\rowcolor{lightgray}
MAP 2024
\cite{Bacchetta:2024qre}
& NNLO-N3LL 
& {\color{olivegreen}\boldcmark}
& {\color{olivegreen}\boldcmark}
& {\color{olivegreen}\boldcmark}
& {\color{dimred}\boldxmark}
& 2031 \\
\hline
\rowcolor{lightgray}
MAPNN
\cite{Bacchetta:2025ara}
& NNLO-N3LL 
& {\color{dimred}\boldxmark}
& {\color{olivegreen}\boldcmark}
& {\color{olivegreen}\boldcmark}
& {\color{dimred}\boldxmark}
& 482 \\
\hline
\rowcolor{lightgray}
ART 2025
\cite{Moos:2025sal}
& N3LO-N4LL 
& {\color{olivegreen}\boldcmark}
& {\color{olivegreen}\boldcmark}
& {\color{olivegreen}\boldcmark}
& {\color{olivegreen}\boldcmark}
& 1269 \\
\hline
\rowcolor{lightgray}
JAM 2025
\cite{Barry:2025glq}
& NLO-NNLL 
& {\color{dimred}\boldxmark}
& {\color{olivegreen}\boldcmark}
& {\color{olivegreen}\boldcmark}
& {\color{dimred}\boldxmark}
& 436+4279\tnote{b} \\
\hline
\rowcolor{lightgray}
MAPPion25
\cite{Rossi:2025pwh}
& NLO-N3LL$^{-}$ 
& {\color{dimred}\boldxmark}
& {\color{olivegreen}\boldcmark}
& {\color{dimred}\boldxmark}
& {\color{dimred}\boldxmark}
& 101 \\
\hline
\rowcolor{lightgray}
KSZZ 2026
\cite{Kang:2026mod}
& N3LO-N4LL
& {\color{dimred}\boldxmark}
& {\color{olivegreen}\boldcmark}
& {\color{olivegreen}\boldcmark}
& {\color{dimred}\boldxmark}
& 465 \\
\hline

\end{tabular}
\begin{tablenotes}
      \item[a] (H) is number of HERMES data points, (C) is number of COMPASS data points.
      \item[b] The first number is transverse momentum sensitive DY data, the second number is collinear pdf sensitive data.
    \end{tablenotes}
\end{threeparttable}
\caption{
Representative global analyses and phenomenological frameworks used in TMD studies of unpolarized TMD PDFs and FFs, indicating perturbative accuracy (for the OPE and for the resummation), experimental datasets included in the fits, and the approximate number of data points.
}
\label{tab:TMD_global_fits}
\end{table*}

As summarized in Table~\ref{tab:TMD_global_fits}, the field has evolved from early phenomenological parametrizations to modern global analyses that simultaneously describe SIDIS, Drell--Yan, and vector-boson production over a wide kinematic range with increasingly sophisticated treatments of TMD evolution and nonperturbative dynamics.

Global analyses of unpolarized TMDs have been extensively developed, particularly within the framework of CSS-type parametrizations. These approaches often employ the $b_*$-prescription introduced by Collins, Soper, and Sterman~\cite{Collins:1984kg} to regulate the Landau pole by smoothly interpolating between the perturbative and nonperturbative $b_T$ regions: 
\begin{align}
\label{eq:bstardef}
    b_*(b_T)\equiv \frac{b_T} {\sqrt{1+b_T^2/b_{max}^2}}.
\end{align}
 Note that $b_*$ freezes at $b_{max}$ when $b_T$ is large so that $b_*$ is always small (i.e., in the perturbative region). Typical values of $b_{max}\sim 1 \, {\rm GeV^{-1}}$ and can be thought of as characterizing a boundary between perturbative and nonperturbative $b_T$-dependence~\cite{Collins:2011zzd,Aybat:2011zv}.

The solution of the evolution equations from Eqs.~(\ref{eq:CS},~\ref{eq:RGCS},~\ref{eq:RGPDF}) in CSS-type formalism can be written~\cite{Boussarie:2023izj} as:
\begin{align}\label{eq:sol2}
    \tf_{i/p}(x,\bt,\mu,\zeta)&=
    \tf_{i/p}(x,\bts,\mubstar,\mubstar^2)\nonumber \\
    &\times \exp \left[\ln\frac{\sqrt{\zeta}}{\mubstar}\tilde K(\bstarsc,\mubstar)+
    \int_{\mubstar}^\mu\frac{d\mu'}{\mu'}\left(\gamma_{q}(\alpha_s(\mu');1) 
    -\ln\frac{\sqrt{\zeta}}{\mu'} \gamma_{K}(\alpha_s(\mu'))\right)\right]\nonumber \\
   & \times \exp\left[-g_{i/p}(x,\bsc)-\ln\left(\sqrt{\frac{\zeta}{\zeta_0^\prime}}\right) g_k(\bsc;\bmax)\right]\, ,
\end{align}
with 
\begin{equation}
\mu_{b_*} \equiv \frac{C_1} {\bstarsc}\,,
\end{equation}
which is the matching scale. It is chosen to allow perturbative calculations of $\bstarsc$-dependent quantities and where $C_1 $ is a constant 
of order unity chosen to allow for perturbative calculations
without large logarithms~\cite{Collins:2011zzd,Collins:2014jpa}.   

The resulting formalism underlies the widely used LY, BLNY, and KN parametrizations of TMD evolution~\cite{Landry:2002ix,Konychev:2005iy}. Alternative approaches that avoid the $b_*$-prescription have also been proposed and implemented in phenomenological studies~\cite{Kulesza:2002rh,Kulesza:2003wn,Catani:2000vq,Catani:2003zt,Bozzi:2003jy,Bertone:2019nxa,Scimemi:2019cmh}. Early phenomenological descriptions of SIDIS multiplicities were carried out within parton-model inspired approaches based on Gaussian TMDs~\cite{Anselmino:2005nn,Signori:2013mda,Anselmino:2013lza}. With the advent of precise SIDIS measurements from HERMES and COMPASS, TMD extractions at next-to-leading logarithmic accuracy became possible through combined analyses of SIDIS, Drell-Yan, and vector-boson production data~\cite{Sun:2014dqm,Echevarria:2014xaa,Bacchetta:2017gcc}. More recently, the field has progressed toward precision global QCD analyses employing NNLO and N3LO perturbative ingredients and N3LL and N4LL TMD evolution~\cite{Scimemi:2017etj,Bertone:2019nxa,Scimemi:2019cmh,Bacchetta:2022awv,Moos:2023yfa,Isaacson:2023iui,Bacchetta:2024qre,Barry:2025glq,Bacchetta:2025ara,Moos:2025sal,Kang:2026mod}. Complementary extractions of pion TMD PDFs have also been carried out in Refs.~\cite{Vladimirov:2019bfa,Cerutti:2022lmb,Barry:2023qqh}.
These analyses seek to constrain the flavor dependence, kinematic structure, and nonperturbative components of TMD distributions, while simultaneously testing their universality across different high-energy processes.

\begin{figure}[h]
\centering
\includegraphics[width=0.42\textwidth]{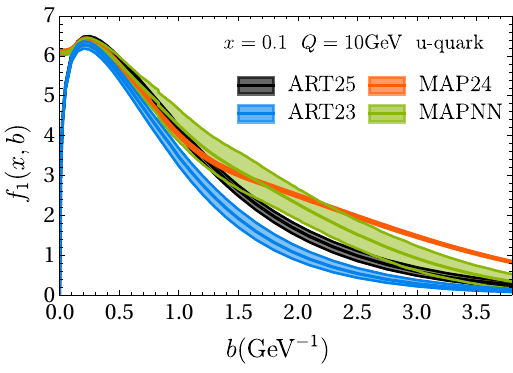}~~~
\includegraphics[width=0.42\textwidth]{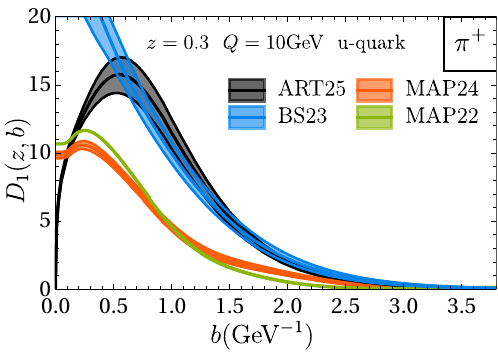}
\caption{\label{fig:TMDPDF_MAP} {\bf Left panel:} Unpolarized $u$-quark TMD PDF at $x=0.1$ and $Q=10$ GeV from ART25~\cite{Moos:2025sal}, ART23~\cite{Moos:2023yfa},  MAPNN~\cite{Bacchetta:2025ara}, MAP24~\cite{Bacchetta:2024qre}. {\bf Right panel:} Unpolarized  TMD FF of $u$-quark into $\pi^+$ at $z=0.1$ and $Q=10$ GeV from ART25~\cite{Moos:2025sal},MAP22~\cite{Bacchetta:2022awv} , MAP24~\cite{Bacchetta:2024qre},BS23~\cite{Boglione:2023duo}. The plots are from Ref.~\cite{Moos:2025sal}}
\end{figure}

Comparisons of TMD PDFs and TMD FFs in $\bt$-space from the recent extractions ART25~\cite{Moos:2025sal}, MAP22~\cite{Bacchetta:2022awv}, ART23~\cite{Moos:2023yfa}, MAPNN \cite{Bacchetta:2025ara}, MAP24~\cite{Bacchetta:2024qre}, and BS23~\cite{Boglione:2023duo} are shown in Fig.~\ref{fig:TMDPDF_MAP}. It is important to note that MAP22~\cite{Bacchetta:2022awv}, MAPNN~\cite{Bacchetta:2025ara}, and MAP24~\cite{Bacchetta:2024qre} employ the so-called $b_{min}$-prescription~\cite{Catani:2000vq,Catani:2003zt,Bozzi:2005wk}.
Their different implementations of the perturbative small-$\bt$ region explain the differences in this region, rather than differences in the underlying nonperturbative physics.
 In small-$\bt$ this regime, TMDs can be systematically expressed in terms of collinear distributions through the operator product expansion (OPE), see Eq.~(\ref{eq:tmdpdf_matching}). The extracted TMD PDFs show good overall agreement in the intermediate-$\bt$ region, while exhibiting a larger spread at large $\bt$, where nonperturbative effects become dominant. The situation is less clear for TMD FFs, for which significantly larger differences among the extractions are observed. These discrepancies may reflect epistemic uncertainties associated with model assumptions, dataset selection, fitting strategies, and theoretical frameworks. Quantifying such uncertainties in a systematic manner will be an important goal for future studies. In addition, forthcoming high-precision measurements from BELLE II, the Jefferson Lab 12~GeV program and the future Electron-Ion Collider are expected to provide valuable constraints on the large-$\bt$ region, where present phenomenological uncertainties remain substantial.

\begin{figure}[h]
\centering
\includegraphics[width=0.48\textwidth]{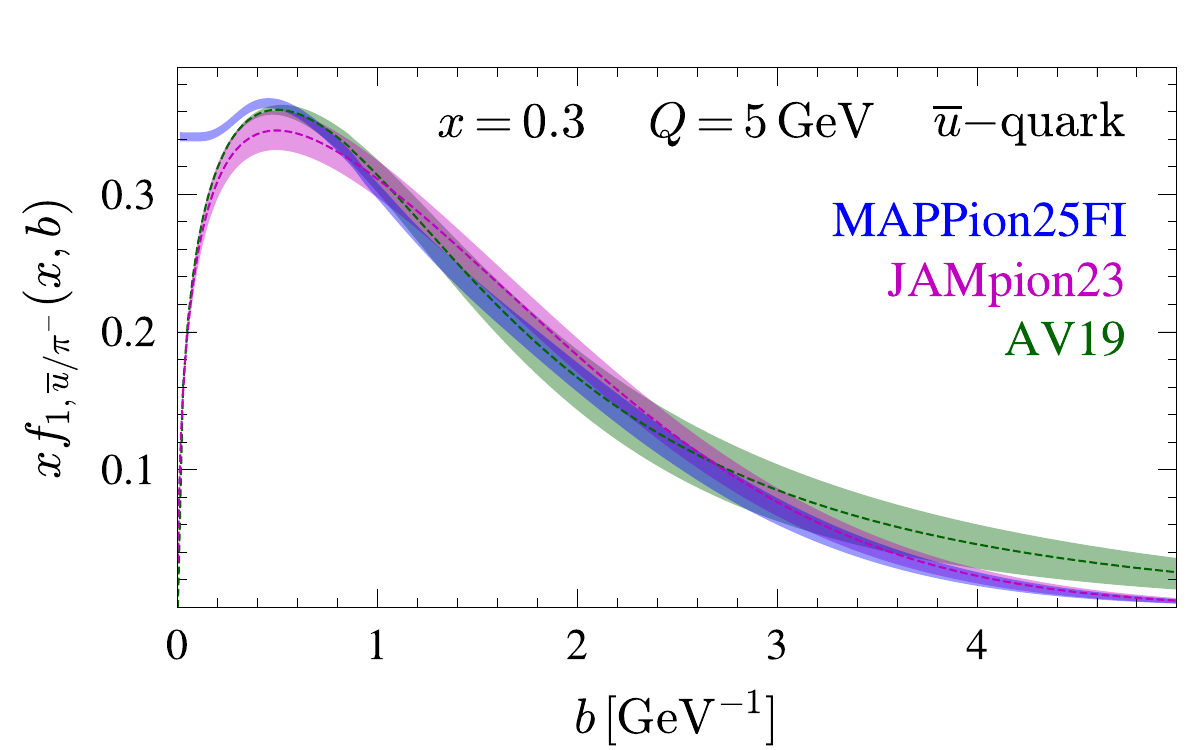}
\caption{\label{fig:TMDPDF_pion} Unpolarized pion TMD PDF for valence $\bar{u}$-quark in $\pi^-$ at $x=0.3$ and $Q=5$ GeV from MAPPion25~\cite{Rossi:2025pwh} (flavor independent), JAMpion23~\cite{Barry:2023qqh},  AV19~\cite{Vladimirov:2019bfa} as a function of $b$ (GeV$^{-1}$). The plot is courtesy of Valentin Moos.}
\end{figure}

The pion is the lightest hadron and plays a unique role in QCD as the pseudo-Goldstone boson associated with the spontaneous breaking of chiral symmetry. Determining its transverse momentum dependent parton distributions therefore provides insight into the interplay between confinement and dynamical chiral symmetry breaking. Unlike the nucleon, the pion is a spin-zero hadron and possesses a comparatively simple valence structure, consisting of a $\bar{u}$
  antiquark and a $d$ quark in the case of the $\pi^-$, making it an ideal laboratory for testing TMD factorization and nonperturbative QCD dynamics. Recent extractions of pion TMD PDFs from Drell-Yan data~\cite{Vladimirov:2019bfa,Cerutti:2022lmb,Barry:2023qqh,Rossi:2025pwh} have reached a level of precision that allows meaningful comparisons between different phenomenological approaches. As illustrated in Fig.~\ref{fig:TMDPDF_pion}, the various extractions exhibit good overall agreement over the kinematic range shown. Future high-precision pion-induced Drell--Yan measurements and lattice-QCD calculations are expected to further improve our understanding of the pion's three-dimensional momentum structure.

\begin{figure}[h]
\centering
\includegraphics[width=0.42\textwidth]{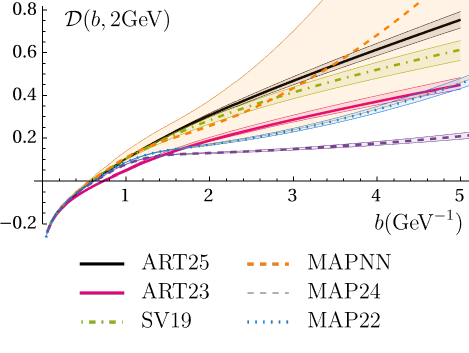}~~~~~~~~~~
\includegraphics[width=0.42\textwidth]{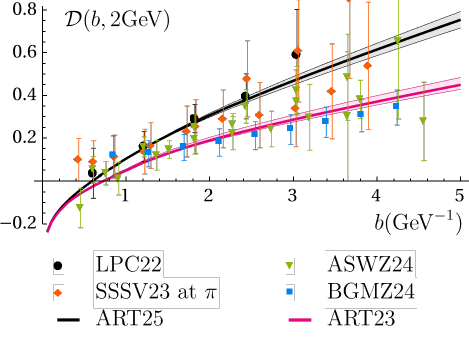}
\caption[]{\label{fig:CS-fits} {\bf Left panel:} Comparison of the extractions of Collins-Soper kernel, ${\cal D} \equiv -\tilde K/2$,  ART25~\cite{Moos:2025sal}, ART23~\cite{Moos:2023yfa}, SV19~\cite{Scimemi:2019cmh}, MAPNN~\cite{Bacchetta:2025ara}, MAP24~\cite{Bacchetta:2024qre}, and MAP22~\cite{Bacchetta:2022awv}.  {\bf Right panel:} Comparison of the lattice QCD computations performed in BGMZ24~\cite{Bollweg:2024zet}, ASWZ24~\cite{Avkhadiev:2023poz, Avkhadiev:2024mgd}, SSSV23~\cite{Shu:2023cot}, LPC22~\cite{LatticePartonLPC:2022eev} with extractions  ART25~\cite{Moos:2025sal} and ART23~\cite{Moos:2023yfa}. 
Figures are from Ref.~\cite{Moos:2025sal}.}
\end{figure}

A central nonperturbative ingredient in TMD evolution is the Collins--Soper evolution kernel, $\tilde K$. This universal quantity is independent of the scattering process and of the momentum fractions $x$ and $z$, and controls the scale evolution of all TMD PDFs and TMD FFs. Its precise determination has become one of the major objectives of contemporary TMD phenomenology. Furthermore, the large-$b_T$ behavior of $\tilde K$ has been related to properties of the QCD vacuum~\cite{Vladimirov:2020umg}, suggesting a deep connection between TMD evolution and the nonperturbative dynamics of confinement. Figure~\ref{fig:CS-fits} compares recent phenomenological extractions of the Collins--Soper kernel with lattice-QCD calculations. The various determinations are consistent in the perturbative region, where the kernel is calculable within perturbative QCD, providing an important validation of the TMD framework. At large $\bt$, however, the kernel becomes genuinely nonperturbative and a noticeable spread among the extractions remains. Further theoretical developments, lattice-QCD calculations, and high-precision experimental data will therefore be essential for determining its long-distance behavior. Recent lattice studies reaching the physical pion mass and continuum limit~\cite{LatticePartonLPC:2022eev,Avkhadiev:2023poz,Shu:2023cot,Avkhadiev:2024mgd,Bollweg:2024zet}, as well as the first joint lattice--phenomenology extraction of the Collins--Soper kernel~\cite{Avkhadiev:2025wps}, indicate that significant progress in constraining the large-$\bt$ region can be expected in the near future.

\begin{figure}[h]
  \begin{centering}
    \includegraphics[width=0.45\textwidth]{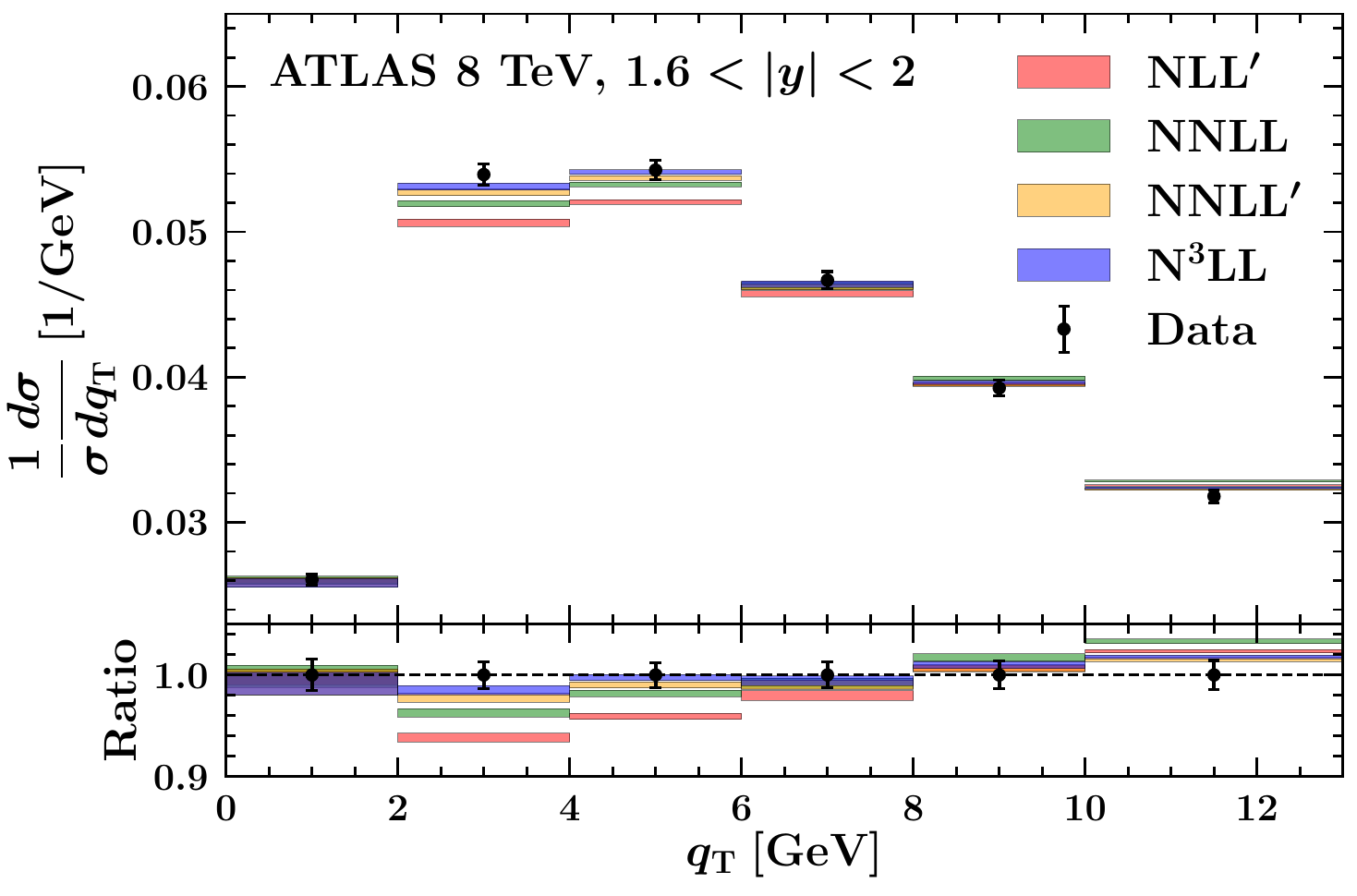}~~~~~~~~~~
    \includegraphics[width=0.42\textwidth]{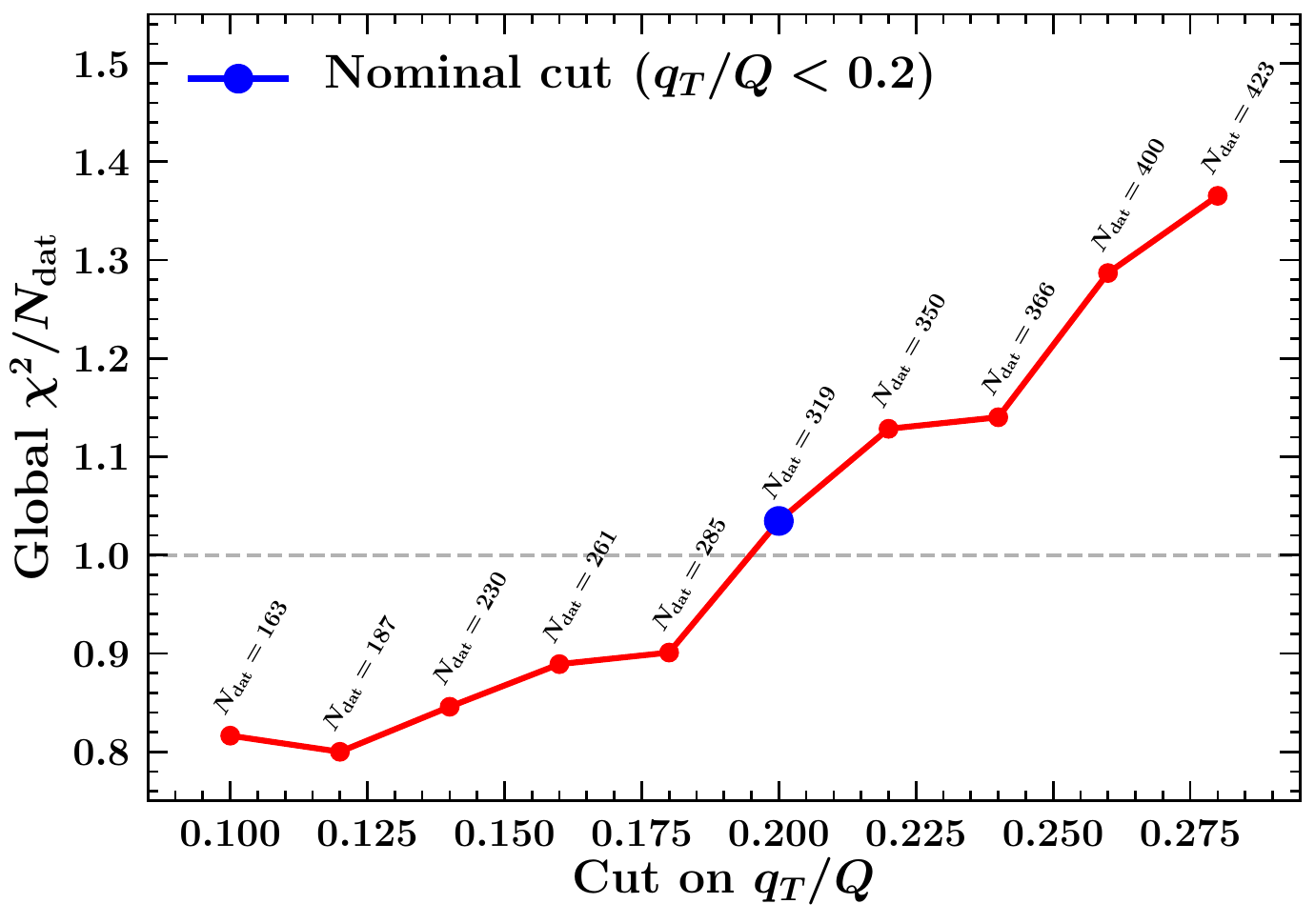}
    \caption{{\bf Left panel:} Comparison between experimental data for the ATLAS 8 TeV
      measurements~\cite{ATLAS:2015iiu} in the bin 66 GeV $<Q<$ 116 GeV and $1.6 < |y| < 2$ and the
      theoretical predictions obtained from PV19~\cite{Bacchetta:2019sam} to 
      perturbative orders 
      NLL$'$, NNLL, NNLL$'$, and N$^3$LL, see Ref.~\cite{Bacchetta:2019sam}. Non perturbative parameters were refitted at each perturbative order while the data selection remained the same for all fits.
      {\bf Right panel:} The global $\chi^2/N_{\rm dat}$ as a function of the cut
      on $q_T/Q$. The blue point corresponds to the reference cut $q_T /Q < 0.2$.
      Figures are from Ref.~\cite{Bacchetta:2019sam}.
      \label{fig:PerturbativeConvengence}}
  \end{centering}
\end{figure}

Global QCD analyses play a dual role in TMD phenomenology. In addition to extracting nonperturbative TMD distributions, they provide stringent tests of TMD factorization and the convergence of perturbative QCD calculations.
Figure~\ref{fig:PerturbativeConvengence} illustrates this point. The left panel shows the improved agreement with ATLAS Drell-Yan data~\cite{ATLAS:2015iiu} as higher-order perturbative contributions are included~\cite{Bacchetta:2019sam}, it illustrates the importance of higher-order corrections and provides evidence for the increasing perturbative stability of TMD predictions. The right panel presents the dependence of the global $\chi^2/N_{\rm dat}$ on the cut $q_T/Q$, thereby probing the kinematic region in which the TMD factorization framework is valid, $q_T \ll Q$, and provides a reliable description of the data. Such analyses are essential for establishing the theoretical precision and domain of applicability of modern TMD phenomenology.

We now turn to polarized TMDs and the phenomenology of spin-dependent asymmetries. Table~\ref{tab:polarized_TMD_extractions} summarizes representative extractions of polarized TMDs and related observables that will be discussed in the remainder of this section. The table illustrates the rapid development of the field, from early parton-model analyses of SIDIS data to modern global QCD studies incorporating SIDIS, Drell-Yan, vector-boson production, single-spin asymmetries in hadronic collisions, and, increasingly, information from lattice QCD. One can see from Table~\ref{tab:polarized_TMD_extractions} that particular phenomenological attention has been devoted to the transversity distributions. Together with the unpolarized distribution $f_1$, the collinear helicity distribution $g_1$ and the transversity distribution $h_1$ constitute the three leading-twist collinear parton distribution functions that completely characterize the quark structure of a spin-1/2 nucleon in the collinear limit. Their TMD counterparts provide a significantly richer description by incorporating information on the intrinsic transverse motion of partons and its correlations with nucleon and quark spin degrees of freedom. This richer structure gives rise to a variety of spin-dependent asymmetries that serve as powerful probes of nucleon tomography in the momentum space.

\begin{table*}[t]
\centering
\scriptsize
\renewcommand{\arraystretch}{1.15}

\begin{tabular}{|c|c|c|c|c|c|c|c|c|}
\hline
\rowcolor{lightgray}
\rowcolor{headergray}
\textbf{Analysis} &
\textbf{Accuracy} &
\textbf{$e^+e^-$} &
\textbf{SIDIS} &
\textbf{DY} &
\textbf{$W,Z$} &
\textbf{$A_N(pp)$} &
\textbf{Lattice} &
\textbf{Extracted} \\
\hline
\rowcolor{lightgray}
Efremov et al. 2004
\cite{Efremov:2004tp}
& parton model
& {\color{dimred}\boldxmark}
& {\color{olivegreen}\boldcmark}
& {\color{dimred}\boldxmark}
& {\color{dimred}\boldxmark}
& {\color{dimred}\boldxmark}
& {\color{dimred}\boldxmark}
& Sivers \\
\hline
\rowcolor{lightgray}
Anselmino et al. 2005
\cite{Anselmino:2005nn}
& parton model
& {\color{dimred}\boldxmark}
& {\color{olivegreen}\boldcmark}
& {\color{dimred}\boldxmark}
& {\color{dimred}\boldxmark}
& {\color{dimred}\boldxmark}
& {\color{dimred}\boldxmark}
& Sivers \\
\hline
\rowcolor{lightgray}
Wogelsang, Yuan 2005
\cite{Vogelsang:2005cs}
& parton model
& {\color{dimred}\boldxmark}
& {\color{olivegreen}\boldcmark}
& {\color{dimred}\boldxmark}
& {\color{dimred}\boldxmark}
& {\color{dimred}\boldxmark}
& {\color{dimred}\boldxmark}
& Sivers, Collins \\
\hline
\rowcolor{lightgray}
Collins et al 2005
\cite{Collins:2005ie}
& parton model
& {\color{dimred}\boldxmark}
& {\color{olivegreen}\boldcmark}
& {\color{dimred}\boldxmark}
& {\color{dimred}\boldxmark}
& {\color{dimred}\boldxmark}
& {\color{dimred}\boldxmark}
& Sivers \\
\hline
\rowcolor{lightgray}
Anselmino et al. 2005
\cite{Anselmino:2005ea}
& parton model
& {\color{dimred}\boldxmark}
& {\color{olivegreen}\boldcmark}
& {\color{dimred}\boldxmark}
& {\color{dimred}\boldxmark}
& {\color{dimred}\boldxmark}
& {\color{dimred}\boldxmark}
& Sivers \\
\hline
\rowcolor{lightgray}
Anselmino et al. 2007
\cite{Anselmino:2007fs}
& parton model
& {\color{olivegreen}\boldcmark}
& {\color{olivegreen}\boldcmark}
& {\color{dimred}\boldxmark}
& {\color{dimred}\boldxmark}
& {\color{dimred}\boldxmark}
& {\color{dimred}\boldxmark}
& Transversity, Collins FF \\
\hline
\rowcolor{lightgray}
Anselmino et al. 2008
\cite{Anselmino:2008jk}
& parton model
& {\color{olivegreen}\boldcmark}
& {\color{olivegreen}\boldcmark}
& {\color{dimred}\boldxmark}
& {\color{dimred}\boldxmark}
& {\color{dimred}\boldxmark}
& {\color{dimred}\boldxmark}
& Transversity, Collins FF \\
\hline

\rowcolor{lightgray}
Anselmino et al. 2008
\cite{Anselmino:2008sga}
& parton model
& {\color{dimred}\boldxmark}
& {\color{olivegreen}\boldcmark}
& {\color{dimred}\boldxmark}
& {\color{dimred}\boldxmark}
& {\color{dimred}\boldxmark}
& {\color{dimred}\boldxmark}
& Sivers \\
\hline
\rowcolor{lightgray}
Zhang, Lu, Ma 2009
\cite{Zhang:2008nu}
& parton model
& {\color{dimred}\boldxmark}
& {\color{dimred}\boldxmark}
& {\color{olivegreen}\boldcmark}
& {\color{dimred}\boldxmark}
& {\color{dimred}\boldxmark}
& {\color{dimred}\boldxmark}
& Boer-Mulders \\
\hline
\rowcolor{lightgray}
Barone, Melis, Prokudin 2009
\cite{Barone:2009hw}
& parton model
& {\color{dimred}\boldxmark}
& {\color{olivegreen}\boldcmark}
& {\color{dimred}\boldxmark}
& {\color{dimred}\boldxmark}
& {\color{dimred}\boldxmark}
& {\color{dimred}\boldxmark}
& Boer-Mulders \\
\hline
\rowcolor{lightgray}
Lu, Schmidt 2009
\cite{Lu:2009ip}
& parton model
& {\color{dimred}\boldxmark}
& {\color{dimred}\boldxmark}
& {\color{olivegreen}\boldcmark}
& {\color{dimred}\boldxmark}
& {\color{dimred}\boldxmark}
& {\color{dimred}\boldxmark}
& Boer-Mulders \\
\hline

\rowcolor{lightgray}
Barone, Melis, Prokudin 2010
\cite{Barone:2010gk}
& parton model
& {\color{dimred}\boldxmark}
& {\color{olivegreen}\boldcmark}
& {\color{olivegreen}\boldcmark}
& {\color{dimred}\boldxmark}
& {\color{dimred}\boldxmark}
& {\color{dimred}\boldxmark}
& Boer-Mulders \\
\hline
\rowcolor{lightgray}
Bacchetta, Radici 2011
\cite{Bacchetta:2011gx}
& parton model
& {\color{dimred}\boldxmark}
& {\color{olivegreen}\boldcmark}
& {\color{dimred}\boldxmark}
& {\color{dimred}\boldxmark}
& {\color{dimred}\boldxmark}
& {\color{dimred}\boldxmark}
& Sivers \\
\hline
\rowcolor{lightgray}
Anselmino et al. 2012
\cite{Anselmino:2012aa}
& LO-NLL
& $\color{red}\times$
& {\color{olivegreen}\boldcmark}
& {\color{dimred}\boldxmark}
& {\color{dimred}\boldxmark}
& {\color{dimred}\boldxmark}
& {\color{dimred}\boldxmark}
& Sivers \\
\hline
\rowcolor{lightgray}
Anselmino et al. 2013
\cite{Anselmino:2013vqa}
& parton model
& {\color{olivegreen}\boldcmark}
& {\color{olivegreen}\boldcmark}
& {\color{dimred}\boldxmark}
& {\color{dimred}\boldxmark}
& {\color{dimred}\boldxmark}
& {\color{dimred}\boldxmark}
& Transversity, Collins FF \\
\hline
\rowcolor{lightgray}
Anselmino et al. 2015
\cite{Anselmino:2015sxa}
& parton model
& {\color{olivegreen}\boldcmark}
& {\color{olivegreen}\boldcmark}
& {\color{dimred}\boldxmark}
& {\color{dimred}\boldxmark}
& {\color{dimred}\boldxmark}
& {\color{dimred}\boldxmark}
& Transversity, Collins FF \\
\hline
\rowcolor{lightgray}
Lefky, Prokudin 2015
\cite{Lefky:2014eia}
& parton model
& {\color{dimred}\boldxmark}
& {\color{olivegreen}\boldcmark}
& {\color{dimred}\boldxmark}
& {\color{dimred}\boldxmark}
& {\color{dimred}\boldxmark}
& {\color{dimred}\boldxmark}
& Pretzelosity \\
\hline
\rowcolor{lightgray}
Kang et al. 2015
\cite{Kang:2015msa,Kang:2014zza}
& NLO-NLL
& {\color{olivegreen}\boldcmark}
& {\color{olivegreen}\boldcmark}
& {\color{dimred}\boldxmark}
& {\color{dimred}\boldxmark}
& {\color{dimred}\boldxmark}
& {\color{dimred}\boldxmark}
& Transversity, Collins FF \\
\hline
\rowcolor{lightgray}
Barone et al. 2015
\cite{Barone:2015ksa}
& parton model
& {\color{dimred}\boldxmark}
& {\color{olivegreen}\boldcmark}
& {\color{dimred}\boldxmark}
& {\color{dimred}\boldxmark}
& {\color{dimred}\boldxmark}
& {\color{dimred}\boldxmark}
& Boer-Mulders \\
\hline
\rowcolor{lightgray}
Anselmino et al. 2015
\cite{Anselmino:2015sxa}
& parton model
& {\color{olivegreen}\boldcmark}
& {\color{dimred}\boldxmark}
& {\color{dimred}\boldxmark}
& {\color{dimred}\boldxmark}
& {\color{dimred}\boldxmark}
& {\color{dimred}\boldxmark}
& pion Collins-FF \\
\hline
\rowcolor{lightgray}
Anselmino et al. 2015
\cite{Anselmino:2015fty}
& parton model
& {\color{olivegreen}\boldcmark}
& {\color{dimred}\boldxmark}
& {\color{dimred}\boldxmark}
& {\color{dimred}\boldxmark}
& {\color{dimred}\boldxmark}
& {\color{dimred}\boldxmark}
& Kaon Collins-FF \\
\hline

\rowcolor{lightgray}
Anselmino et al. 2017
\cite{Anselmino:2016uie}
& parton model
& {\color{dimred}\boldxmark}
& {\color{olivegreen}\boldcmark}
& {\color{olivegreen}\boldcmark}
& {\color{dimred}\boldxmark}
& {\color{dimred}\boldxmark}
& {\color{dimred}\boldxmark}
& Sivers \\
\hline
\rowcolor{lightgray}
Lin et al. 2018
\cite{Lin:2017stx}
& parton model
& {\color{olivegreen}\boldcmark}
& {\color{olivegreen}\boldcmark}
& {\color{dimred}\boldxmark}
& {\color{dimred}\boldxmark}
& {\color{dimred}\boldxmark}
& {\color{olivegreen}\boldcmark}
& Transversity, Collins FF \\
\hline
\rowcolor{lightgray}
Christova, Kotlorz, Leader 2020
\cite{Christova:2020ahe}
& parton model
& {\color{dimred}\boldxmark}
& {\color{olivegreen}\boldcmark}
& {\color{dimred}\boldxmark}
& {\color{dimred}\boldxmark}
& {\color{dimred}\boldxmark}
& {\color{dimred}\boldxmark}
& Boer-Mulders \\
\hline
\rowcolor{lightgray}
D'Alesio et al. 2020
\cite{DAlesio:2020vtw}
& parton model
& {\color{olivegreen}\boldcmark}
& {\color{olivegreen}\boldcmark}
& {\color{dimred}\boldxmark}
& {\color{dimred}\boldxmark}
& {\color{dimred}\boldxmark}
& {\color{dimred}\boldxmark}
& Transversity, Collins FF \\
\hline
\rowcolor{lightgray}
Cammarota et al. 2020
\cite{Cammarota:2020qcw}
& parton model
& {\color{olivegreen}\boldcmark}
& {\color{olivegreen}\boldcmark}
& {\color{olivegreen}\boldcmark}
& {\color{olivegreen}\boldcmark}
& {\color{olivegreen}\boldcmark}
& {\color{dimred}\boldxmark}
& Transversity, Sivers, Collins \\
\hline
\rowcolor{lightgray}
Bacchetta et al. 2020
\cite{Bacchetta:2020gko}
& NLO-NNLL
& {\color{dimred}\boldxmark}
& {\color{olivegreen}\boldcmark}
& {\color{olivegreen}\boldcmark}
& {\color{olivegreen}\boldcmark}
& {\color{dimred}\boldxmark}
& {\color{dimred}\boldxmark}
& Sivers \\
\hline
\rowcolor{lightgray}
Echevarria et al. 2021
\cite{Echevarria:2020hpy}
& NLO-NNLL
& {\color{dimred}\boldxmark}
& {\color{olivegreen}\boldcmark}
& {\color{olivegreen}\boldcmark}
& {\color{olivegreen}\boldcmark}
& {\color{dimred}\boldxmark}
& {\color{dimred}\boldxmark}
& Sivers \\
\hline
\rowcolor{lightgray}
Bhattacharya et al. 2021
\cite{Bhattacharya:2021twu}
& parton model
& {\color{dimred}\boldxmark}
& {\color{olivegreen}\boldcmark}
& {\color{dimred}\boldxmark}
& {\color{dimred}\boldxmark}
& {\color{dimred}\boldxmark}
& {\color{dimred}\boldxmark}
& Worm-gear TMD $g_{1T}^{\perp}$ \\
\hline
\rowcolor{lightgray}
Bury, Prokudin, Vladimirov 2021
\cite{Bury:2020vhj,Bury:2021sue}
& NLO-N3LL
& {\color{dimred}\boldxmark}
& {\color{olivegreen}\boldcmark}
& {\color{olivegreen}\boldcmark}
& {\color{olivegreen}\boldcmark}
& {\color{dimred}\boldxmark}
& {\color{dimred}\boldxmark}
& Sivers \\
\hline
\rowcolor{lightgray}
Gamberg et al. 2022, JAM3D
\cite{Gamberg:2022kdb}
& parton model
& {\color{olivegreen}\boldcmark}
& {\color{olivegreen}\boldcmark}
& {\color{olivegreen}\boldcmark}
& {\color{olivegreen}\boldcmark}
& {\color{olivegreen}\boldcmark}
& {\color{olivegreen}\boldcmark}
& Transversity, Sivers, Collins \\
\hline
\rowcolor{lightgray}
Zheng et al. 2022
\cite{Zeng:2022lbo}
& NLO-NNLL
& {\color{dimred}\boldxmark}
& {\color{olivegreen}\boldcmark}
& {\color{olivegreen}\boldcmark}
& {\color{dimred}\boldxmark}
& {\color{dimred}\boldxmark}
& {\color{dimred}\boldxmark}
& Sivers \\
\hline
\rowcolor{lightgray}
Horstmann, Schafer, Vladimirov 2022
\cite{Horstmann:2022xkk}
& NLO-N3LL
& {\color{dimred}\boldxmark}
& {\color{olivegreen}\boldcmark}
& {\color{dimred}\boldxmark}
& {\color{dimred}\boldxmark}
& {\color{dimred}\boldxmark}
& {\color{dimred}\boldxmark}
& Worm-gear TMD $h_{1L}^{\perp}$ \\
\hline
\rowcolor{lightgray}
Zheng et al. 2023
\cite{Zeng:2023nnb}
& NLO-NNLL
& {\color{olivegreen}\boldcmark}
& {\color{olivegreen}\boldcmark}
& {\color{olivegreen}\boldcmark}
& {\color{dimred}\boldxmark}
& {\color{dimred}\boldxmark}
& {\color{dimred}\boldxmark}
& Transversity, Collins FF \\
\hline
\rowcolor{lightgray}
Fernando et al. 2023
\cite{Fernando:2023obn}
& parton model
& {\color{dimred}\boldxmark}
& {\color{olivegreen}\boldcmark}
& {\color{olivegreen}\boldcmark}
& {\color{dimred}\boldxmark}
& {\color{dimred}\boldxmark}
& {\color{dimred}\boldxmark}
& Sivers \\
\hline
\rowcolor{lightgray}
Zheng et al. 2024
\cite{Zeng:2024gun}
& NLO-NNLL
& {\color{olivegreen}\boldcmark}
& {\color{olivegreen}\boldcmark}
& {\color{olivegreen}\boldcmark}
& {\color{dimred}\boldxmark}
& {\color{dimred}\boldxmark}
& {\color{dimred}\boldxmark}
& Transversity, Sivers, Collins FF \\
\hline
\rowcolor{lightgray}
Yang et al. 2024
\cite{Yang:2024drd}
& NLO-NLL
& {\color{dimred}\boldxmark}
& {\color{olivegreen}\boldcmark}
& {\color{dimred}\boldxmark}
& {\color{dimred}\boldxmark}
& {\color{dimred}\boldxmark}
& {\color{dimred}\boldxmark}
& Helicity \\
\hline
\rowcolor{lightgray}
Yang et al. 2024
\cite{Yang:2024bfz}
& NLO-NLL
& {\color{dimred}\boldxmark}
& {\color{olivegreen}\boldcmark}
& {\color{dimred}\boldxmark}
& {\color{dimred}\boldxmark}
& {\color{dimred}\boldxmark}
& {\color{dimred}\boldxmark}
& Worm-gear TMD $h_{1L}^{\perp}$ \\
\hline
\rowcolor{lightgray}
Bacchetta et al. 2024
\cite{Bacchetta:2024yzl}
& NLO-NNLL
& {\color{dimred}\boldxmark}
& {\color{olivegreen}\boldcmark}
& {\color{dimred}\boldxmark}
& {\color{dimred}\boldxmark}
& {\color{dimred}\boldxmark}
& {\color{dimred}\boldxmark}
& Helicity \\
\hline

\end{tabular}

\caption{
Representative phenomenological extractions of polarized TMDs and related observables, indicating perturbative accuracy, experimental processes included in the analyses, lattice-QCD input, and the distributions extracted.
}
\label{tab:polarized_TMD_extractions}
\end{table*}

Collinear helicity distributions have been extracted in a number of global QCD analyses; see Refs.~\cite{Nocera:2014gqa,Ethier:2020way,Bertone:2024taw,Borsa:2024mss,Hunt-Smith:2024khs,Cocuzza:2025qvf} for recent determinations. The main qualitative features are now well established. The helicity distribution is large and positive for up quarks and large and negative for down quarks, indicating a strong correlation between the quark spin and the nucleon spin. The corresponding antiquark helicity distributions are significantly smaller in magnitude, with evidence for a positive polarized light-quark sea, $\Delta \bar{u}>0$ and $\Delta \bar{d}<0$, although sizable uncertainties remain. The polarized gluon distribution is found to be positive~\cite{deFlorian:2024utd,Hunt-Smith:2024khs,Cocuzza:2025qvf} in the kinematic region constrained by current data and provides a non-negligible contribution to the proton spin.

The corresponding transverse momentum dependent helicity distribution, $g_1(x,k_T)$, has received considerably less phenomenological attention than its collinear counterpart, largely because existing polarized SIDIS data provide only limited sensitivity to its transverse-momentum dependence.  The analysis of Ref~\cite{Bacchetta:2024yzl} reported that even though the limited number of data points leads to significant uncertainties, the data are consistent with an interpretation in which the helicity distributions are narrower in transverse momentum than the unpolarized TMD distributions.

The transversity distribution and the Collins fragmentation function occupy a central place in modern TMD phenomenology. Their simultaneous extraction from combined analyses of SIDIS and $e^+e^-$ annihilation data has become one of the major achievements of the field~\cite{Anselmino:2007fs,Anselmino:2008jk,Anselmino:2013vqa,Anselmino:2015sxa,Kang:2014zza,Kang:2015msa,DAlesio:2020vtw}. The chiral-odd nature of both functions makes them complementary probes of the transverse spin structure of the nucleon and provides the cleanest experimental access to the transversity distribution. More recent analyses have incorporated lattice-QCD constraints~\cite{Lin:2017stx} and combined SIDIS, Drell--Yan, vector-boson production, and proton--proton spin asymmetries within global QCD analyses~\cite{Cammarota:2020qcw,Gamberg:2022kdb,Zeng:2023nnb,Zeng:2024gun}. These studies have led to increasingly precise determinations of the flavor dependence of transversity and of the nucleon tensor charge.

Transversity, $h_1$, describes the distribution of transversely polarized quarks inside a transversely polarized nucleon and is a difference of transverse-spin densities, rather than an individual probability~\cite{Jaffe:1991kp}. The notion of transversity was first introduced in the context of hadron--hadron scattering by Goldstein and Moravcsik~\cite{Goldstein:1974ym}, while its role as a leading-twist parton distribution function was established by Ralston and Soper in their pioneering study of polarized Drell--Yan scattering~\cite{Ralston:1979ys}. Together with the unpolarized distribution $f_1$ and the helicity distribution $g_1$, transversity completes the set of three leading-twist collinear PDFs describing the quark structure of a spin-$1/2$ hadron.

The transversity distribution is directly related to another fundamental property of the nucleon - the tensor charge,
\begin{align}
\delta q(\mu)=\int_0^1 dx\, h_1^{q_v}(x;\mu),
\end{align}
where $h_1^{q_v}=h_1^q-h_1^{\bar q}$ denotes the valence transversity distribution. The isovector tensor charge,
$g_T=\delta u-\delta d$, plays a central role in hadron structure studies and provides an important benchmark for lattice-QCD calculations. Furthermore, precise knowledge of the tensor charges is essential for constraining tensor interactions in precision studies of neutron and nuclear $\beta$ decays and for relating quark electric dipole moments to the nucleon electric dipole moment in searches for physics beyond the Standard Model~\cite{Herczeg:2001vk,Erler:2004cx,Cirigliano:2013xha,Courtoy:2015haa,Bhattacharya:2016zcn,Yamanaka:2017mef,Gonzalez-Alonso:2018omy,Smail:2021hza}.

A comprehensive theoretical framework for transversity was developed by Jaffe and Ji~\cite{Jaffe:1991kp}. The QCD evolution of transversity was first derived at leading order by Artru and Mekhfi~\cite{Artru:1989zv}, while the positivity bound now known as the Soffer inequality was established by Soffer~\cite{Soffer:1994ww} and subsequently shown to be preserved under both leading- and next-to-leading-order QCD evolution~\cite{Barone:1997fh,Vogelsang:1997ak}. The chiral-odd nature of transversity prevents it from contributing to observables by itself and requires it to couple to another chiral-odd function. In SIDIS~\footnote{If two hadrons are observed in the final state, the transversity distribution can also be accessed through chiral-odd dihadron fragmentation functions. This complementary approach has become the subject of an extensive theoretical, experimental, and phenomenological program; see, for example, Refs.~\cite{Courtoy:2012ry,Radici:2015mwa,Radici:2018iag,Cocuzza:2023oam,Cocuzza:2023vqs}.}, this role is played by the Collins fragmentation function, leading to the Collins asymmetry
\begin{equation}
    A_{UT}^{\sin(\phi_h+\phi_S)}
    \equiv
    \frac{F_{UT}^{\sin(\phi_h+\phi_S)}}{F_{UU,T}}\,.
\end{equation}
The corresponding structure function, $F_{UT}^{\sin(\phi_h+\phi_S)}$, is given by the convolution of the transversity distribution $h_1$ with the Collins fragmentation function $H_1^\perp$. 

The process dependence of naive time-reversal-odd TMD PDFs contrasts with the universality properties of TMD fragmentation functions. In particular, the Collins fragmentation function does not exhibit a sign reversal~\cite{Metz:2002iz,Collins:2004nx} between SIDIS and electron–positron annihilation as well as in proton-proton collisions~\cite{Yuan:2007nd}. This property provides the theoretical foundation for combined analyses of these processes aimed at extracting the transversity distribution and the Collins fragmentation function and motivated a broad experimental and phenomenological program based on complementary reactions.  The transversity distribution and the Collins fragmentation function have been extracted primarily from combined analyses of SIDIS and $e^+e^-$ annihilation data~\cite{Anselmino:2007fs,Anselmino:2008jk,Anselmino:2013vqa,Anselmino:2015sxa,Kang:2014zza,Kang:2015msa,DAlesio:2020vtw}. Complementary determinations have been obtained from dihadron production through interference fragmentation functions~\cite{Radici:2015mwa,Radici:2018iag,Cocuzza:2023oam,Cocuzza:2023vqs} and from proton--proton spin asymmetries within the collinear twist-3 formalism~\cite{Metz:2012ct,Kanazawa:2014dca,Gamberg:2017gle,Cammarota:2020qcw,Gamberg:2022kdb}. Recent global analyses have further incorporated lattice-QCD  constraints~\cite{Lin:2017stx,Cammarota:2020qcw,Gamberg:2022kdb,Cocuzza:2023oam,Cocuzza:2023vqs} and simultaneously described SIDIS, Drell--Yan, vector-boson production, and proton--proton data~\cite{Cammarota:2020qcw,Gamberg:2022kdb,Zeng:2023nnb,Zeng:2024gun}, leading to increasingly precise determinations of the flavor dependence of transversity and of the nucleon tensor charge.

\begin{figure}[t]
\includegraphics[width=0.63\textwidth]{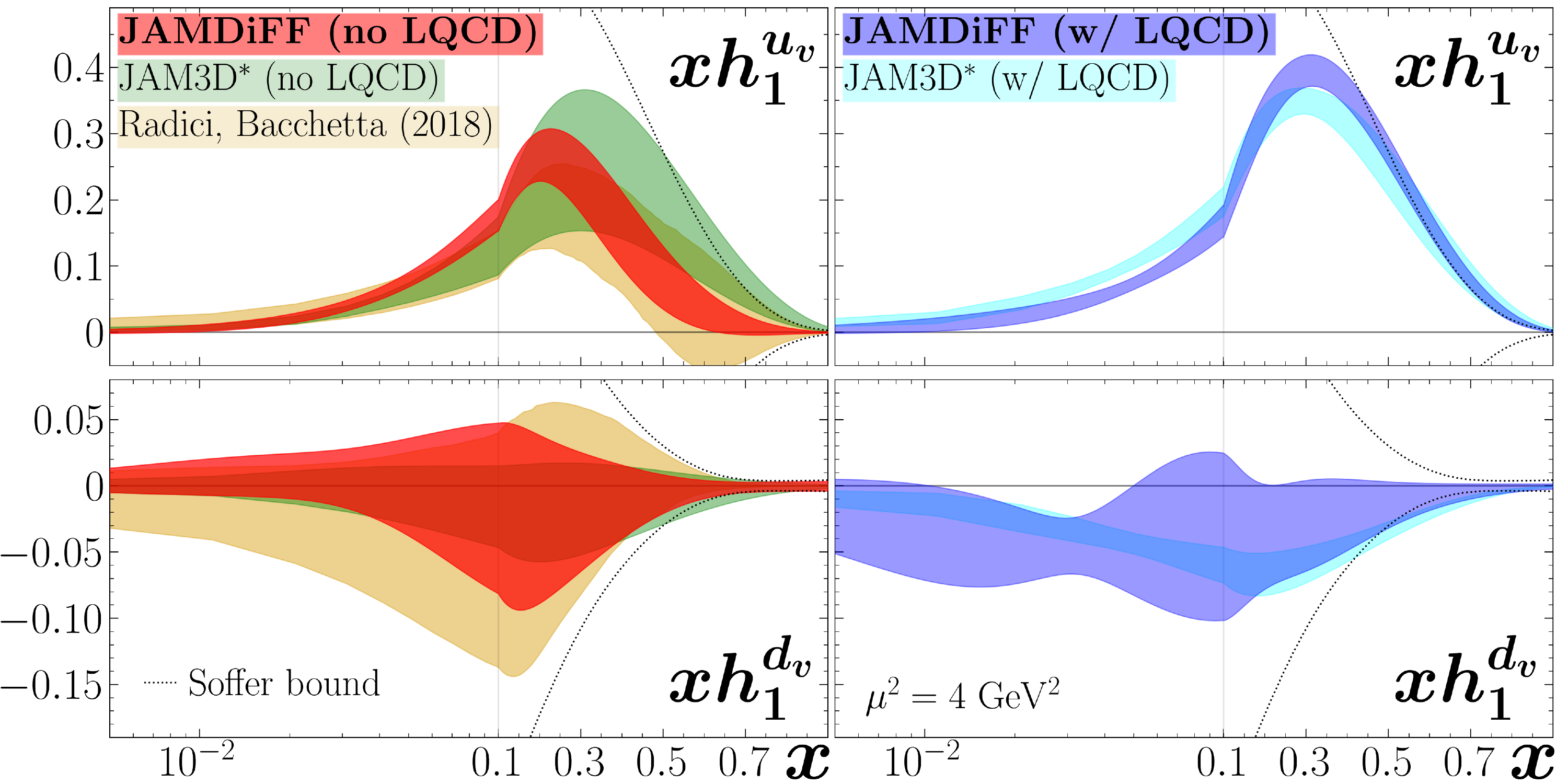}~~~
\includegraphics[width=0.33\textwidth]{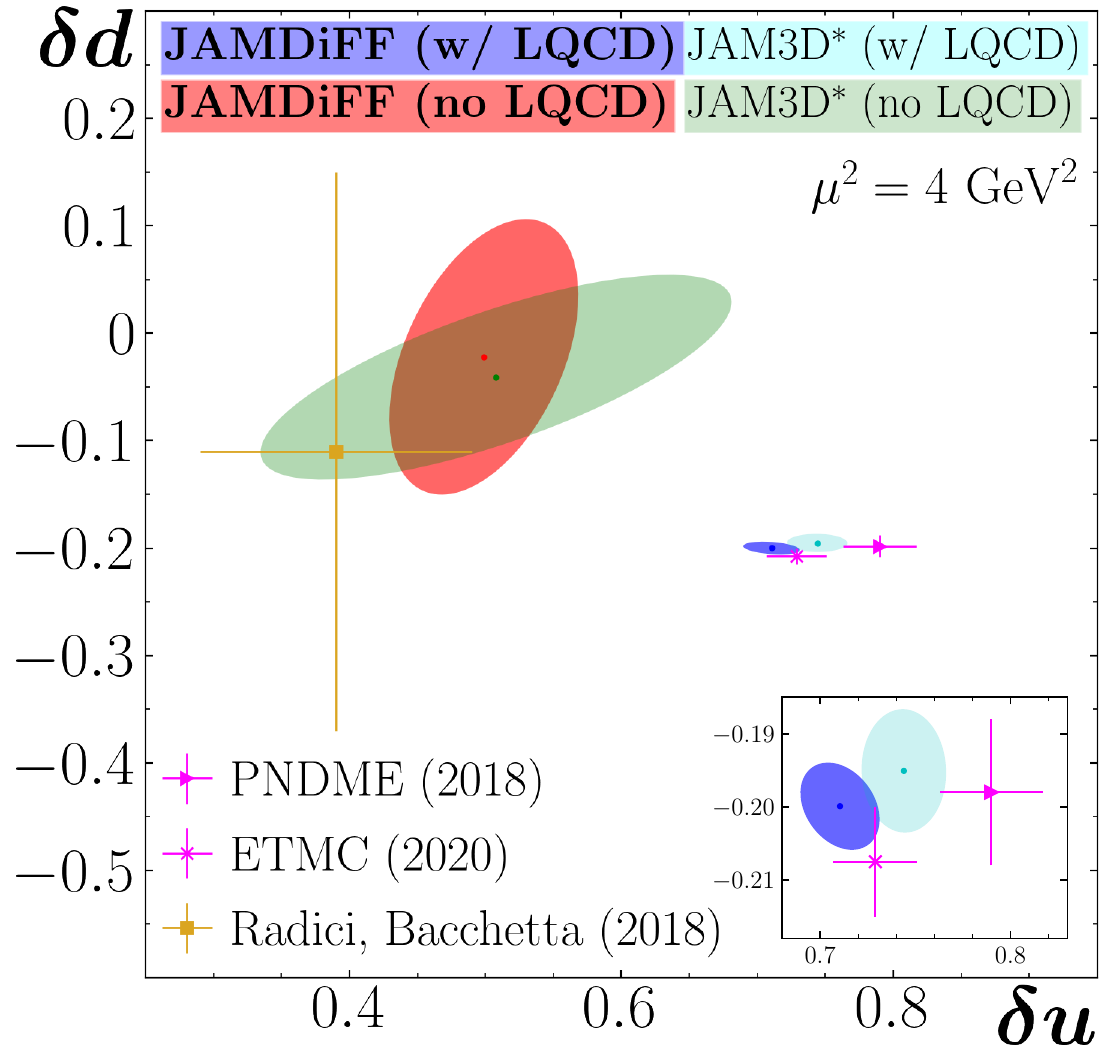}
\caption{
{\bf Left panel:} Transversity PDFs $x h_1^{u_v}$ (top row) and $x h_1^{d_v}$ (bottom row) as functions of $x$ at the scale $\mu^2=4~\mathrm{GeV}^2$. The JAMDiFF results~\cite{Cocuzza:2023oam} are shown at the $1\sigma$ level both without (red) and with (blue) lattice-QCD constraints and are compared with the JAM3D$^*$ analysis~\cite{Gamberg:2022kdb}, shown at the $1\sigma$ level without (green) and with (cyan) lattice-QCD constraints, as well as with the RB18 extraction~\cite{Radici:2018iag} (gold, 90\% confidence level). The dashed black lines indicate the Soffer bound.
{\bf Right panel:} Tensor charges $\delta u$ and $\delta d$ at the scale $\mu^2=4~\mathrm{GeV}^2$. Results from JAMDiFF~\cite{Cocuzza:2023oam} and JAM3D$^*$~\cite{Gamberg:2022kdb}, with and without lattice-QCD constraints, are compared with the RB18 extraction~\cite{Radici:2018iag} and lattice-QCD calculations~\cite{Gupta:2018qil,Gupta:2018lvp,Alexandrou:2019brg}. The inset enlarges the region containing the lattice-QCD results together with the JAMDiFF and JAM3D$^*$ fits including lattice constraints. Figures are from Ref.~\cite{Cocuzza:2023oam}.
}
\label{f.tpdfs}
\end{figure}

Transversity valence distributions are shown in the left panel of Fig.~\ref{f.tpdfs}, where the results of the JAMDiFF~\cite{Cocuzza:2023oam}, JAM3D$^*$~\footnote{To facilitate a direct comparison with JAMDiFF~\cite{Cocuzza:2023oam}, the JAM3D analysis of Ref.~\cite{Gamberg:2022kdb} was updated to include antiquark transversity PDFs (assuming $h_1^{\bar d}=-h_1^{\bar u}$) together with theoretical constraints on the small-$x$ behavior. The updated fit is referred to as JAM3D$^*$.}~\cite{Gamberg:2022kdb} and Radici and Bacchetta RB18~\cite{Radici:2018iag} analyses are compared. JAMDiFF and JAM3D$^*$ analyses incorporate the available experimental data (sensitive do dihadron fragmentation functions for JAMDiFF and to TMDs in JAM3D$^*$) together with theoretical constraints on the small- and large-$x$ behavior of the transversity distributions. In addition, fits including lattice-QCD determinations of the tensor charges from ETMC~\cite{Alexandrou:2019brg} and PNDME~\cite{Gupta:2018lvp} were performed. It was found that the lattice constraints can be accommodated while preserving an excellent description of the experimental data. The extractions agree on the signs and magnitudes for $u$- and $d$-quark transversities, $h_1^u>0$ and $h_1^d<0$, while the corresponding antiquark transversity distributions are significantly smaller in magnitude with sizable uncertainties.

The right panel of Fig.~\ref{f.tpdfs} compares the corresponding 
tensor charges extracted by JAMDiFF and JAM3D$^*$, both with 
and without lattice-QCD constraints, together with the RB18 
extraction of Radici and Bacchetta~\cite{Radici:2018iag}, which 
did not include lattice QCD information. The inset highlights 
the comparison between the extractions incorporating 
lattice-QCD constraints and the lattice-QCD determinations 
themselves. Both JAMDiFF and JAM3D$^*$ reproduce the lattice-QCD 
results for the down-quark tensor charge, $\delta d$, while 
the extracted up-quark tensor charge, $\delta u$, is consistent 
with the ETMC determination but remains lower than the value 
reported by PNDME. The comparison of extractions based solely 
on experimental data with lattice-QCD determinations suggests 
a potential tension between the two. This tension may reflect 
limitations of the phenomenological parametrizations, 
uncertainties associated with extrapolations into kinematic 
regions not constrained by experimental data, or underestimated 
uncertainties in either the phenomenological extractions or 
the lattice QCD calculations. Future high-precision 
measurements from the Jefferson Lab 12~GeV program, the 
Electron-Ion Collider, and Belle~II are expected to improve 
substantially the determination of transversity and the tensor 
charges. Together with increasingly precise lattice-QCD 
calculations, these measurements will enable more stringent 
tests of the consistency between phenomenological and 
first-principles determinations, as well as of the universality 
of transversity distributions extracted from different 
scattering processes.

The Collins fragmentation function satisfies the Sch\"afer--Teryaev sum rule~\cite{Schafer:1999kn,Meissner:2010cc}, which follows from the conservation of the total transverse momentum generated during the fragmentation of a transversely polarized quark. This sum rule provides a fundamental theoretical constraint on phenomenological parametrizations of the Collins function. While present experimental measurements are largely limited to pions, future studies of kaons and other identified hadrons will allow increasingly stringent tests of the Sch\"afer--Teryaev sum rule and of the universality of the Collins mechanism.

Hadronization, the transition from colored quarks and gluons to colorless hadrons, is one of the fundamental nonperturbative phenomena of QCD. Transverse momentum dependent fragmentation functions (TMD FFs) provide a three-dimensional description of this process by encoding correlations between the momentum and spin of the fragmenting parton and those of the produced hadron. Together with TMD PDFs, they constitute essential ingredients of the TMD factorization formalism and play a central role in the interpretation of SIDIS, $e^+e^-$ annihilation, and hadron--hadron collision data. A comprehensive review of fragmentation functions is given in Ref.~\cite{Metz:2016swz}. Recent global QCD analyses of unpolarized TMD FFs~\cite{Bacchetta:2022awv,Moos:2025sal} (see also the comparison in the right panel of Fig.~\ref{fig:TMDPDF_MAP}) and of the Collins fragmentation function~\cite{Anselmino:2015sxa,Kang:2015msa,DAlesio:2020vtw,Gamberg:2022kdb} have substantially improved our understanding of the hadronization process and provided increasingly precise constraints on the spin dependence of fragmentation.

\begin{figure}[h!] 
\centering 
\includegraphics[width=0.85\textwidth]{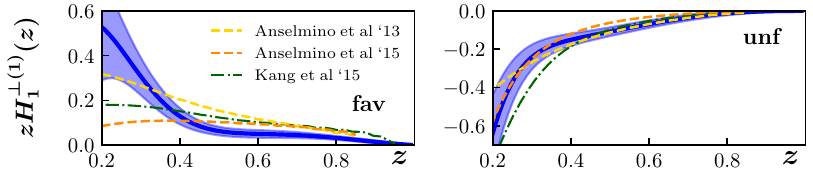} 
\caption{The extracted favorite and unfavorable Collins FFs $H_1^{\perp(1)}(z)$ at $Q^2=4$ GeV$^2$ from JAM3D~\cite{Gamberg:2022kdb} global analysis (blue solid curves with 1$\sigma$ CL error bands) compared to the functions from Anselmino et al. 2013 \cite{Anselmino:2013vqa}, Anselmino et al. 2015 \cite{Anselmino:2015sxa}, and Kang et al. 2015 \cite{Kang:2015msa,Kang:2014zza}. The figure is from Ref.~\cite{Gamberg:2022kdb}. } 
\label{f:qcf_comparison} 
\end{figure}

A comparison of the Collins fragmentation functions extracted by JAM3D~\cite{Gamberg:2022kdb}, Anselmino {\it et al.}~\cite{Anselmino:2013vqa,Anselmino:2015sxa}, and Kang {\it et al.}~\cite{Kang:2014zza,Kang:2015msa} is shown in Fig.~\ref{f:qcf_comparison}. The quantity displayed is the first transverse moment,
\begin{align}
H_1^{\perp(1)}(z)=
\int\! d^2 p_T\,
\frac{p_T^{2}}{2z^2M_h^2}\,
H_1^\perp(z,p_T^{2})\,,
\end{align}
The appropriately renormalized first transverse moment of the Collins function is related to a collinear twist-3 fragmentation correlator that enters both the small-$b_T$ matching of the Collins function and the collinear twist-3 description of transverse single-spin asymmetries. It also enters the collinear twist-3 factorization formalism for transverse-spin asymmetries in hadron--hadron collisions, thereby providing an important connection between the TMD and collinear descriptions of spin phenomena.

Phenomenological analyses typically distinguish between favored fragmentation channels (for example, $u\to\pi^+$) and unfavored channels (such as $u\to\pi^-$). As illustrated in Fig.~\ref{f:qcf_comparison}, all modern extractions consistently find favored and unfavored Collins fragmentation functions with comparable magnitudes but opposite signs. This remarkable pattern is supported by several theoretical models~\cite{Boussarie:2023izj} and has emerged as one of the robust features of the spin-dependent hadronization process.

\section{Sivers functions, Boer-Mulders functions, ``worm-gear" functions, and pretzelosity}
\label{sec:pol}

The Sivers function $f_{1T}^\perp$~\cite{Sivers:1989cc} describes the correlation between the intrinsic transverse motion of partons and the transverse polarization of the nucleon. It generates a dipole-like distortion of parton distributions in momentum space and is closely related to spin--orbit correlations and partonic orbital angular momentum inside the nucleon. A particularly intuitive, albeit model-dependent, 
interpretation is provided by the chromodynamic lensing mechanism, in which transverse distortions in impact-parameter space are converted into momentum-space asymmetries through final-state interactions~\cite{Burkardt:2002ks,Burkardt:2003uw}. The existence of Sivers functions requires initial- or final-state interactions between the active parton and the nucleon remnant, implying that its properties are intimately connected to the gauge-link structure dictated by the underlying scattering process~\cite{Belitsky:2002sm,Collins:2002kn,Brodsky:2002rv,Brodsky:2013oya}.

One of the most remarkable predictions of QCD concerns the process dependence of the Sivers function. The sign change of the Sivers function is a property of the 
gauge invariant TMD parton distributions. The different gauge-link structures appearing in SIDIS and Drell--Yan processes lead to a characteristic sign change~\cite{Collins:2002kn,Brodsky:2002rv,Brodsky:2013oya},
\begin{eqnarray}\label{eq:sign}
f_{1T}^\perp(x,k_T^2)_{\rm [SIDIS]}
=
-f_{1T}^\perp(x,k_T^2)_{\rm [DY]}\, .
\end{eqnarray}
Similar arguments lead to the process dependence of the other $T$-odd distribution, Boer-Mulders function:
\begin{eqnarray}\label{eq:signbm}
h_{1}^\perp(x,k_T^2)_{\rm [SIDIS]}
=
-h_{1}^\perp(x,k_T^2)_{\rm [DY]}\, .
\end{eqnarray}

The experimental verification of this sign change is widely regarded as one of the most important tests of TMD factorization and QCD color gauge invariance. Furthermore, at large transverse momentum the Sivers function can be related to the twist-3 Efremov-Teryaev-Qiu--Sterman quark--gluon correlation function~\cite{Efremov:1981sh,Efremov:1983eb,Qiu:1991pp,Qiu:1998ia,Ji:2006ub}, and via evolution to twist-3 collinear distributions~\cite{Kang:2008ey,Vogelsang:2009pj,Braun:2009mi,Kang:2012em}. Consequently, measurements of the Sivers and Boer-Mulders functions provide direct access to fundamental aspects of QCD dynamics, including spin--orbit correlations, color interactions, and multi-parton correlations inside hadrons. For this reason $T$-odd TMDs, such as the Sivers function, occupy a central place in the experimental programs of COMPASS~\cite{Gautheron:2010wva,Bradamante:2018ick}, Jefferson Lab~\cite{Dudek:2012vr}, RHIC~\cite{Aschenauer:2015eha}, and the future Electron--Ion Collider~\cite{Boer:2011fh,Accardi:2012qut,AbdulKhalek:2021gbh}. Measurements of transverse single-spin asymmetries in polarized Drell–Yan and electroweak boson production provide experimental tests of the predicted Sivers sign reversal. Although existing measurements and global analyses are generally compatible with the QCD prediction, their precision does not yet permit equally stringent tests for all partonic flavors and kinematic regions.

The Sivers function is by far the most extensively studied polarized TMD. Early extractions were performed within parton-model frameworks using SIDIS data~\cite{Efremov:2004tp,Anselmino:2005nn,Collins:2005ie,Anselmino:2005ea,Vogelsang:2005cs,Anselmino:2008sga,Bacchetta:2011gx}, followed by analyses incorporating TMD evolution~\cite{Anselmino:2012aa,Echevarria:2014xaa}. The Sivers asymmetry in SIDIS,  $A_{UT,T}^{\sin( \phi_h-\phi_S)}$, is
\begin{eqnarray}\label{eq:sidisaut}
A_{UT,T}^{\sin(\phi_h-\phi_S)}&\equiv&\frac{F_{UT ,T}^{\sin(\phi_h -\phi_S)}}{F_{UU ,T}} \; .
\end{eqnarray}
Throughout this chapter, the asymmetries are defined 
at leading power. Accordingly, we neglect the 
contribution of $F_{UU,L}$ to the denominator and, 
where applicable, the corresponding longitudinal 
structure functions in the numerator. These 
contributions, together with other power corrections, 
may become relevant for precision phenomenology.
Analyses that include subleading contributions and kinematical power corrections are already available, see e.q. Ref.~\cite{Piloneta:2025jjb}.
Modern extractions combine SIDIS, Drell--Yan, and vector-boson production data and include higher-order perturbative corrections~\cite{Bacchetta:2020gko,Echevarria:2020hpy,Bury:2021sue,Zeng:2022lbo,Fernando:2023obn}, see Fig.~\ref{fig:tomography} for representative results. Comprehensive global analyses have also incorporated single-spin asymmetries in proton--proton collisions and information from lattice QCD~\cite{Cammarota:2020qcw,Gamberg:2022kdb,Zeng:2024gun}. These studies have firmly established a nonzero Sivers effect and provide increasingly precise information on spin--orbit correlations inside the nucleon. The spin-flavor symmetry of baryons in the large-$N_c$ 
limit of QCD predicts an isovector pattern for the Sivers function, namely $f_{1T}^{\perp u} \simeq -f_{1T}^{\perp d}$
up to corrections of order $1/N_c$~\cite{Pobylitsa:2003ty}. Modern phenomenological extractions consistently find opposite signs for the $u$- and $d$-quark Sivers functions with comparable magnitudes~\cite{Cammarota:2020qcw,Bacchetta:2020gko,Echevarria:2020hpy,Bury:2021sue,Fernando:2023obn}, in qualitative agreement with this large-$N_c$ 
  prediction.

A fundamental constraint on phenomenological parametrizations of the Sivers function is provided by the Burkardt sum rule~\cite{Burkardt:2004ur}. It states that the net transverse momentum generated by the Sivers effect vanishes after summing over all quark, antiquark, and gluon contributions
\begin{align}
    \sum_a
    \int dx \int d^2k_T\,
    \frac{k_T^2}{2 M^2}
    f_{1T}^{\perp a}(x,k_T^2)
    =0\,.
\end{align}
The Burkardt sum rule provides an important consistency condition for models and global QCD analyses of the Sivers function. Due to its connection with the conservation of transverse momentum, it can also be derived from general properties of the QCD energy-momentum tensor~\cite{Lorce:2015lna}. In QCD, the transverse moments appearing in this relation require an appropriate regularization and renormalization prescription and can be expressed in terms of collinear twist-3 correlation functions.

The Boer--Mulders function, $h_1^\perp$	
 ~\cite{Boer:1997nt}, describes the correlation between the transverse polarization of quarks and their intrinsic transverse momentum inside an unpolarized hadron. It generates a dipole-like distortion of the momentum distribution of transversely polarized quarks and provides direct information on spin--orbit correlations in an unpolarized nucleon. Like the Sivers function, the Boer-Mulders function is naive $T$-odd and owes its existence to the process-dependent gauge-link structure of QCD, arising from initial- and final-state interactions. 
An intuitive interpretation of the Boer–Mulders function is provided by the chromodynamic lensing picture~\cite{Burkardt:2005hp,Burkardt:2007xm}. In analogy with the Sivers function, a transverse distortion of transversely polarized quarks in impact-parameter space, generated by the chiral-odd GPDs, is converted by attractive initial- or final-state interactions into the momentum-space asymmetry described by the Boer–Mulders functions. The Boer--Mulders functions remain less constrained phenomenologically. Early phenomenological extractions relied on Drell-Yan angular distributions~\cite{Zhang:2008nu,Lu:2009ip}, while subsequent studies combined SIDIS and Drell--Yan information~\cite{Barone:2009hw,Barone:2010gk}. More recent analyses have explored the Boer-Mulders function using SIDIS measurements and various phenomenological assumptions~\cite{Barone:2015ksa,Christova:2020ahe}. 
Boer-Mulders functions contribute to the $\cos(2 \phi_h)$ modulation in unpolarized SIDIS,  $A_{UU}^{\cos(2 \phi_h)}$, 
\begin{eqnarray}\label{eq:sidisautBM}
A_{UU}^{\cos(2 \phi_h)}&\equiv&\frac{F_{UU}^{\cos(2 \phi_h)}}{F_{UU ,T}} \; .
\end{eqnarray}

The extraction of the Boer--Mulders function from this 
modulation is challenging both experimentally and 
theoretically, see Ref.~\cite{Bacchetta:2008xw}. At low transverse momentum, subleading-power contributions may be significant, particularly 
at moderate values of $Q$, while at larger transverse 
momentum the modulation also receives contributions 
from perturbative parton radiation described within 
collinear factorization.

Although the available data indicate a nonzero Boer--Mulders effect, its quantitative determination remains considerably less precise than that of the Sivers or transversity distributions.The extraction of Boer-Mulders functions remains sensitive to assumptions concerning fragmentation functions, flavor dependence, perturbative contributions, and power corrections.

Interestingly, while the Sivers function is predicted to be approximately isovector in the large-$N_c$
  limit, the Boer--Mulders function is expected to be approximately isoscalar, with the $u$- and $d$-quark distributions having the same sign and similar magnitudes~\cite{Pobylitsa:2003ty}. This qualitative pattern is supported by most phenomenological models and by the currently available extractions.

The worm-gear distributions $g_{1T}^{\perp}$ and $h_{1L}^{\perp}$ have only recently become accessible phenomenologically. The first extraction of $g_{1T}^{\perp}$ from SIDIS data was reported in Ref.~\cite{Bhattacharya:2021twu}, while studies of $h_{1L}^{\perp}$ have been performed using TMD evolution and Wandzura--Wilczek-type approximations~\cite{Horstmann:2022xkk,Yang:2024bfz}. Current uncertainties remain substantial, but available results are generally consistent with expectations from models, lattice QCD, and WW-type relations.

Among the less explored leading-twist TMDs is the pretzelosity distribution $h_{1T}^{\perp}$, which describes a quadrupole deformation of the transverse-spin density in momentum space. The first phenomenological extraction was performed by Lefky and Prokudin~\cite{Lefky:2014eia} using SIDIS data and the Collins fragmentation function. 
At present, the available experimental constraints 
remain limited. However, recent measurements of 
spin-dependent azimuthal asymmetries in Drell-Yan 
production provide complementary information and 
have been incorporated into phenomenological 
extractions~\cite{Liu:2021boj}.

 The comparative brevity of the discussion of worm-gear functions and pretzelosity reflects a much smaller number of dedicated extractions in the literature, not a lesser physical significance. In the future, considerably more precise measurements from Jefferson Lab and the future Electron-Ion Collider will be required to determine the magnitude and shape of these functions with confidence.

\subsection{Gluon TMDs}

Gluon TMDs play an important role in reconstructing 
the three-dimensional structure of the nucleon. 
Unlike collinear PDFs, leading-twist quark and gluon 
TMDs do not mix under their renormalization group 
and rapidity evolution. Nevertheless, the quark and 
gluon sectors are connected through perturbative 
matching onto collinear distributions at small 
$b_T$. Direct constraints on the nonperturbative 
transverse momentum dependence of gluon TMDs 
require measurements of processes sensitive to 
gluon-initiated channels, such as Higgs, quarkonium, 
and heavy-quark pair production.

In addition, gluon TMDs exhibit a richer gauge-link structure than quark TMDs because gluons carry color in the adjoint representation. Different scattering processes can probe different combinations of gauge links, commonly associated with Weizs\"acker–Williams-type and dipole-type gluon distributions. Consequently, the universality properties of gluon TMDs must be established for the specific class of processes under consideration.

In proton--proton collisions, several classes of observables have been identified as potential probes of gluon TMDs, particularly the unpolarized gluon distribution $f_1^g$ and the distribution of linearly polarized gluons $h_1^{\perp g}$~\cite{Boer:2011kf,Boer:2012bt,Lansberg:2017tlc}. The corresponding theoretical framework is based on TMD factorization for processes in which the transverse momentum of the observed final state is much smaller than its invariant mass~\cite{Lansberg:2017tlc}. 
The theoretically best-established applications of 
standard TMD factorization in hadron-hadron 
collisions involve the production of color-singlet 
final states. Processes involving colored final 
states may require more elaborate factorization 
frameworks or exhibit factorization-breaking effects~\cite{Collins:2007nk,Rogers:2010dm} 
associated with color entanglement.

When TMD factorization is applicable the cross section can be expressed in terms of convolutions of gluon TMDs multiplied by perturbatively calculable hard-scattering coefficients. An important feature of this formalism is that the same TMD structures appear across a variety of gluon-induced processes, opening the possibility for combined phenomenological analyses. 

A wide range of final states has been proposed for studying gluon TMDs, including Higgs production~\cite{Boer:2011kf,Sun:2011iw,Echevarria:2015uaa}, diphoton production~\cite{Balazs:2006cc,Qiu:2011ai}, quarkonium production~\cite{Boer:2012bt,Ma:2012hh}, and quarkonium-pair production~\cite{Lansberg:2017dzg,Scarpa:2019fol}. In the case of single-particle final states, linearly polarized gluons can modify the transverse-momentum spectrum of the produced particle~\cite{Boer:2011kf,Boer:2012bt}, although such effects are expected to decrease at very large scales~\cite{Boer:2014tka}. Two-particle final states are particularly attractive because they provide access to azimuthal angular modulations such as $\cos(2\phi)$ and $\cos(4\phi)$, which are directly related to gluon polarization and helicity correlations~\cite{Lansberg:2017tlc}. Among the proposed channels, $J/\psi$-pair production appears especially promising due to the availability of LHC measurements~\cite{Aaij:2011yc,Aaij:2016bqq,Khachatryan:2014iia,Aaboud:2016fzt} and the potentially large size of the azimuthal modulations~\cite{Lansberg:2017dzg,Scarpa:2019fol}. Existing analyses have already used LHC data to extract information on the unpolarized gluon TMD~\cite{Scarpa:2019fol}, while future high-luminosity measurements at the LHC are expected to significantly improve sensitivity to linearly polarized and polarized gluon distributions, including the gluon Sivers function~\cite{Boer:2015vso}. An N3LL extraction of unpolarized gluon TMD from Higgs production data at the LHC was reported by MAP Collaboration in Ref.~\cite{Anedda:2026cox}.

Lepton--nucleon scattering provides one of the cleanest environments for accessing gluon TMDs, making it a central component of the future Electron--Ion Collider (EIC) physics program. In particular, the production of nearly back-to-back heavy-quark jets in the process $e + p \to e + \mathrm{jet} + \mathrm{jet} + X$
has emerged as one of the most promising channels for probing the transverse momentum structure of gluons~\cite{Boer:2010zf,Kang:2020xgk,delCastillo:2020omr,Zhang:2017uiz}. In the kinematic regime where the transverse momentum imbalance of the dijet system satisfies $p_T \ll Q$, with $Q$ set by the virtuality of the exchanged photon, the cross section factorizes into contributions involving the unpolarized gluon TMD $f_1^g$ and the distribution of linearly polarized gluons $h_1^{\perp g}$. The latter generates a characteristic $\cos(2\phi)$ azimuthal modulation of the cross section, where $\phi$ denotes the angle between the lepton scattering plane and the dijet transverse momentum.

A particularly important feature of heavy dijet production in lepton--nucleon scattering is that, unlike in proton--proton collisions, the gluon TMDs enter without convolutions involving additional TMD distributions.  
At the lowest order in the partonic description, the transverse momentum imbalance of the dijet system is directly sensitive to the transverse momentum of the initial gluon. Beyond this approximation, soft radiation, jet dynamics, and perturbative corrections must be incorporated into the factorization framework. Nevertheless, heavy-quark dijet production in lepton–hadron scattering provides a particularly promising channel for constraining gluon TMDs.
Consequently, heavy dijet production at the EIC provides a uniquely clean probe of both unpolarized and polarized gluon TMDs, including the gluon Sivers function in collisions with polarized proton beams~\cite{Zheng:2018ssm,Kang:2020xgk}.

\subsection{TMDs in Nuclei}
\label{sec:phenoTMDs_nuclei}

\begin{figure*}[h]
    \centering\offinterlineskip
    \includegraphics[height = 0.2\textheight]{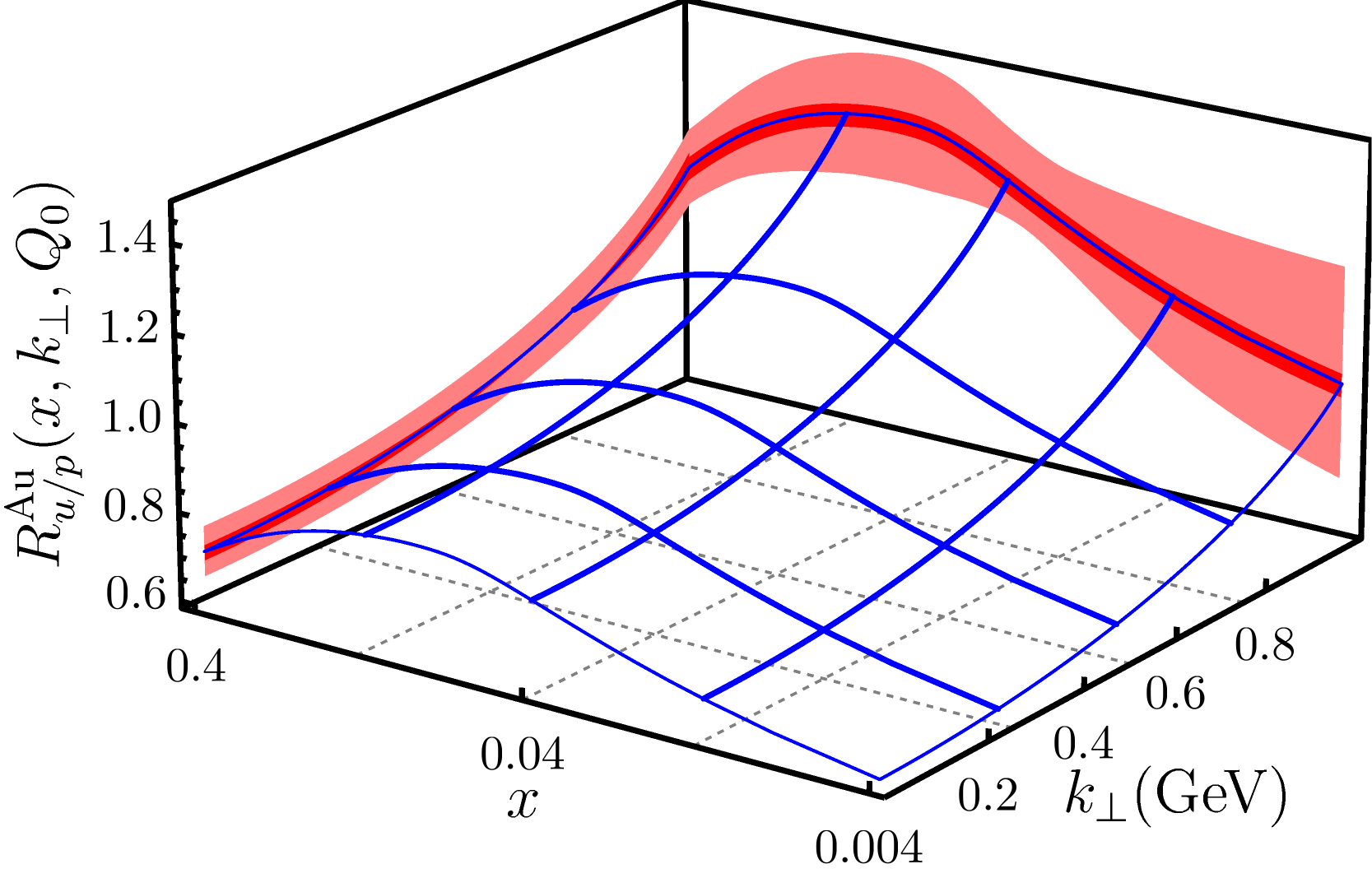}
    \hskip 0.05in
    \includegraphics[height = 0.2\textheight]{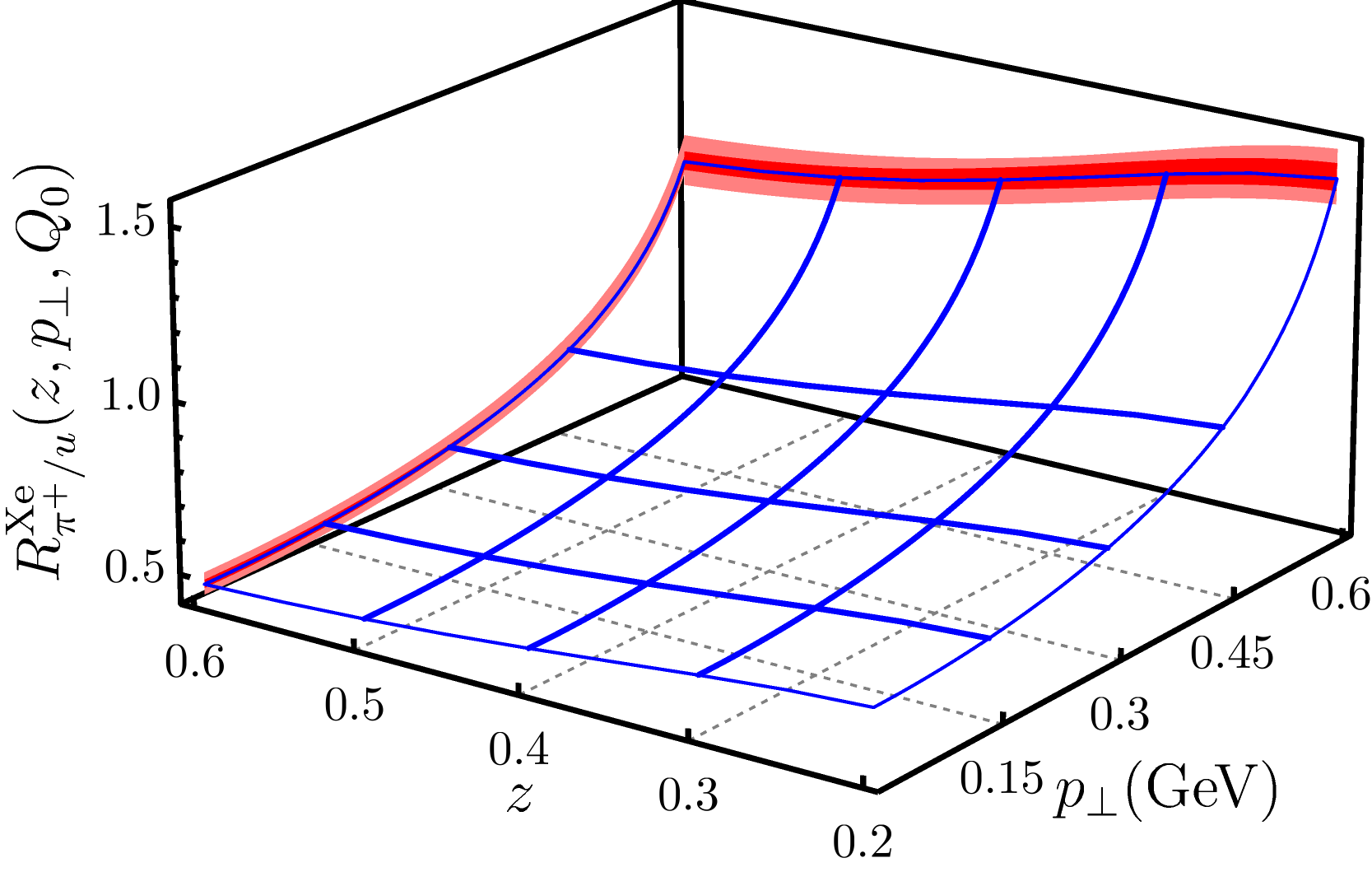}
  \caption{Extracted nuclear modification ratios for the TMD PDF (left) and the TMD FF (right). The plots are from Ref.~\cite{Alrashed:2021csd}.}
    \label{fig:nTMDs}
\end{figure*}

While substantial progress has been achieved in extracting TMDs for free nucleons, our understanding of their counterparts in nuclei remains comparatively limited. Determining the partonic structure of quarks and gluons in nuclei has been a major challenge since the pioneering EMC measurements~\cite{EuropeanMuon:1983wih}, and it continues to be a central objective of modern nuclear physics programs, including the future Electron-Ion Collider~\cite{Accardi:2012qut,AbdulKhalek:2021gbh}. Experimental information on nuclear TMDs (nTMDs) is presently obtained mainly from SIDIS on nuclear targets and from Drell--Yan processes in proton--nucleus and pion--nucleus collisions~\cite{Stirling:1993gc,HERMES:2007plz,Dudek:2012vr,Burkert:2008rj,CLAS:2021jhm,NuSea:1999egr,Alde:1990im,Leung:2018tql,CMS:2015zlj,ATLAS:2015mwq}. A first simultaneous global extraction of nuclear TMD PDFs and fragmentation functions was performed in Ref.~\cite{Alrashed:2021csd} using data from HERMES, Fermilab, RHIC, and the LHC at NLO and NNLL accuracy. 
This analysis, see Fig.~\ref{fig:nTMDs}, provided a simultaneous determination of nuclear modifications to TMD PDFs and effective nuclear-modified TMD fragmentation functions within a global QCD framework, including the extraction of transverse-momentum broadening parameters.

\subsection{Outlook and Future Directions}
\label{sec:pheno_outlook}
Over the past several decades, TMD phenomenology has developed from parton model descriptions of transverse momentum dependent observables into a precision framework based on QCD factorization, perturbative matching, and evolution. Global analyses of complementary experimental measurements have established several qualitative features of the momentum and spin structure of hadrons. Nevertheless, substantial uncertainties remain in the flavor dependence and transverse momentum dependence of individual TMDs, particularly for sea quarks, gluons, and less extensively studied spin-dependent distributions.

An important objective of future studies is to establish a more unified description of collinear and transverse momentum dependent parton structure. Simultaneous analyses of these distributions, together with their connections to higher-twist correlation functions, will provide opportunities to investigate correlations between partonic motion, spin, and multiparton dynamics. Further developments in subleading-power factorization and the matching between different transverse momentum regimes will be essential for extending the precision and kinematic applicability of the theoretical framework.

The determination of the nonperturbative Collins–Soper kernel and the separation of intrinsic hadron structure from evolution effects remain central challenges. First-principles lattice QCD calculations, combined with phenomenological analyses, offer complementary means of addressing these questions. Flexible parametrizations, Bayesian inference, machine learning, and systematic closure tests will contribute to assessing the information content of experimental data and improving uncertainty quantification.  Artificial intelligence is expected to play a central role in the exploration of the three-dimensional structure of the nucleon by providing new approaches to solving complex inverse problems, integrating experimental and theoretical information, and reconstructing multidimensional partonic distributions.

Existing and future measurements from Jefferson Lab, 
RHIC at BNL, Belle~II at KEK, BESIII in Beijing, 
COMPASS and AMBER at CERN, SpinQuest at Fermilab, 
and the ATLAS, CMS, LHCb, and ALICE experiments at 
the LHC will provide complementary information on 
transverse momentum dependent partonic structure. 
In particular, the future Electron--Ion Collider 
at BNL will substantially extend the kinematic 
coverage of semi-inclusive deep inelastic scattering, 
enabling detailed investigations of quark and 
gluon distributions, spin-dependent partonic 
correlations, and nuclear modifications of TMDs.

Together, these developments will advance the quantitative understanding of the multidimensional structure of hadrons and nuclei and provide increasingly stringent tests of the underlying dynamics of QCD.

\begin{ack}[Acknowledgments]

This work was supported by the National Science 
Foundation under Grants No.~PHY-2310031, 
No.~PHY-2335114, and No.~PHY-2609792, and by the 
U.S. Department of Energy under Contract 
No.~DE-AC05-06OR23177, under which Jefferson 
Science Associates, LLC operates Jefferson Lab.

\end{ack}

\begin{ack}[Declaration of generative AI and AI-assisted 
technologies in the writing process]

During the preparation of this work, the author used 
ChatGPT (OpenAI) and Claude (Anthropic) to assist with 
proofreading, stylistic improvements, and the clarity 
and readability of the manuscript. After using these 
tools, the author reviewed and edited the content as 
needed and takes full responsibility for the content 
of the publication.

\end{ack}

\bibliographystyle{Numbered-Style} 


\begin{thebibliography*}{100}
\providecommand{\bibtype}[1]{}
\providecommand{\url}[1]{{\tt #1}}
\providecommand{\urlprefix}{URL }
\expandafter\ifx\csname urlstyle\endcsname\relax
  \providecommand{\doi}[1]{doi:\discretionary{}{}{}#1}\else
  \providecommand{\doi}{doi:\discretionary{}{}{}\begingroup
  \urlstyle{rm}\Url}\fi
\providecommand{\bibinfo}[2]{#2}
\providecommand{\eprint}[2][]{\url{#2}}
\makeatletter\def\@biblabel#1{\bibinfo{label}{[#1]}}\makeatother

\bibtype{Misc}%
\bibitem{gellmann}
\bibinfo{author}{M. Gell-Mann}, \bibinfo{title}{The Man Who Found Quarks and
  Made Sense of the Universe},
  \bibinfo{howpublished}{\url{https://www.discovermagazine.com/the-man-who-found-quarks-and-made-sense-of-the-universe-2579}}
  \bibinfo{year}{2009}.

\bibtype{Article}%
\bibitem{Wilczek:1999id}
\bibinfo{author}{Frank Wilczek}, \bibinfo{title}{{What QCD tells us about
  nature - and why we should listen}}, \bibinfo{journal}{Nucl. Phys. A}
  \bibinfo{volume}{663} (\bibinfo{year}{2000}) \bibinfo{pages}{3--20},
  \bibinfo{doi}{\doi{10.1016/S0375-9474(99)00567-9}}, \eprint{hep-ph/9907340}.

\bibtype{Book}%
\bibitem{Collins:2011zzd}
\bibinfo{author}{John Collins}, \bibinfo{title}{{Foundations of perturbative
  QCD}}, Cambridge monographs on particle physics, nuclear physics, and
  cosmology, \bibinfo{publisher}{Cambridge Univ. Press}, \bibinfo{address}{New
  York, NY} \bibinfo{year}{2011}.

\bibtype{Article}%
\bibitem{Collins:2007nk}
\bibinfo{author}{John Collins}, \bibinfo{author}{Jian-Wei Qiu},
  \bibinfo{title}{{$k_{T}$ factorization is violated in production of
  high-transverse-momentum particles in hadron-hadron collisions}},
  \bibinfo{journal}{Phys. Rev. D} \bibinfo{volume}{75} (\bibinfo{year}{2007})
  \bibinfo{pages}{114014}, \bibinfo{doi}{\doi{10.1103/PhysRevD.75.114014}},
  \eprint{0705.2141}.

\bibtype{Article}%
\bibitem{Rogers:2010dm}
\bibinfo{author}{Ted~C. Rogers}, \bibinfo{author}{Piet~J. Mulders},
  \bibinfo{title}{{No Generalized TMD-Factorization in Hadro-Production of High
  Transverse Momentum Hadrons}}, \bibinfo{journal}{Phys. Rev. D}
  \bibinfo{volume}{81} (\bibinfo{year}{2010}) \bibinfo{pages}{094006},
  \eprint{1001.2977}.

\bibtype{Article}%
\bibitem{Qiu:1991pp}
\bibinfo{author}{Jian-wei Qiu}, \bibinfo{author}{George~F. Sterman},
  \bibinfo{title}{{Single transverse spin asymmetries}},
  \bibinfo{journal}{Phys. Rev. Lett.} \bibinfo{volume}{67}
  (\bibinfo{year}{1991}) \bibinfo{pages}{2264--2267}.

\bibtype{Article}%
\bibitem{Qiu:1991wg}
\bibinfo{author}{Jian-Wei Qiu}, \bibinfo{author}{George Sterman},
  \bibinfo{title}{Single transverse spin asymmetries in direct photon
  production}, \bibinfo{journal}{Nucl. Phys.} \bibinfo{volume}{B378}
  (\bibinfo{year}{1992}) \bibinfo{pages}{52--78}.

\bibtype{Article}%
\bibitem{Feynman:1977yr}
\bibinfo{author}{R.~P. Feynman}, \bibinfo{author}{R.~D. Field},
  \bibinfo{author}{G.~C. Fox}, \bibinfo{title}{{Correlations Among Particles
  and Jets Produced with Large Transverse Momenta}}, \bibinfo{journal}{Nucl.
  Phys.} \bibinfo{volume}{B128} (\bibinfo{year}{1977}) \bibinfo{pages}{1--65}.

\bibtype{Article}%
\bibitem{Feynman:1978dt}
\bibinfo{author}{R.~P. Feynman}, \bibinfo{author}{R.~D. Field},
  \bibinfo{author}{G.~C. Fox}, \bibinfo{title}{{A Quantum Chromodynamic
  Approach for the Large Transverse Momentum Production of Particles and
  Jets}}, \bibinfo{journal}{Phys. Rev.} \bibinfo{volume}{D18}
  (\bibinfo{year}{1978}) \bibinfo{pages}{3320}, \bibinfo{note}{[,739(1978)]}.

\bibtype{Article}%
\bibitem{Georgi:1977tv}
\bibinfo{author}{Howard Georgi}, \bibinfo{author}{H.~David Politzer},
  \bibinfo{title}{{Clean Tests of QCD in mu p Scattering}},
  \bibinfo{journal}{Phys. Rev. Lett.} \bibinfo{volume}{40}
  (\bibinfo{year}{1978}) \bibinfo{pages}{3}.

\bibtype{Article}%
\bibitem{Mendez:1978zx}
\bibinfo{author}{A. Mendez}, \bibinfo{title}{{QCD Predictions for Semiinclusive
  and Inclusive Leptoproduction}}, \bibinfo{journal}{Nucl. Phys.}
  \bibinfo{volume}{B145} (\bibinfo{year}{1978}) \bibinfo{pages}{199--220}.

\bibtype{Article}%
\bibitem{Kane:1978nd}
\bibinfo{author}{Gordon~L. Kane}, \bibinfo{author}{J. Pumplin},
  \bibinfo{author}{W. Repko}, \bibinfo{title}{{Transverse Quark Polarization in
  Large $p_T$ Reactions, $e^+e^-$ Jets, and Leptoproduction: A Test of QCD}},
  \bibinfo{journal}{Phys.Rev.Lett.} \bibinfo{volume}{41} (\bibinfo{year}{1978})
  \bibinfo{pages}{1689}.

\bibtype{Article}%
\bibitem{Cahn:1978se}
\bibinfo{author}{Robert~N. Cahn}, \bibinfo{title}{{Azimuthal Dependence in
  Leptoproduction: A Simple Parton Model Calculation}}, \bibinfo{journal}{Phys.
  Lett. B} \bibinfo{volume}{78} (\bibinfo{year}{1978})
  \bibinfo{pages}{269--273}.

\bibtype{Article}%
\bibitem{Cahn:1989yf}
\bibinfo{author}{R.N. Cahn}, \bibinfo{title}{{Critique of Parton Model
  Calculations of Azimuthal Dependence in Leptoproduction}},
  \bibinfo{journal}{Phys. Rev. D} \bibinfo{volume}{40} (\bibinfo{year}{1989})
  \bibinfo{pages}{3107--3110}.

\bibtype{Article}%
\bibitem{Anselmino:1994tv}
\bibinfo{author}{M. Anselmino}, \bibinfo{author}{Mariaelena Boglione},
  \bibinfo{author}{F. Murgia}, \bibinfo{title}{{Single spin asymmetry for
  $p^\uparrow p \to \pi X$ in perturbative QCD}}, \bibinfo{journal}{Phys.
  Lett.} \bibinfo{volume}{B362} (\bibinfo{year}{1995})
  \bibinfo{pages}{164--172}, \eprint{hep-ph/9503290}.

\bibtype{Article}%
\bibitem{Anselmino:1999pw}
\bibinfo{author}{Mauro Anselmino}, \bibinfo{author}{Mariaelena Boglione},
  \bibinfo{author}{Francesco Murgia}, \bibinfo{title}{{Phenomenology of single
  spin asymmetries in $p^\uparrow p \to \pi X$}}, \bibinfo{journal}{Phys. Rev.}
  \bibinfo{volume}{D60} (\bibinfo{year}{1999}) \bibinfo{pages}{054027},
  \eprint{hep-ph/9901442}.

\bibtype{Article}%
\bibitem{Boglione:1999dq}
\bibinfo{author}{Mariaelena Boglione}, \bibinfo{author}{E. Leader},
  \bibinfo{title}{{Reassessment of the Collins mechanism for single spin
  asymmetries and the behavior of $\Delta d(x)$ at large x}},
  \bibinfo{journal}{Phys. Rev.} \bibinfo{volume}{D61} (\bibinfo{year}{2000})
  \bibinfo{pages}{114001}, \eprint{hep-ph/9911207}.

\bibtype{Article}%
\bibitem{Anselmino:2004nk}
\bibinfo{author}{M. Anselmino}, \bibinfo{author}{M. Boglione},
  \bibinfo{author}{U. D'Alesio}, \bibinfo{author}{E. Leader},
  \bibinfo{author}{F. Murgia}, \bibinfo{title}{{Accessing Sivers gluon
  distribution via transverse single spin asymmetries in $p^\uparrow p \to
  D\,X$ processes at RHIC}}, \bibinfo{journal}{Phys. Rev.}
  \bibinfo{volume}{D70} (\bibinfo{year}{2004}) \bibinfo{pages}{074025},
  \eprint{hep-ph/0407100}.

\bibtype{Article}%
\bibitem{Collins:1981uk}
\bibinfo{author}{John~C. Collins}, \bibinfo{author}{Davison~E. Soper},
  \bibinfo{title}{{Back-To-Back Jets in QCD}}, \bibinfo{journal}{Nucl. Phys.}
  \bibinfo{volume}{B193} (\bibinfo{year}{1981}) \bibinfo{pages}{381},
  \bibinfo{note}{[Erratum: Nucl. Phys.B213,545(1983)]}.

\bibtype{Article}%
\bibitem{Collins:1984kg}
\bibinfo{author}{John~C. Collins}, \bibinfo{author}{Davison~E. Soper},
  \bibinfo{author}{George Sterman}, \bibinfo{title}{{Transverse Momentum
  Distribution in Drell-Yan Pair and W and Z Boson Production}},
  \bibinfo{journal}{Nucl. Phys.} \bibinfo{volume}{B250} (\bibinfo{year}{1985})
  \bibinfo{pages}{199}.

\bibtype{Article}%
\bibitem{Boussarie:2023izj}
\bibinfo{author}{Renaud Boussarie}, et al., \bibinfo{title}{{TMD Handbook}}
  (\bibinfo{year}{2023}), \eprint{2304.03302}.

\bibtype{Article}%
\bibitem{Kotzinian:1994dv}
\bibinfo{author}{Aram Kotzinian}, \bibinfo{title}{{New quark distributions and
  semiinclusive electroproduction on the polarized nucleons}},
  \bibinfo{journal}{Nucl. Phys.} \bibinfo{volume}{B441} (\bibinfo{year}{1995})
  \bibinfo{pages}{234--248}, \eprint{hep-ph/9412283}.

\bibtype{Article}%
\bibitem{Tangerman:1995hw}
\bibinfo{author}{R.~D. Tangerman}, \bibinfo{author}{P.~J. Mulders},
  \bibinfo{title}{{Probing transverse quark polarization in deep inelastic
  leptoproduction}}, \bibinfo{journal}{Phys. Lett.} \bibinfo{volume}{B352}
  (\bibinfo{year}{1995}) \bibinfo{pages}{129--133}, \eprint{hep-ph/9501202}.

\bibtype{Article}%
\bibitem{Boer:1997nt}
\bibinfo{author}{Daniel Boer}, \bibinfo{author}{P.~J. Mulders},
  \bibinfo{title}{{Time reversal odd distribution functions in
  leptoproduction}}, \bibinfo{journal}{Phys. Rev.} \bibinfo{volume}{D57}
  (\bibinfo{year}{1998}) \bibinfo{pages}{5780--5786}, \eprint{hep-ph/9711485}.

\bibtype{Article}%
\bibitem{Meng:1991da}
\bibinfo{author}{Rui-bin Meng}, \bibinfo{author}{Fredrick~I. Olness},
  \bibinfo{author}{Davison~E. Soper}, \bibinfo{title}{{Semiinclusive deeply
  inelastic scattering at electron - proton colliders}},
  \bibinfo{journal}{Nucl. Phys. B} \bibinfo{volume}{371} (\bibinfo{year}{1992})
  \bibinfo{pages}{79--110}, \bibinfo{doi}{\doi{10.1016/0550-3213(92)90230-9}}.

\bibtype{Article}%
\bibitem{Meng:1995yn}
\bibinfo{author}{Ruibin Meng}, \bibinfo{author}{Fredrick~I. Olness},
  \bibinfo{author}{Davison~E. Soper}, \bibinfo{title}{{Semiinclusive deeply
  inelastic scattering at small q(T)}}, \bibinfo{journal}{Phys. Rev. D}
  \bibinfo{volume}{54} (\bibinfo{year}{1996}) \bibinfo{pages}{1919--1935},
  \bibinfo{doi}{\doi{10.1103/PhysRevD.54.1919}}, \eprint{hep-ph/9511311}.

\bibtype{Article}%
\bibitem{Ji:2004wu}
\bibinfo{author}{Xiang-dong Ji}, \bibinfo{author}{Jian-ping Ma},
  \bibinfo{author}{Feng Yuan}, \bibinfo{title}{{QCD factorization for
  semi-inclusive deep-inelastic scattering at low transverse momentum}},
  \bibinfo{journal}{Phys. Rev. D} \bibinfo{volume}{71} (\bibinfo{year}{2005})
  \bibinfo{pages}{034005}, \bibinfo{doi}{\doi{10.1103/PhysRevD.71.034005}},
  \eprint{hep-ph/0404183}.

\bibtype{Article}%
\bibitem{Ji:2004xq}
\bibinfo{author}{Xiang-dong Ji}, \bibinfo{author}{Jian-Ping Ma},
  \bibinfo{author}{Feng Yuan}, \bibinfo{title}{{QCD factorization for
  spin-dependent cross sections in DIS and Drell-Yan processes at low
  transverse momentum}}, \bibinfo{journal}{Phys. Lett. B} \bibinfo{volume}{597}
  (\bibinfo{year}{2004}) \bibinfo{pages}{299--308},
  \bibinfo{doi}{\doi{10.1016/j.physletb.2004.07.026}}, \eprint{hep-ph/0405085}.

\bibtype{Article}%
\bibitem{Bacchetta:2006tn}
\bibinfo{author}{Alessandro Bacchetta}, \bibinfo{author}{Markus Diehl},
  \bibinfo{author}{Klaus Goeke}, \bibinfo{author}{Andreas Metz},
  \bibinfo{author}{Piet~J. Mulders}, \bibinfo{author}{Marc Schlegel},
  \bibinfo{title}{{Semi-inclusive deep inelastic scattering at small transverse
  momentum}}, \bibinfo{journal}{JHEP} \bibinfo{volume}{02}
  (\bibinfo{year}{2007}) \bibinfo{pages}{093}, \eprint{hep-ph/0611265}.

\bibtype{Article}%
\bibitem{Tangerman:1994eh}
\bibinfo{author}{R.~D. Tangerman}, \bibinfo{author}{P.~J. Mulders},
  \bibinfo{title}{{Intrinsic transverse momentum and the polarized Drell-Yan
  process}}, \bibinfo{journal}{Phys. Rev.} \bibinfo{volume}{D51}
  (\bibinfo{year}{1995}) \bibinfo{pages}{3357--3372}, \eprint{hep-ph/9403227}.

\bibtype{Article}%
\bibitem{Arnold:2008kf}
\bibinfo{author}{S. Arnold}, \bibinfo{author}{A. Metz}, \bibinfo{author}{M.
  Schlegel}, \bibinfo{title}{{Dilepton production from polarized hadron hadron
  collisions}}, \bibinfo{journal}{Phys. Rev.} \bibinfo{volume}{D79}
  (\bibinfo{year}{2009}) \bibinfo{pages}{034005}, \eprint{0809.2262}.

\bibtype{Article}%
\bibitem{Boer:1997mf}
\bibinfo{author}{Daniel Boer}, \bibinfo{author}{R. Jakob},
  \bibinfo{author}{P.~J. Mulders}, \bibinfo{title}{{Asymmetries in polarized
  hadron production in $e^+e^-$ annihilation up to order 1/Q}},
  \bibinfo{journal}{Nucl. Phys.} \bibinfo{volume}{B504} (\bibinfo{year}{1997})
  \bibinfo{pages}{345--380}, \eprint{hep-ph/9702281}.

\bibtype{Article}%
\bibitem{Pitonyak:2013dsu}
\bibinfo{author}{D. Pitonyak}, \bibinfo{author}{M. Schlegel},
  \bibinfo{author}{A. Metz}, \bibinfo{title}{{Polarized hadron pair production
  from electron-positron annihilation}}, \bibinfo{journal}{Phys. Rev.}
  \bibinfo{volume}{D89} (\bibinfo{number}{5}) (\bibinfo{year}{2014})
  \bibinfo{pages}{054032}, \eprint{1310.6240}.

\bibtype{Article}%
\bibitem{Efremov:1981sh}
\bibinfo{author}{A.V. Efremov}, \bibinfo{author}{O.V. Teryaev},
  \bibinfo{title}{{On Spin Effects in Quantum Chromodynamics}},
  \bibinfo{journal}{Sov.J.Nucl.Phys.} \bibinfo{volume}{36}
  (\bibinfo{year}{1982}) \bibinfo{pages}{140}.

\bibtype{Article}%
\bibitem{Efremov:1983eb}
\bibinfo{author}{A.~V. Efremov}, \bibinfo{author}{O.~V. Teryaev},
  \bibinfo{title}{{THE TRANSVERSAL POLARIZATION IN QUANTUM CHROMODYNAMICS}},
  \bibinfo{journal}{Sov. J. Nucl. Phys.} \bibinfo{volume}{39}
  (\bibinfo{year}{1984}) \bibinfo{pages}{962}, \bibinfo{note}{[Yad.
  Fiz.39,1517(1984)]}.

\bibtype{Article}%
\bibitem{Qiu:1998ia}
\bibinfo{author}{Jian-wei Qiu}, \bibinfo{author}{George~F. Sterman},
  \bibinfo{title}{{Single transverse spin asymmetries in hadronic pion
  production}}, \bibinfo{journal}{Phys. Rev.} \bibinfo{volume}{D59}
  (\bibinfo{year}{1999}) \bibinfo{pages}{014004}, \eprint{hep-ph/9806356}.

\bibtype{Article}%
\bibitem{Ji:2006ub}
\bibinfo{author}{Xiangdong Ji}, \bibinfo{author}{Jian-Wei Qiu},
  \bibinfo{author}{Werner Vogelsang}, \bibinfo{author}{Feng Yuan},
  \bibinfo{title}{{A Unified picture for single transverse-spin asymmetries in
  hard processes}}, \bibinfo{journal}{Phys.Rev.Lett.} \bibinfo{volume}{97}
  (\bibinfo{year}{2006}) \bibinfo{pages}{082002}, \eprint{hep-ph/0602239}.

\bibtype{Article}%
\bibitem{Cammarota:2020qcw}
\bibinfo{author}{Justin Cammarota}, \bibinfo{author}{Leonard Gamberg},
  \bibinfo{author}{Zhong-Bo Kang}, \bibinfo{author}{Joshua~A. Miller},
  \bibinfo{author}{Daniel Pitonyak}, \bibinfo{author}{Alexei Prokudin},
  \bibinfo{author}{Ted~C. Rogers}, \bibinfo{author}{Nobuo Sato}
  (\bibinfo{collaboration}{Jefferson Lab Angular Momentum}),
  \bibinfo{title}{{Origin of single transverse-spin asymmetries in high-energy
  collisions}}, \bibinfo{journal}{Phys. Rev. D} \bibinfo{volume}{102}
  (\bibinfo{number}{5}) (\bibinfo{year}{2020}) \bibinfo{pages}{054002},
  \eprint{2002.08384}.

\bibtype{Article}%
\bibitem{Gamberg:2022kdb}
\bibinfo{author}{Leonard Gamberg}, \bibinfo{author}{Michel Malda},
  \bibinfo{author}{Joshua~A. Miller}, \bibinfo{author}{Daniel Pitonyak},
  \bibinfo{author}{Alexei Prokudin}, \bibinfo{author}{Nobuo Sato}
  (\bibinfo{collaboration}{Jefferson Lab Angular Momentum (JAM), Jefferson Lab
  Angular Momentum}), \bibinfo{title}{{Updated QCD global analysis of single
  transverse-spin asymmetries: Extracting H\textasciitilde{}, and the role of
  the Soffer bound and lattice QCD}}, \bibinfo{journal}{Phys. Rev. D}
  \bibinfo{volume}{106} (\bibinfo{number}{3}) (\bibinfo{year}{2022})
  \bibinfo{pages}{034014}, \bibinfo{doi}{\doi{10.1103/PhysRevD.106.034014}},
  \eprint{2205.00999}.

\bibtype{Article}%
\bibitem{Vladimirov:2025qrh}
\bibinfo{author}{Alexey Vladimirov}, \bibinfo{author}{Guillermo Portela},
  \bibinfo{author}{Simone Rodini}, \bibinfo{title}{{Determination of
  quark-gluon-quark interference within the proton}}  (\bibinfo{year}{2025}),
  \eprint{2511.04294}.

\bibtype{Article}%
\bibitem{Sivers:1989cc}
\bibinfo{author}{Dennis~W. Sivers}, \bibinfo{title}{SINGLE SPIN PRODUCTION
  ASYMMETRIES FROM THE HARD SCATTERING OF POINT - LIKE CONSTITUENTS},
  \bibinfo{journal}{Phys. Rev.} \bibinfo{volume}{D41} (\bibinfo{year}{1990})
  \bibinfo{pages}{83}.

\bibtype{Article}%
\bibitem{Sivers:1990fh}
\bibinfo{author}{Dennis~W. Sivers}, \bibinfo{title}{Hard scattering scaling
  laws for single spin production asymmetries}, \bibinfo{journal}{Phys. Rev.}
  \bibinfo{volume}{D43} (\bibinfo{year}{1991}) \bibinfo{pages}{261--263}.

\bibtype{Article}%
\bibitem{Collins:1992kk}
\bibinfo{author}{John~C. Collins}, \bibinfo{title}{{Fragmentation of
  transversely polarized quarks probed in transverse momentum distributions}},
  \bibinfo{journal}{Nucl.Phys.} \bibinfo{volume}{B396} (\bibinfo{year}{1993})
  \bibinfo{pages}{161--182}, \eprint{hep-ph/9208213}.

\bibtype{Article}%
\bibitem{Brodsky:2002rv}
\bibinfo{author}{Stanley~J. Brodsky}, \bibinfo{author}{Dae~Sung Hwang},
  \bibinfo{author}{Ivan Schmidt}, \bibinfo{title}{{Initial state interactions
  and single spin asymmetries in Drell-Yan processes}}, \bibinfo{journal}{Nucl.
  Phys.} \bibinfo{volume}{B642} (\bibinfo{year}{2002})
  \bibinfo{pages}{344--356}, \eprint{hep-ph/0206259}.

\bibtype{Article}%
\bibitem{Brodsky:2013oya}
\bibinfo{author}{Stanley~J. Brodsky}, \bibinfo{author}{Dae~Sung Hwang},
  \bibinfo{author}{Yuri~V. Kovchegov}, \bibinfo{author}{Ivan Schmidt},
  \bibinfo{author}{Matthew~D. Sievert}, \bibinfo{title}{{Single-Spin
  Asymmetries in Semi-inclusive Deep Inelastic Scattering and Drell-Yan
  Processes}}, \bibinfo{journal}{Phys. Rev. D} \bibinfo{volume}{88}
  (\bibinfo{number}{1}) (\bibinfo{year}{2013}) \bibinfo{pages}{014032},
  \eprint{1304.5237}.

\bibtype{Article}%
\bibitem{Brodsky:2002cx}
\bibinfo{author}{Stanley~J. Brodsky}, \bibinfo{author}{Dae~Sung Hwang},
  \bibinfo{author}{Ivan Schmidt}, \bibinfo{title}{Final-state interactions and
  single-spin asymmetries in semi-inclusive deep inelastic scattering},
  \bibinfo{journal}{Phys. Lett.} \bibinfo{volume}{B530} (\bibinfo{year}{2002})
  \bibinfo{pages}{99--107}, \eprint{hep-ph/0201296}.

\bibtype{Article}%
\bibitem{Collins:2002kn}
\bibinfo{author}{John~C. Collins}, \bibinfo{title}{{Leading twist single
  transverse-spin asymmetries: Drell-Yan and deep inelastic scattering}},
  \bibinfo{journal}{Phys.Lett.} \bibinfo{volume}{B536} (\bibinfo{year}{2002})
  \bibinfo{pages}{43--48}, \eprint{hep-ph/0204004}.

\bibtype{Article}%
\bibitem{Boer:2011xd}
\bibinfo{author}{Daniel Boer}, \bibinfo{author}{Leonard Gamberg},
  \bibinfo{author}{Bernhard Musch}, \bibinfo{author}{Alexei Prokudin},
  \bibinfo{title}{{Bessel-Weighted Asymmetries in Semi Inclusive Deep Inelastic
  Scattering}}, \bibinfo{journal}{JHEP} \bibinfo{volume}{1110}
  (\bibinfo{year}{2011}) \bibinfo{pages}{021}, \eprint{1107.5294}.

\bibtype{Article}%
\bibitem{Metz:2016swz}
\bibinfo{author}{Andreas Metz}, \bibinfo{author}{Anselm Vossen},
  \bibinfo{title}{{Parton Fragmentation Functions}}, \bibinfo{journal}{Prog.
  Part. Nucl. Phys.} \bibinfo{volume}{91} (\bibinfo{year}{2016})
  \bibinfo{pages}{136--202}, \eprint{1607.02521}.

\bibtype{Article}%
\bibitem{EPJA}
\bibinfo{author}{Mauro Anselmino}, \bibinfo{author}{Michel Guidal},
  \bibinfo{author}{Patrizia Rossi}, \bibinfo{title}{Topical issue on the 3-{D}
  structure of the nucleon}, \bibinfo{journal}{The European Physical Journal A}
  \bibinfo{volume}{52} (\bibinfo{number}{6}) (\bibinfo{year}{2016})
  \bibinfo{pages}{164}, \bibinfo{doi}{\doi{10.1140/epja/i2016-16164-4}},
  \bibinfo{url}{\urlprefix\url{https://doi.org/10.1140/epja/i2016-16164-4}}.

\bibtype{Article}%
\bibitem{Boglione:2015zyc}
\bibinfo{author}{Mariaelena Boglione}, \bibinfo{author}{Alexei Prokudin},
  \bibinfo{title}{{Phenomenology of transverse spin: past, present and
  future}}, \bibinfo{journal}{Eur. Phys. J. A} \bibinfo{volume}{52}
  (\bibinfo{number}{6}) (\bibinfo{year}{2016}) \bibinfo{pages}{154},
  \eprint{1511.06924}.

\bibtype{Article}%
\bibitem{Aschenauer:2015ndk}
\bibinfo{author}{E.~C. Aschenauer}, \bibinfo{author}{U. D'Alesio},
  \bibinfo{author}{F. Murgia}, \bibinfo{title}{{TMDs and SSAs in hadronic
  interactions}}, \bibinfo{journal}{Eur. Phys. J. A} \bibinfo{volume}{52}
  (\bibinfo{number}{6}) (\bibinfo{year}{2016}) \bibinfo{pages}{156},
  \eprint{1512.05379}.

\bibtype{Article}%
\bibitem{Avakian:2016rst}
\bibinfo{author}{H. Avakian}, \bibinfo{author}{A. Bressan}, \bibinfo{author}{M.
  Contalbrigo}, \bibinfo{title}{{Experimental results on TMDs}},
  \bibinfo{journal}{Eur. Phys. J. A} \bibinfo{volume}{52} (\bibinfo{number}{6})
  (\bibinfo{year}{2016}) \bibinfo{pages}{150}, \bibinfo{note}{[Erratum:
  Eur.Phys.J.A 52, 165 (2016)]}.

\bibtype{Article}%
\bibitem{Ralston:1979ys}
\bibinfo{author}{John~P. Ralston}, \bibinfo{author}{Davison~E. Soper},
  \bibinfo{title}{{Production of Dimuons from High-Energy Polarized Proton
  Proton Collisions}}, \bibinfo{journal}{Nucl. Phys.} \bibinfo{volume}{B152}
  (\bibinfo{year}{1979}) \bibinfo{pages}{109}.

\bibtype{Article}%
\bibitem{Mulders:1995dh}
\bibinfo{author}{P.~J. Mulders}, \bibinfo{author}{R.~D. Tangerman},
  \bibinfo{title}{{The Complete tree level result up to order 1/Q for polarized
  deep inelastic leptoproduction}}, \bibinfo{journal}{Nucl. Phys.}
  \bibinfo{volume}{B461} (\bibinfo{year}{1996}) \bibinfo{pages}{197--237},
  \bibinfo{note}{[Erratum: Nucl. Phys.B484,538(1997)]},
  \eprint{hep-ph/9510301}.

\bibtype{Article}%
\bibitem{Bacchetta:2004jz}
\bibinfo{author}{Alessandro Bacchetta}, \bibinfo{author}{Umberto D'Alesio},
  \bibinfo{author}{Markus Diehl}, \bibinfo{author}{C.Andy Miller},
  \bibinfo{title}{{Single-spin asymmetries: The Trento conventions}},
  \bibinfo{journal}{Phys. Rev. D} \bibinfo{volume}{70} (\bibinfo{year}{2004})
  \bibinfo{pages}{117504}, \eprint{hep-ph/0410050}.

\bibtype{Article}%
\bibitem{Anselmino:2005sh}
\bibinfo{author}{M. Anselmino}, \bibinfo{author}{M. Boglione},
  \bibinfo{author}{U. D'Alesio}, \bibinfo{author}{E. Leader},
  \bibinfo{author}{S. Melis}, \bibinfo{author}{F. Murgia}, \bibinfo{title}{{The
  general partonic structure for hadronic spin asymmetries}},
  \bibinfo{journal}{Phys. Rev. D} \bibinfo{volume}{73} (\bibinfo{year}{2006})
  \bibinfo{pages}{014020}, \eprint{hep-ph/0509035}.

\bibtype{Article}%
\bibitem{DAlesio:2007bjf}
\bibinfo{author}{U. D'Alesio}, \bibinfo{author}{F. Murgia},
  \bibinfo{title}{{Azimuthal and Single Spin Asymmetries in Hard Scattering
  Processes}}, \bibinfo{journal}{Prog. Part. Nucl. Phys.} \bibinfo{volume}{61}
  (\bibinfo{year}{2008}) \bibinfo{pages}{394--454}, \eprint{0712.4328}.

\bibtype{Article}%
\bibitem{Anselmino:2011ch}
\bibinfo{author}{M. Anselmino}, \bibinfo{author}{M. Boglione},
  \bibinfo{author}{U. D'Alesio}, \bibinfo{author}{S. Melis},
  \bibinfo{author}{F. Murgia}, \bibinfo{author}{E.~R. Nocera},
  \bibinfo{author}{A. Prokudin}, \bibinfo{title}{{General Helicity Formalism
  for Polarized Semi-Inclusive Deep Inelastic Scattering}},
  \bibinfo{journal}{Phys. Rev.} \bibinfo{volume}{D83} (\bibinfo{year}{2011})
  \bibinfo{pages}{114019}, \eprint{1101.1011}.

\bibtype{Article}%
\bibitem{Belitsky:2002sm}
\bibinfo{author}{Andrei~V. Belitsky}, \bibinfo{author}{X. Ji},
  \bibinfo{author}{F. Yuan}, \bibinfo{title}{{Final state interactions and
  gauge invariant parton distributions}}, \bibinfo{journal}{Nucl. Phys.}
  \bibinfo{volume}{B656} (\bibinfo{year}{2003}) \bibinfo{pages}{165--198},
  \eprint{hep-ph/0208038}.

\bibtype{Article}%
\bibitem{Kotzinian:1995cz}
\bibinfo{author}{A.M. Kotzinian}, \bibinfo{author}{P.J. Mulders},
  \bibinfo{title}{{Longitudinal quark polarization in transversely polarized
  nucleons}}, \bibinfo{journal}{Phys. Rev. D} \bibinfo{volume}{54}
  (\bibinfo{year}{1996}) \bibinfo{pages}{1229--1232}, \eprint{hep-ph/9511420}.

\bibtype{Article}%
\bibitem{Bury:2020vhj}
\bibinfo{author}{Marcin Bury}, \bibinfo{author}{Alexei Prokudin},
  \bibinfo{author}{Alexey Vladimirov}, \bibinfo{title}{{Extraction of the
  Sivers Function from SIDIS, Drell-Yan, and $W^{\pm}/Z$ Data at
  Next-to-Next-to-Next-to Leading Order}}, \bibinfo{journal}{Phys. Rev. Lett.}
  \bibinfo{volume}{126} (\bibinfo{number}{11}) (\bibinfo{year}{2021})
  \bibinfo{pages}{112002}, \eprint{2012.05135}.

\bibtype{Article}%
\bibitem{Bacchetta:2020gko}
\bibinfo{author}{Alessandro Bacchetta}, \bibinfo{author}{Filippo Delcarro},
  \bibinfo{author}{Cristian Pisano}, \bibinfo{author}{Marco Radici},
  \bibinfo{title}{{The 3-dimensional distribution of quarks in momentum
  space}}, \bibinfo{journal}{Phys. Lett. B} \bibinfo{volume}{827}
  (\bibinfo{year}{2022}) \bibinfo{pages}{136961},
  \bibinfo{doi}{\doi{10.1016/j.physletb.2022.136961}}, \eprint{2004.14278}.

\bibtype{Article}%
\bibitem{Anselmino:2005ea}
\bibinfo{author}{M. Anselmino}, \bibinfo{author}{M. Boglione},
  \bibinfo{author}{U. D'Alesio}, \bibinfo{author}{A. Kotzinian},
  \bibinfo{author}{F. Murgia}, \bibinfo{author}{A. Prokudin},
  \bibinfo{title}{{Extracting the Sivers function from polarized SIDIS data and
  making predictions}}, \bibinfo{journal}{Phys. Rev.} \bibinfo{volume}{D72}
  (\bibinfo{year}{2005}) \bibinfo{pages}{094007}, \bibinfo{note}{[Erratum:
  Phys. Rev.D72,099903(2005)]}, \eprint{hep-ph/0507181}.

\bibtype{Article}%
\bibitem{Collins:2005ie}
\bibinfo{author}{J.C. Collins}, \bibinfo{author}{A.V. Efremov},
  \bibinfo{author}{K. Goeke}, \bibinfo{author}{S. Menzel}, \bibinfo{author}{A.
  Metz}, et al., \bibinfo{title}{{Sivers effect in semi-inclusive deeply
  inelastic scattering}}, \bibinfo{journal}{Phys.Rev.} \bibinfo{volume}{D73}
  (\bibinfo{year}{2006}) \bibinfo{pages}{014021}, \eprint{hep-ph/0509076}.

\bibtype{Article}%
\bibitem{Vogelsang:2005cs}
\bibinfo{author}{Werner Vogelsang}, \bibinfo{author}{Feng Yuan},
  \bibinfo{title}{{Single-transverse spin asymmetries: From DIS to hadronic
  collisions}}, \bibinfo{journal}{Phys. Rev.} \bibinfo{volume}{D72}
  (\bibinfo{year}{2005}) \bibinfo{pages}{054028}, \eprint{hep-ph/0507266}.

\bibtype{Article}%
\bibitem{Anselmino:2008sga}
\bibinfo{author}{M. Anselmino}, \bibinfo{author}{M. Boglione},
  \bibinfo{author}{U. D'Alesio}, \bibinfo{author}{A. Kotzinian},
  \bibinfo{author}{S. Melis}, \bibinfo{author}{F. Murgia}, \bibinfo{author}{A.
  Prokudin}, \bibinfo{author}{C. Turk}, \bibinfo{title}{{Sivers Effect for Pion
  and Kaon Production in Semi-Inclusive Deep Inelastic Scattering}},
  \bibinfo{journal}{Eur. Phys. J.} \bibinfo{volume}{A39} (\bibinfo{year}{2009})
  \bibinfo{pages}{89--100}, \eprint{0805.2677}.

\bibtype{Article}%
\bibitem{Bacchetta:2011gx}
\bibinfo{author}{Alessandro Bacchetta}, \bibinfo{author}{Marco Radici},
  \bibinfo{title}{{Constraining quark angular momentum through semi-inclusive
  measurements}}, \bibinfo{journal}{Phys. Rev. Lett.} \bibinfo{volume}{107}
  (\bibinfo{year}{2011}) \bibinfo{pages}{212001}, \eprint{1107.5755}.

\bibtype{Article}%
\bibitem{Sun:2013hua}
\bibinfo{author}{Peng Sun}, \bibinfo{author}{Feng Yuan},
  \bibinfo{title}{{Transverse momentum dependent evolution: Matching
  semi-inclusive deep inelastic scattering processes to Drell-Yan and W/Z boson
  production}}, \bibinfo{journal}{Phys.Rev.} \bibinfo{volume}{D88}
  (\bibinfo{number}{11}) (\bibinfo{year}{2013}) \bibinfo{pages}{114012},
  \eprint{1308.5003}.

\bibtype{Article}%
\bibitem{Echevarria:2014xaa}
\bibinfo{author}{Miguel~G. Echevarria}, \bibinfo{author}{Ahmad Idilbi},
  \bibinfo{author}{Zhong-Bo Kang}, \bibinfo{author}{Ivan Vitev},
  \bibinfo{title}{{QCD Evolution of the Sivers Asymmetry}},
  \bibinfo{journal}{Phys. Rev. D} \bibinfo{volume}{89} (\bibinfo{year}{2014})
  \bibinfo{pages}{074013}, \bibinfo{doi}{\doi{10.1103/PhysRevD.89.074013}},
  \eprint{1401.5078}.

\bibtype{Article}%
\bibitem{Boglione:2018dqd}
\bibinfo{author}{M. Boglione}, \bibinfo{author}{U. D'Alesio},
  \bibinfo{author}{C. Flore}, \bibinfo{author}{J.O. Gonzalez-Hernandez},
  \bibinfo{title}{{Assessing signals of TMD physics in SIDIS azimuthal
  asymmetries and in the extraction of the Sivers function}},
  \bibinfo{journal}{JHEP} \bibinfo{volume}{07} (\bibinfo{year}{2018})
  \bibinfo{pages}{148}, \eprint{1806.10645}.

\bibtype{Article}%
\bibitem{Luo:2020hki}
\bibinfo{author}{Xuan Luo}, \bibinfo{author}{Hao Sun},
  \bibinfo{title}{{Transverse single spin asymmetry
  $A_{UT}^{\sin(\phi_h-\phi_S)}$ for single hadron production in SIDIS}},
  \bibinfo{journal}{Phys. Rev. D} \bibinfo{volume}{101} (\bibinfo{number}{7})
  (\bibinfo{year}{2020}) \bibinfo{pages}{074016},
  \bibinfo{doi}{\doi{10.1103/PhysRevD.101.074016}}, \eprint{2004.03764}.

\bibtype{Article}%
\bibitem{Echevarria:2020hpy}
\bibinfo{author}{Miguel~G. Echevarria}, \bibinfo{author}{Zhong-Bo Kang},
  \bibinfo{author}{John Terry}, \bibinfo{title}{{Global analysis of the Sivers
  functions at NLO+NNLL in QCD}}, \bibinfo{journal}{JHEP} \bibinfo{volume}{01}
  (\bibinfo{year}{2021}) \bibinfo{pages}{126},
  \bibinfo{doi}{\doi{10.1007/JHEP01(2021)126}}, \eprint{2009.10710}.

\bibtype{Article}%
\bibitem{Bury:2021sue}
\bibinfo{author}{Marcin Bury}, \bibinfo{author}{Alexei Prokudin},
  \bibinfo{author}{Alexey Vladimirov}, \bibinfo{title}{{Extraction of the
  Sivers function from SIDIS, Drell-Yan, and $W^\pm/Z$ boson production data
  with TMD evolution}}, \bibinfo{journal}{JHEP} \bibinfo{volume}{05}
  (\bibinfo{year}{2021}) \bibinfo{pages}{151}, \eprint{2103.03270}.

\bibtype{Article}%
\bibitem{Fernando:2023obn}
\bibinfo{author}{I.~P. Fernando}, \bibinfo{author}{D. Keller},
  \bibinfo{title}{{Extraction of the Sivers function with deep neural
  networks}}, \bibinfo{journal}{Phys. Rev. D} \bibinfo{volume}{108}
  (\bibinfo{number}{5}) (\bibinfo{year}{2023}) \bibinfo{pages}{054007},
  \bibinfo{doi}{\doi{10.1103/PhysRevD.108.054007}}, \eprint{2304.14328}.

\bibtype{Article}%
\bibitem{Hatta:2011ku}
\bibinfo{author}{Yoshitaka Hatta}, \bibinfo{title}{{Notes on the orbital
  angular momentum of quarks in the nucleon}}, \bibinfo{journal}{Phys. Lett. B}
  \bibinfo{volume}{708} (\bibinfo{year}{2012}) \bibinfo{pages}{186--190},
  \bibinfo{doi}{\doi{10.1016/j.physletb.2012.01.024}}, \eprint{1111.3547}.

\bibtype{Article}%
\bibitem{Lorce:2011kd}
\bibinfo{author}{C. Lorce}, \bibinfo{author}{B. Pasquini},
  \bibinfo{title}{{Quark Wigner Distributions and Orbital Angular Momentum}},
  \bibinfo{journal}{Phys. Rev. D} \bibinfo{volume}{84} (\bibinfo{year}{2011})
  \bibinfo{pages}{014015}, \bibinfo{doi}{\doi{10.1103/PhysRevD.84.014015}},
  \eprint{1106.0139}.

\bibtype{Article}%
\bibitem{Lefky:2014eia}
\bibinfo{author}{Christopher Lefky}, \bibinfo{author}{Alexei Prokudin},
  \bibinfo{title}{{Extraction of the distribution function $h^{\perp}_{1T}$
  from experimental data}}, \bibinfo{journal}{Phys. Rev.} \bibinfo{volume}{D91}
  (\bibinfo{number}{3}) (\bibinfo{year}{2015}) \bibinfo{pages}{034010},
  \eprint{1411.0580}.

\bibtype{Article}%
\bibitem{Politzer:1980me}
\bibinfo{author}{H.~David Politzer}, \bibinfo{title}{{Power Corrections at
  Short Distances}}, \bibinfo{journal}{Nucl. Phys. B} \bibinfo{volume}{172}
  (\bibinfo{year}{1980}) \bibinfo{pages}{349--382},
  \bibinfo{doi}{\doi{10.1016/0550-3213(80)90172-8}}.

\bibtype{Article}%
\bibitem{Ellis:1982cd}
\bibinfo{author}{R.~Keith Ellis}, \bibinfo{author}{W. Furmanski},
  \bibinfo{author}{R. Petronzio}, \bibinfo{title}{{Unraveling Higher Twists}},
  \bibinfo{journal}{Nucl. Phys. B} \bibinfo{volume}{212} (\bibinfo{year}{1983})
  \bibinfo{pages}{29}, \bibinfo{doi}{\doi{10.1016/0550-3213(83)90597-7}}.

\bibtype{Inproceedings}%
\bibitem{Jaffe:1996zw}
\bibinfo{author}{Robert~L. Jaffe}, \bibinfo{title}{{Spin, twist and hadron
  structure in deep inelastic processes}}, in: \bibinfo{booktitle}{{Ettore
  Majorana International School of Nucleon Structure: 1st Course: The Spin
  Structure of the Nucleon}} \bibinfo{year}{1996}, pp.
  \bibinfo{pages}{42--129}, \eprint{hep-ph/9602236}.

\bibtype{Article}%
\bibitem{Barry:2025glq}
\bibinfo{author}{P.~C. Barry}, et al. (\bibinfo{collaboration}{JAM
  Collaboration (TMD Analysis Group)}), \bibinfo{title}{{First Simultaneous
  Analysis of Transverse Momentum Dependent and Collinear Parton Distributions
  in the Proton}}, \bibinfo{journal}{Phys. Rev. Lett.} \bibinfo{volume}{137}
  (\bibinfo{number}{17}) (\bibinfo{year}{2026}) \bibinfo{pages}{171902},
  \bibinfo{doi}{\doi{10.1103/m23z-bt9y}}, \eprint{2510.13771}.

\bibtype{Article}%
\bibitem{Collins:2016hqq}
\bibinfo{author}{J. Collins}, \bibinfo{author}{L. Gamberg}, \bibinfo{author}{A.
  Prokudin}, \bibinfo{author}{T.~C. Rogers}, \bibinfo{author}{N. Sato},
  \bibinfo{author}{B. Wang}, \bibinfo{title}{{Relating Transverse Momentum
  Dependent and Collinear Factorization Theorems in a Generalized Formalism}},
  \bibinfo{journal}{Phys. Rev.} \bibinfo{volume}{D94} (\bibinfo{number}{3})
  (\bibinfo{year}{2016}) \bibinfo{pages}{034014}, \eprint{1605.00671}.

\bibtype{Article}%
\bibitem{Gribov:1972ri}
\bibinfo{author}{V.~N. Gribov}, \bibinfo{author}{L.~N. Lipatov},
  \bibinfo{title}{{Deep inelastic e p scattering in perturbation theory}},
  \bibinfo{journal}{Sov. J. Nucl. Phys.} \bibinfo{volume}{15}
  (\bibinfo{year}{1972}) \bibinfo{pages}{438--450}.

\bibtype{Article}%
\bibitem{Altarelli:1977zs}
\bibinfo{author}{Guido Altarelli}, \bibinfo{author}{G. Parisi},
  \bibinfo{title}{{Asymptotic Freedom in Parton Language}},
  \bibinfo{journal}{Nucl. Phys. B} \bibinfo{volume}{126} (\bibinfo{year}{1977})
  \bibinfo{pages}{298--318}, \bibinfo{doi}{\doi{10.1016/0550-3213(77)90384-4}}.

\bibtype{Article}%
\bibitem{Kang:2008ey}
\bibinfo{author}{Zhong-Bo Kang}, \bibinfo{author}{Jian-Wei Qiu},
  \bibinfo{title}{{Evolution of twist-3 multi-parton correlation functions
  relevant to single transverse-spin asymmetry}}, \bibinfo{journal}{Phys. Rev.
  D} \bibinfo{volume}{79} (\bibinfo{year}{2009}) \bibinfo{pages}{016003},
  \bibinfo{doi}{\doi{10.1103/PhysRevD.79.016003}}, \eprint{0811.3101}.

\bibtype{Article}%
\bibitem{Vogelsang:2009pj}
\bibinfo{author}{Werner Vogelsang}, \bibinfo{author}{Feng Yuan},
  \bibinfo{title}{{Next-to-leading Order Calculation of the Single Transverse
  Spin Asymmetry in the Drell-Yan Process}}, \bibinfo{journal}{Phys. Rev. D}
  \bibinfo{volume}{79} (\bibinfo{year}{2009}) \bibinfo{pages}{094010},
  \bibinfo{doi}{\doi{10.1103/PhysRevD.79.094010}}, \eprint{0904.0410}.

\bibtype{Article}%
\bibitem{Braun:2009mi}
\bibinfo{author}{V.~M. Braun}, \bibinfo{author}{A.~N. Manashov},
  \bibinfo{author}{B. Pirnay}, \bibinfo{title}{{Scale dependence of twist-three
  contributions to single spin asymmetries}}, \bibinfo{journal}{Phys. Rev. D}
  \bibinfo{volume}{80} (\bibinfo{year}{2009}) \bibinfo{pages}{114002},
  \bibinfo{doi}{\doi{10.1103/PhysRevD.80.114002}}, \bibinfo{note}{[Erratum:
  Phys.Rev.D 86, 119902 (2012)]}, \eprint{0909.3410}.

\bibtype{Article}%
\bibitem{Braun:2009vc}
\bibinfo{author}{V.~M. Braun}, \bibinfo{author}{A.~N. Manashov},
  \bibinfo{author}{J. Rohrwild}, \bibinfo{title}{{Renormalization of Twist-Four
  Operators in QCD}}, \bibinfo{journal}{Nucl. Phys. B} \bibinfo{volume}{826}
  (\bibinfo{year}{2010}) \bibinfo{pages}{235--293},
  \bibinfo{doi}{\doi{10.1016/j.nuclphysb.2009.10.005}}, \eprint{0908.1684}.

\bibtype{Article}%
\bibitem{Collins:1981va}
\bibinfo{author}{John~C. Collins}, \bibinfo{author}{Davison~E. Soper},
  \bibinfo{title}{{Back-To-Back Jets: Fourier Transform from $b$ to $k_T$}},
  \bibinfo{journal}{Nucl.Phys.} \bibinfo{volume}{B197} (\bibinfo{year}{1982})
  \bibinfo{pages}{446}.

\bibtype{Article}%
\bibitem{Collins:2014jpa}
\bibinfo{author}{John Collins}, \bibinfo{author}{Ted Rogers},
  \bibinfo{title}{{Understanding the large-distance behavior of
  transverse-momentum-dependent parton densities and the Collins-Soper
  evolution kernel}}, \bibinfo{journal}{Phys. Rev. D} \bibinfo{volume}{91}
  (\bibinfo{number}{7}) (\bibinfo{year}{2015}) \bibinfo{pages}{074020},
  \bibinfo{doi}{\doi{10.1103/PhysRevD.91.074020}}, \eprint{1412.3820}.

\bibtype{Article}%
\bibitem{Moos:2023yfa}
\bibinfo{author}{Valentin Moos}, \bibinfo{author}{Ignazio Scimemi},
  \bibinfo{author}{Alexey Vladimirov}, \bibinfo{author}{Pia Zurita},
  \bibinfo{title}{{Extraction of unpolarized transverse momentum distributions
  from the fit of Drell-Yan data at N$^{4}$LL}}, \bibinfo{journal}{JHEP}
  \bibinfo{volume}{05} (\bibinfo{year}{2024}) \bibinfo{pages}{036},
  \bibinfo{doi}{\doi{10.1007/JHEP05(2024)036}}, \eprint{2305.07473}.

\bibtype{Article}%
\bibitem{Polyakov:1980ca}
\bibinfo{author}{Alexander~M. Polyakov}, \bibinfo{title}{{Gauge Fields as Rings
  of Glue}}, \bibinfo{journal}{Nucl. Phys. B} \bibinfo{volume}{164}
  (\bibinfo{year}{1980}) \bibinfo{pages}{171--188}.

\bibtype{Article}%
\bibitem{Korchemsky:1985xj}
\bibinfo{author}{G.~P. Korchemsky}, \bibinfo{author}{A.~V. Radyushkin},
  \bibinfo{title}{{Loop Space Formalism and Renormalization Group for the
  Infrared Asymptotics of {QCD}}}, \bibinfo{journal}{Phys. Lett. B}
  \bibinfo{volume}{171} (\bibinfo{year}{1986}) \bibinfo{pages}{459--467}.

\bibtype{Article}%
\bibitem{Korchemsky:1987wg}
\bibinfo{author}{G.~P. Korchemsky}, \bibinfo{author}{A.~V. Radyushkin},
  \bibinfo{title}{{Renormalization of the Wilson Loops Beyond the Leading
  Order}}, \bibinfo{journal}{Nucl. Phys.} \bibinfo{volume}{B283}
  (\bibinfo{year}{1987}) \bibinfo{pages}{342--364}.

\bibtype{Article}%
\bibitem{Collins:1989bt}
\bibinfo{author}{John~C. Collins}, \bibinfo{title}{{Sudakov form-factors}},
  \bibinfo{journal}{Adv. Ser. Direct. High Energy Phys.} \bibinfo{volume}{5}
  (\bibinfo{year}{1989}) \bibinfo{pages}{573--614}, \eprint{hep-ph/0312336}.

\bibtype{Article}%
\bibitem{Moch:2004pa}
\bibinfo{author}{S. Moch}, \bibinfo{author}{J.~A.~M. Vermaseren},
  \bibinfo{author}{A. Vogt}, \bibinfo{title}{{The Three loop splitting
  functions in QCD: The Nonsinglet case}}, \bibinfo{journal}{Nucl. Phys.}
  \bibinfo{volume}{B688} (\bibinfo{year}{2004}) \bibinfo{pages}{101--134},
  \eprint{hep-ph/0403192}.

\bibtype{Article}%
\bibitem{Henn:2019swt}
\bibinfo{author}{Johannes~M. Henn}, \bibinfo{author}{Gregory~P. Korchemsky},
  \bibinfo{author}{Bernhard Mistlberger}, \bibinfo{title}{{The full four-loop
  cusp anomalous dimension in $\mathcal{N} = 4$ super Yang-Mills and QCD}},
  \bibinfo{journal}{JHEP} \bibinfo{volume}{04} (\bibinfo{year}{2020})
  \bibinfo{pages}{018}, \eprint{1911.10174}.

\bibtype{Article}%
\bibitem{Moch:2005id}
\bibinfo{author}{S. Moch}, \bibinfo{author}{J.~A.~M. Vermaseren},
  \bibinfo{author}{A. Vogt}, \bibinfo{title}{{The Quark form-factor at higher
  orders}}, \bibinfo{journal}{JHEP} \bibinfo{volume}{08} (\bibinfo{year}{2005})
  \bibinfo{pages}{049}, \eprint{hep-ph/0507039}.

\bibtype{Article}%
\bibitem{Collins:2017oxh}
\bibinfo{author}{John Collins}, \bibinfo{author}{Ted~C. Rogers},
  \bibinfo{title}{{Connecting Different TMD Factorization Formalisms in QCD}},
  \bibinfo{journal}{Phys. Rev.} \bibinfo{volume}{D96} (\bibinfo{number}{5})
  (\bibinfo{year}{2017}) \bibinfo{pages}{054011}, \eprint{1705.07167}.

\bibtype{Article}%
\bibitem{Anselmino:2013lza}
\bibinfo{author}{M. Anselmino}, \bibinfo{author}{M. Boglione},
  \bibinfo{author}{J.~O. Gonzalez~Hernandez}, \bibinfo{author}{S. Melis},
  \bibinfo{author}{A. Prokudin}, \bibinfo{title}{{Unpolarised Transverse
  Momentum Dependent Distribution and Fragmentation Functions from SIDIS
  Multiplicities}}, \bibinfo{journal}{JHEP} \bibinfo{volume}{04}
  (\bibinfo{year}{2014}) \bibinfo{pages}{005}, \eprint{1312.6261}.

\bibtype{Article}%
\bibitem{Echevarria:2016scs}
\bibinfo{author}{Miguel~G. Echevarria}, \bibinfo{author}{Ignazio Scimemi},
  \bibinfo{author}{Alexey Vladimirov}, \bibinfo{title}{{Unpolarized Transverse
  Momentum Dependent Parton Distribution and Fragmentation Functions at
  next-to-next-to-leading order}}, \bibinfo{journal}{JHEP} \bibinfo{volume}{09}
  (\bibinfo{year}{2016}) \bibinfo{pages}{004}, \eprint{1604.07869}.

\bibtype{Article}%
\bibitem{Luo:2020epw}
\bibinfo{author}{Ming-xing Luo}, \bibinfo{author}{Tong-Zhi Yang},
  \bibinfo{author}{Hua~Xing Zhu}, \bibinfo{author}{Yu~Jiao Zhu},
  \bibinfo{title}{{Unpolarized quark and gluon TMD PDFs and FFs at N$^{3}$LO}},
  \bibinfo{journal}{JHEP} \bibinfo{volume}{06} (\bibinfo{year}{2021})
  \bibinfo{pages}{115}, \bibinfo{doi}{\doi{10.1007/JHEP06(2021)115}},
  \eprint{2012.03256}.

\bibtype{Article}%
\bibitem{Ebert:2020yqt}
\bibinfo{author}{Markus~A. Ebert}, \bibinfo{author}{Bernhard Mistlberger},
  \bibinfo{author}{Gherardo Vita}, \bibinfo{title}{{Transverse momentum
  dependent PDFs at N$^3$LO}}, \bibinfo{journal}{JHEP} \bibinfo{volume}{09}
  (\bibinfo{year}{2020}) \bibinfo{pages}{146},
  \bibinfo{doi}{\doi{10.1007/JHEP09(2020)146}}, \eprint{2006.05329}.

\bibtype{Article}%
\bibitem{Ebert:2020qef}
\bibinfo{author}{Markus~A. Ebert}, \bibinfo{author}{Bernhard Mistlberger},
  \bibinfo{author}{Gherardo Vita}, \bibinfo{title}{{TMD fragmentation functions
  at N$^{3}$LO}}, \bibinfo{journal}{JHEP} \bibinfo{volume}{07}
  (\bibinfo{year}{2021}) \bibinfo{pages}{121},
  \bibinfo{doi}{\doi{10.1007/JHEP07(2021)121}}, \eprint{2012.07853}.

\bibtype{Article}%
\bibitem{Moos:2020wvd}
\bibinfo{author}{Valentin Moos}, \bibinfo{author}{Alexey Vladimirov},
  \bibinfo{title}{{Calculation of transverse momentum dependent distributions
  beyond the leading power}}, \bibinfo{journal}{JHEP} \bibinfo{volume}{12}
  (\bibinfo{year}{2020}) \bibinfo{pages}{145}, \eprint{2008.01744}.

\bibtype{Article}%
\bibitem{Ebert:2022cku}
\bibinfo{author}{Markus~A. Ebert}, \bibinfo{author}{Johannes K.~L. Michel},
  \bibinfo{author}{Iain~W. Stewart}, \bibinfo{author}{Zhiquan Sun},
  \bibinfo{title}{{Disentangling long and short distances in momentum-space
  TMDs}}, \bibinfo{journal}{JHEP} \bibinfo{volume}{07} (\bibinfo{year}{2022})
  \bibinfo{pages}{129}, \bibinfo{doi}{\doi{10.1007/JHEP07(2022)129}},
  \eprint{2201.07237}.

\bibtype{Article}%
\bibitem{Gonzalez-Hernandez:2023iso}
\bibinfo{author}{J.~O. Gonzalez-Hernandez}, \bibinfo{author}{T. Rainaldi},
  \bibinfo{author}{T.~C. Rogers}, \bibinfo{title}{{Resolution to the problem of
  consistent large transverse momentum in TMDs}}, \bibinfo{journal}{Phys. Rev.
  D} \bibinfo{volume}{107} (\bibinfo{number}{9}) (\bibinfo{year}{2023})
  \bibinfo{pages}{094029}, \bibinfo{doi}{\doi{10.1103/PhysRevD.107.094029}},
  \eprint{2303.04921}.

\bibtype{Article}%
\bibitem{delRio:2024vvq}
\bibinfo{author}{Oscar del Rio}, \bibinfo{author}{Alexei Prokudin},
  \bibinfo{author}{Ignazio Scimemi}, \bibinfo{author}{Alexey Vladimirov},
  \bibinfo{title}{{Transverse momentum moments}}, \bibinfo{journal}{Phys. Rev.
  D} \bibinfo{volume}{110} (\bibinfo{number}{1}) (\bibinfo{year}{2024})
  \bibinfo{pages}{016003}, \bibinfo{doi}{\doi{10.1103/PhysRevD.110.016003}},
  \eprint{2402.01836}.

\bibtype{Article}%
\bibitem{HERMES:2004vsf}
\bibinfo{author}{A. Airapetian}, et al. (\bibinfo{collaboration}{HERMES}),
  \bibinfo{title}{{The HERMES polarized hydrogen and deuterium gas target in
  the HERA electron storage ring}}, \bibinfo{journal}{Nucl. Instrum. Meth. A}
  \bibinfo{volume}{540} (\bibinfo{year}{2005}) \bibinfo{pages}{68--101},
  \bibinfo{doi}{\doi{10.1016/j.nima.2004.11.020}}, \eprint{physics/0408137}.

\bibtype{Article}%
\bibitem{COMPASS:2007rjf}
\bibinfo{author}{P. Abbon}, et al. (\bibinfo{collaboration}{COMPASS}),
  \bibinfo{title}{{The COMPASS experiment at CERN}}, \bibinfo{journal}{Nucl.
  Instrum. Meth. A} \bibinfo{volume}{577} (\bibinfo{year}{2007})
  \bibinfo{pages}{455--518}, \bibinfo{doi}{\doi{10.1016/j.nima.2007.03.026}},
  \eprint{hep-ex/0703049}.

\bibtype{Article}%
\bibitem{Dudek:2012vr}
\bibinfo{author}{Jozef Dudek}, et al., \bibinfo{title}{{Physics Opportunities
  with the 12 GeV Upgrade at Jefferson Lab}}, \bibinfo{journal}{Eur. Phys. J.}
  \bibinfo{volume}{A48} (\bibinfo{year}{2012}) \bibinfo{pages}{187},
  \eprint{1208.1244}.

\bibtype{Article}%
\bibitem{Begel:2022kwp}
\bibinfo{author}{M. Begel}, et al., \bibinfo{title}{{Precision QCD, Hadronic
  Structure {\&} Forward QCD, Heavy Ions: Report of Energy Frontier Topical
  Groups 5, 6, 7 submitted to Snowmass 2021}}  (\bibinfo{year}{2022}),
  \eprint{2209.14872}.

\bibtype{Article}%
\bibitem{Amoroso:2022eow}
\bibinfo{author}{S. Amoroso}, et al., \bibinfo{title}{{Snowmass 2021
  Whitepaper: Proton Structure at the Precision Frontier}},
  \bibinfo{journal}{Acta Phys. Polon. B} \bibinfo{volume}{53}
  (\bibinfo{number}{12}) (\bibinfo{year}{2022}) \bibinfo{pages}{12--A1},
  \bibinfo{doi}{\doi{10.5506/APhysPolB.53.12-A1}}, \eprint{2203.13923}.

\bibtype{Inproceedings}%
\bibitem{Accardi:2022oog}
\bibinfo{author}{A. Accardi}, et al., \bibinfo{title}{{Opportunities for
  precision QCD physics in hadronization at Belle II -- a snowmass
  whitepaper}}, in: \bibinfo{booktitle}{{Snowmass 2021}} \bibinfo{year}{2022},
  \eprint{2204.02280}.

\bibtype{Article}%
\bibitem{Belle-II:2022cgf}
\bibinfo{author}{Latika Aggarwal}, et al. (\bibinfo{collaboration}{Belle-II}),
  \bibinfo{title}{{Snowmass White Paper: Belle II physics reach and plans for
  the next decade and beyond}}  (\bibinfo{year}{2022}), \eprint{2207.06307}.

\bibtype{Article}%
\bibitem{Aschenauer:2015eha}
\bibinfo{author}{Elke-Caroline Aschenauer}, \bibinfo{author}{Alexander
  Bazilevsky}, \bibinfo{author}{Markus Diehl}, \bibinfo{author}{James
  Drachenberg}, \bibinfo{author}{Kjeld~Oleg Eyser}, et al.,
  \bibinfo{title}{{The RHIC SPIN Program: Achievements and Future
  Opportunities}}  (\bibinfo{year}{2015}), \eprint{1501.01220}.

\bibtype{Article}%
\bibitem{Boer:2011fh}
\bibinfo{author}{Daniel Boer}, \bibinfo{author}{Markus Diehl},
  \bibinfo{author}{Richard Milner}, \bibinfo{author}{Raju Venugopalan},
  \bibinfo{author}{Werner Vogelsang}, et al., \bibinfo{title}{{Gluons and the
  quark sea at high energies: Distributions, polarization, tomography}}
  (\bibinfo{year}{2011}), \eprint{1108.1713}.

\bibtype{Article}%
\bibitem{Accardi:2012qut}
\bibinfo{author}{A. Accardi}, et al., \bibinfo{title}{{Electron Ion Collider:
  The Next QCD Frontier}}, \bibinfo{journal}{Eur. Phys. J.}
  \bibinfo{volume}{A52} (\bibinfo{number}{9}) (\bibinfo{year}{2016})
  \bibinfo{pages}{268}, \eprint{1212.1701}.

\bibtype{Article}%
\bibitem{AbdulKhalek:2021gbh}
\bibinfo{author}{R. Abdul~Khalek}, et al., \bibinfo{title}{{Science
  Requirements and Detector Concepts for the Electron-Ion Collider: EIC Yellow
  Report}}  (\bibinfo{year}{2021}), \eprint{2103.05419}.

\bibtype{Article}%
\bibitem{Diehl:2005pc}
\bibinfo{author}{M. Diehl}, \bibinfo{author}{S. Sapeta}, \bibinfo{title}{{On
  the analysis of lepton scattering on longitudinally or transversely polarized
  protons}}, \bibinfo{journal}{Eur. Phys. J.} \bibinfo{volume}{C41}
  (\bibinfo{year}{2005}) \bibinfo{pages}{515--533}, \eprint{hep-ph/0503023}.

\bibtype{Article}%
\bibitem{Bastami:2018xqd}
\bibinfo{author}{S. Bastami}, et al., \bibinfo{title}{{Semi-Inclusive Deep
  Inelastic Scattering in Wandzura-Wilczek-type approximation}},
  \bibinfo{journal}{JHEP} \bibinfo{volume}{06} (\bibinfo{year}{2019})
  \bibinfo{pages}{007}, \eprint{1807.10606}.

\bibtype{Article}%
\bibitem{Ebert:2021jhy}
\bibinfo{author}{Markus~A. Ebert}, \bibinfo{author}{Anjie Gao},
  \bibinfo{author}{Iain~W. Stewart}, \bibinfo{title}{{Factorization for
  azimuthal asymmetries in SIDIS at next-to-leading power}},
  \bibinfo{journal}{JHEP} \bibinfo{volume}{06} (\bibinfo{year}{2022})
  \bibinfo{pages}{007}, \bibinfo{doi}{\doi{10.1007/JHEP06(2022)007}},
  \eprint{2112.07680}.

\bibtype{Article}%
\bibitem{Gamberg:2022lju}
\bibinfo{author}{Leonard Gamberg}, \bibinfo{author}{Zhong-Bo Kang},
  \bibinfo{author}{Ding~Yu Shao}, \bibinfo{author}{John Terry},
  \bibinfo{author}{Fanyi Zhao}, \bibinfo{title}{{Transverse-momentum-dependent
  factorization at next-to-leading power}}  (\bibinfo{year}{2022}),
  \eprint{2211.13209}.

\bibtype{Article}%
\bibitem{Rodini:2023plb}
\bibinfo{author}{Simone Rodini}, \bibinfo{author}{Alexey Vladimirov},
  \bibinfo{title}{{Transverse momentum dependent factorization for SIDIS at
  next-to-leading power}}, \bibinfo{journal}{Phys. Rev. D}
  \bibinfo{volume}{110} (\bibinfo{number}{3}) (\bibinfo{year}{2024})
  \bibinfo{pages}{034009}, \bibinfo{doi}{\doi{10.1103/PhysRevD.110.034009}},
  \eprint{2306.09495}.

\bibtype{Article}%
\bibitem{Vladimirov:2021hdn}
\bibinfo{author}{Alexey Vladimirov}, \bibinfo{author}{Valentin Moos},
  \bibinfo{author}{Ignazio Scimemi}, \bibinfo{title}{{Transverse momentum
  dependent operator expansion at next-to-leading power}},
  \bibinfo{journal}{JHEP} \bibinfo{volume}{01} (\bibinfo{year}{2022})
  \bibinfo{pages}{110}, \bibinfo{doi}{\doi{10.1007/JHEP01(2022)110}},
  \eprint{2109.09771}.

\bibtype{Article}%
\bibitem{Vladimirov:2023aot}
\bibinfo{author}{Alexey Vladimirov}, \bibinfo{title}{{Kinematic power
  corrections in TMD factorization theorem}}, \bibinfo{journal}{JHEP}
  \bibinfo{volume}{12} (\bibinfo{year}{2023}) \bibinfo{pages}{008},
  \bibinfo{doi}{\doi{10.1007/JHEP12(2023)008}}, \eprint{2307.13054}.

\bibtype{Article}%
\bibitem{Piloneta:2025jjb}
\bibinfo{author}{Sara Piloneta}, \bibinfo{author}{Alexey Vladimirov},
  \bibinfo{title}{{Kinematic power corrections for TMD factorization theorem of
  semi-inclusive deep-inelastic scattering}}, \bibinfo{journal}{JHEP}
  \bibinfo{volume}{03} (\bibinfo{year}{2026}) \bibinfo{pages}{049},
  \bibinfo{doi}{\doi{10.1007/JHEP03(2026)049}}, \eprint{2510.14496}.

\bibtype{Article}%
\bibitem{Jaarsma:2025ksf}
\bibinfo{author}{Max Jaarsma}, \bibinfo{author}{Oscar del Rio},
  \bibinfo{author}{Ignazio Scimemi}, \bibinfo{author}{Wouter Waalewijn},
  \bibinfo{title}{{Soft background fields at next-to-leading power in
  transverse momentum dependent SIDIS with jets}}, \bibinfo{journal}{JHEP}
  \bibinfo{volume}{11} (\bibinfo{year}{2025}) \bibinfo{pages}{014},
  \bibinfo{doi}{\doi{10.1007/JHEP11(2025)014}}, \eprint{2507.03072}.

\bibtype{Article}%
\bibitem{Balitsky:2026nux}
\bibinfo{author}{Ian Balitsky}, \bibinfo{author}{Alexei Prokudin},
  \bibinfo{title}{{Next-to-next-to-leading power corrections to unpolarized
  Semi-Inclusive Deep Inelastic Scattering}}, \bibinfo{journal}{JHEP}
  \bibinfo{volume}{05} (\bibinfo{year}{2026}) \bibinfo{pages}{265},
  \bibinfo{doi}{\doi{10.1007/JHEP05(2026)265}}, \eprint{2601.18882}.

\bibtype{Article}%
\bibitem{Yang:2016qsf}
\bibinfo{author}{Yongliang Yang}, \bibinfo{author}{Zhun Lu},
  \bibinfo{title}{{Polarized \ensuremath{\Lambda} hyperon production in
  semi-inclusive deep inelastic scattering off an unpolarized nucleon target}},
  \bibinfo{journal}{Phys. Rev. D} \bibinfo{volume}{95} (\bibinfo{number}{7})
  (\bibinfo{year}{2017}) \bibinfo{pages}{074026}, \eprint{1611.07755}.

\bibtype{Article}%
\bibitem{Wei:2016far}
\bibinfo{author}{Shu-yi Wei}, \bibinfo{author}{Yu-kun Song},
  \bibinfo{author}{Kai-bao Chen}, \bibinfo{author}{Zuo-tang Liang},
  \bibinfo{title}{{Twist-4 contributions to semi-inclusive deeply inelastic
  scatterings with polarized beam and target}}, \bibinfo{journal}{Phys. Rev. D}
  \bibinfo{volume}{95} (\bibinfo{number}{7}) (\bibinfo{year}{2017})
  \bibinfo{pages}{074017}, \eprint{1611.08688}.

\bibtype{Article}%
\bibitem{Lu:2011th}
\bibinfo{author}{Zhun Lu}, \bibinfo{author}{Ivan Schmidt},
  \bibinfo{title}{{Transverse momentum dependent twist-three result for
  polarized Drell-Yan processes}}, \bibinfo{journal}{Phys. Rev. D}
  \bibinfo{volume}{84} (\bibinfo{year}{2011}) \bibinfo{pages}{114004},
  \eprint{1109.3232}.

\bibtype{Article}%
\bibitem{Boer:2008fr}
\bibinfo{author}{Daniel Boer}, \bibinfo{title}{{Angular dependences in
  inclusive two-hadron production at BELLE}}, \bibinfo{journal}{Nucl. Phys.}
  \bibinfo{volume}{B806} (\bibinfo{year}{2009}) \bibinfo{pages}{23--67},
  \eprint{0804.2408}.

\bibtype{Article}%
\bibitem{Wei:2014pma}
\bibinfo{author}{Shu-Yi Wei}, \bibinfo{author}{Kai-bao Chen},
  \bibinfo{author}{Yu-kun Song}, \bibinfo{author}{Zuo-tang Liang},
  \bibinfo{title}{{Leading and higher twist contributions in semi-inclusive
  $e^{+}e^{-}$ annihilation at high energies}}, \bibinfo{journal}{Phys. Rev. D}
  \bibinfo{volume}{91} (\bibinfo{number}{3}) (\bibinfo{year}{2015})
  \bibinfo{pages}{034015}, \bibinfo{doi}{\doi{10.1103/PhysRevD.91.034015}},
  \eprint{1410.4314}.

\bibtype{Article}%
\bibitem{Chen:2016moq}
\bibinfo{author}{Kai-bao Chen}, \bibinfo{author}{Wei-hua Yang},
  \bibinfo{author}{Shu-yi Wei}, \bibinfo{author}{Zuo-tang Liang},
  \bibinfo{title}{{Tensor polarization dependent fragmentation functions and
  $e^+e^-\to V\pi X$ at high energies}}, \bibinfo{journal}{Phys. Rev. D}
  \bibinfo{volume}{94} (\bibinfo{number}{3}) (\bibinfo{year}{2016})
  \bibinfo{pages}{034003}, \eprint{1605.07790}.

\bibtype{Article}%
\bibitem{Bacchetta:2025ara}
\bibinfo{author}{Alessandro Bacchetta}, \bibinfo{author}{Valerio Bertone},
  \bibinfo{author}{Chiara Bissolotti}, \bibinfo{author}{Matteo Cerutti},
  \bibinfo{author}{Marco Radici}, \bibinfo{author}{Simone Rodini},
  \bibinfo{author}{Lorenzo Rossi} (\bibinfo{collaboration}{MAP
  (Multi-dimensional Analyses of Partonic distributions)}),
  \bibinfo{title}{{Neural-Network Extraction of Unpolarized
  Transverse-Momentum-Dependent Distributions}}, \bibinfo{journal}{Phys. Rev.
  Lett.} \bibinfo{volume}{135} (\bibinfo{number}{2}) (\bibinfo{year}{2025})
  \bibinfo{pages}{021904}, \bibinfo{doi}{\doi{10.1103/csc2-bj91}},
  \eprint{2502.04166}.

\bibtype{Article}%
\bibitem{Kang:2026mod}
\bibinfo{author}{Zhong-Bo Kang}, \bibinfo{author}{Luke Sellers},
  \bibinfo{author}{Congyue Zhang}, \bibinfo{author}{Curtis Zhou},
  \bibinfo{title}{{AI-assisted modeling and Bayesian inference of unpolarized
  quark transverse momentum distributions from Drell-Yan data}}
  (\bibinfo{year}{2026}), \eprint{2604.14133}.

\bibtype{Article}%
\bibitem{Airapetian:2012ki}
\bibinfo{author}{A. Airapetian}, et al. (\bibinfo{collaboration}{HERMES}),
  \bibinfo{title}{{Multiplicities of charged pions and kaons from
  semi-inclusive deep-inelastic scattering by the proton and the deuteron}},
  \bibinfo{journal}{Phys. Rev.} \bibinfo{volume}{D87} (\bibinfo{year}{2013})
  \bibinfo{pages}{074029}, \eprint{1212.5407}.

\bibtype{Article}%
\bibitem{Aghasyan:2017ctw}
\bibinfo{author}{M. Aghasyan}, et al. (\bibinfo{collaboration}{COMPASS}),
  \bibinfo{title}{{Transverse-momentum-dependent Multiplicities of Charged
  Hadrons in Muon-Deuteron Deep Inelastic Scattering}}, \bibinfo{journal}{Phys.
  Rev.} \bibinfo{volume}{D97} (\bibinfo{number}{3}) (\bibinfo{year}{2018})
  \bibinfo{pages}{032006}, \eprint{1709.07374}.

\bibtype{Article}%
\bibitem{Anselmino:2005nn}
\bibinfo{author}{M. Anselmino}, \bibinfo{author}{M. Boglione},
  \bibinfo{author}{U. D'Alesio}, \bibinfo{author}{A. Kotzinian},
  \bibinfo{author}{F. Murgia}, \bibinfo{author}{A. Prokudin},
  \bibinfo{title}{{The Role of Cahn and Sivers effects in deep inelastic
  scattering}}, \bibinfo{journal}{Phys. Rev. D} \bibinfo{volume}{71}
  (\bibinfo{year}{2005}) \bibinfo{pages}{074006}, \eprint{hep-ph/0501196}.

\bibtype{Article}%
\bibitem{Schweitzer:2010tt}
\bibinfo{author}{P. Schweitzer}, \bibinfo{author}{T. Teckentrup},
  \bibinfo{author}{A. Metz}, \bibinfo{title}{{Intrinsic transverse parton
  momenta in deeply inelastic reactions}}, \bibinfo{journal}{Phys. Rev.}
  \bibinfo{volume}{D81} (\bibinfo{year}{2010}) \bibinfo{pages}{094019},
  \eprint{1003.2190}.

\bibtype{Article}%
\bibitem{Signori:2013mda}
\bibinfo{author}{Andrea Signori}, \bibinfo{author}{Alessandro Bacchetta},
  \bibinfo{author}{Marco Radici}, \bibinfo{author}{Gunar Schnell},
  \bibinfo{title}{{Investigations into the flavor dependence of partonic
  transverse momentum}}, \bibinfo{journal}{JHEP} \bibinfo{volume}{11}
  (\bibinfo{year}{2013}) \bibinfo{pages}{194},
  \bibinfo{doi}{\doi{10.1007/JHEP11(2013)194}}, \eprint{1309.3507}.

\bibtype{Article}%
\bibitem{Gardiner:1970wy}
\bibinfo{author}{C.~W. Gardiner}, \bibinfo{author}{D.~P. Majumdar},
  \bibinfo{title}{{Effect of a transverse momentum distribution in the parton
  model}}, \bibinfo{journal}{Phys. Rev. D} \bibinfo{volume}{2}
  (\bibinfo{year}{1970}) \bibinfo{pages}{2040--2047}.

\bibtype{Article}%
\bibitem{Moos:2025sal}
\bibinfo{author}{Valentin Moos}, \bibinfo{author}{Ignazio Scimemi},
  \bibinfo{author}{Alexey Vladimirov}, \bibinfo{author}{Pia Zurita},
  \bibinfo{title}{{Determination of unpolarized TMD distributions from the fit
  of Drell-Yan and SIDIS data at N$^{4}$LL}}, \bibinfo{journal}{JHEP}
  \bibinfo{volume}{11} (\bibinfo{year}{2025}) \bibinfo{pages}{134},
  \bibinfo{doi}{\doi{10.1007/JHEP11(2025)134}}, \eprint{2503.11201}.

\bibtype{Article}%
\bibitem{Konychev:2005iy}
\bibinfo{author}{Anton~V. Konychev}, \bibinfo{author}{Pavel~M. Nadolsky},
  \bibinfo{title}{{Universality of the Collins-Soper-Sterman nonperturbative
  function in gauge boson production}}, \bibinfo{journal}{Phys.Lett.}
  \bibinfo{volume}{B633} (\bibinfo{year}{2006}) \bibinfo{pages}{710--714},
  \eprint{hep-ph/0506225}.

\bibtype{Article}%
\bibitem{Qiu:2000hf}
\bibinfo{author}{Jian-wei Qiu}, \bibinfo{author}{Xiao-fei Zhang},
  \bibinfo{title}{{Role of the nonperturbative input in QCD resummed Drell-Yan
  $Q_{T}$ distributions}}, \bibinfo{journal}{Phys. Rev.} \bibinfo{volume}{D63}
  (\bibinfo{year}{2001}) \bibinfo{pages}{114011}, \eprint{hep-ph/0012348}.

\bibtype{Article}%
\bibitem{Landry:2002ix}
\bibinfo{author}{F. Landry}, \bibinfo{author}{R. Brock},
  \bibinfo{author}{Pavel~M. Nadolsky}, \bibinfo{author}{C.P. Yuan},
  \bibinfo{title}{{Tevatron Run-1 $Z$ boson data and Collins-Soper-Sterman
  resummation formalism}}, \bibinfo{journal}{Phys.Rev.} \bibinfo{volume}{D67}
  (\bibinfo{year}{2003}) \bibinfo{pages}{073016}, \eprint{hep-ph/0212159}.

\bibtype{Article}%
\bibitem{DAlesio:2014mrz}
\bibinfo{author}{Umberto D'Alesio}, \bibinfo{author}{Miguel~G. Echevarria},
  \bibinfo{author}{Stefano Melis}, \bibinfo{author}{Ignazio Scimemi},
  \bibinfo{title}{{Non-perturbative QCD effects in $q_{T}$ spectra of Drell-Yan
  and Z-boson production}}, \bibinfo{journal}{JHEP} \bibinfo{volume}{11}
  (\bibinfo{year}{2014}) \bibinfo{pages}{098},
  \bibinfo{doi}{\doi{10.1007/JHEP11(2014)098}}, \eprint{1407.3311}.

\bibtype{Article}%
\bibitem{Sun:2014dqm}
\bibinfo{author}{Peng Sun}, \bibinfo{author}{Joshua Isaacson},
  \bibinfo{author}{C.~P. Yuan}, \bibinfo{author}{Feng Yuan},
  \bibinfo{title}{{Nonperturbative functions for SIDIS and
  Drell\textendash{}Yan processes}}, \bibinfo{journal}{Int. J. Mod. Phys. A}
  \bibinfo{volume}{33} (\bibinfo{number}{11}) (\bibinfo{year}{2018})
  \bibinfo{pages}{1841006}, \eprint{1406.3073}.

\bibtype{Article}%
\bibitem{Bacchetta:2017gcc}
\bibinfo{author}{Alessandro Bacchetta}, \bibinfo{author}{Filippo Delcarro},
  \bibinfo{author}{Cristian Pisano}, \bibinfo{author}{Marco Radici},
  \bibinfo{author}{Andrea Signori}, \bibinfo{title}{{Extraction of partonic
  transverse momentum distributions from semi-inclusive deep-inelastic
  scattering, Drell-Yan and Z-boson production}}, \bibinfo{journal}{JHEP}
  \bibinfo{volume}{06} (\bibinfo{year}{2017}) \bibinfo{pages}{081},
  \bibinfo{doi}{\doi{10.1007/JHEP06(2017)081}}, \bibinfo{note}{[Erratum: JHEP
  06, 051 (2019)]}, \eprint{1703.10157}.

\bibtype{Article}%
\bibitem{Scimemi:2017etj}
\bibinfo{author}{Ignazio Scimemi}, \bibinfo{author}{Alexey Vladimirov},
  \bibinfo{title}{{Analysis of vector boson production within TMD
  factorization}}, \bibinfo{journal}{Eur. Phys. J.} \bibinfo{volume}{C78}
  (\bibinfo{number}{2}) (\bibinfo{year}{2018}) \bibinfo{pages}{89},
  \eprint{1706.01473}.

\bibtype{Article}%
\bibitem{Bertone:2019nxa}
\bibinfo{author}{Valerio Bertone}, \bibinfo{author}{Ignazio Scimemi},
  \bibinfo{author}{Alexey Vladimirov}, \bibinfo{title}{{Extraction of
  unpolarized quark transverse momentum dependent parton distributions from
  Drell-Yan/Z-boson production}}, \bibinfo{journal}{JHEP} \bibinfo{volume}{06}
  (\bibinfo{year}{2019}) \bibinfo{pages}{028},
  \bibinfo{doi}{\doi{10.1007/JHEP06(2019)028}}, \eprint{1902.08474}.

\bibtype{Article}%
\bibitem{Bacchetta:2019sam}
\bibinfo{author}{Alessandro Bacchetta}, \bibinfo{author}{Valerio Bertone},
  \bibinfo{author}{Chiara Bissolotti}, \bibinfo{author}{Giuseppe Bozzi},
  \bibinfo{author}{Filippo Delcarro}, \bibinfo{author}{Fulvio Piacenza},
  \bibinfo{author}{Marco Radici},
  \bibinfo{title}{{Transverse-momentum-dependent parton distributions up to
  N$^{3}$LL from Drell-Yan data}}, \bibinfo{journal}{JHEP} \bibinfo{volume}{07}
  (\bibinfo{year}{2020}) \bibinfo{pages}{117}, \eprint{1912.07550}.

\bibtype{Article}%
\bibitem{Scimemi:2019cmh}
\bibinfo{author}{Ignazio Scimemi}, \bibinfo{author}{Alexey Vladimirov},
  \bibinfo{title}{{Non-perturbative structure of semi-inclusive deep-inelastic
  and Drell-Yan scattering at small transverse momentum}},
  \bibinfo{journal}{JHEP} \bibinfo{volume}{06} (\bibinfo{year}{2020})
  \bibinfo{pages}{137}, \eprint{1912.06532}.

\bibtype{Article}%
\bibitem{Vladimirov:2019bfa}
\bibinfo{author}{Alexey Vladimirov}, \bibinfo{title}{{Pion-induced Drell-Yan
  processes within TMD factorization}}, \bibinfo{journal}{JHEP}
  \bibinfo{volume}{10} (\bibinfo{year}{2019}) \bibinfo{pages}{090},
  \bibinfo{doi}{\doi{10.1007/JHEP10(2019)090}}, \eprint{1907.10356}.

\bibtype{Article}%
\bibitem{Cerutti:2022lmb}
\bibinfo{author}{Matteo Cerutti}, \bibinfo{author}{Lorenzo Rossi},
  \bibinfo{author}{Simone Venturini}, \bibinfo{author}{Alessandro Bacchetta},
  \bibinfo{author}{Valerio Bertone}, \bibinfo{author}{Chiara Bissolotti},
  \bibinfo{author}{Marco Radici} (\bibinfo{collaboration}{MAP
  (Multi-dimensional Analyses of Partonic distributions)}),
  \bibinfo{title}{{Extraction of pion transverse momentum distributions from
  Drell-Yan data}}, \bibinfo{journal}{Phys. Rev. D} \bibinfo{volume}{107}
  (\bibinfo{number}{1}) (\bibinfo{year}{2023}) \bibinfo{pages}{014014},
  \bibinfo{doi}{\doi{10.1103/PhysRevD.107.014014}}, \eprint{2210.01733}.

\bibtype{Article}%
\bibitem{Bacchetta:2022awv}
\bibinfo{author}{Alessandro Bacchetta}, \bibinfo{author}{Valerio Bertone},
  \bibinfo{author}{Chiara Bissolotti}, \bibinfo{author}{Giuseppe Bozzi},
  \bibinfo{author}{Matteo Cerutti}, \bibinfo{author}{Fulvio Piacenza},
  \bibinfo{author}{Marco Radici}, \bibinfo{author}{Andrea Signori}
  (\bibinfo{collaboration}{MAP (Multi-dimensional Analyses of Partonic
  distributions)}), \bibinfo{title}{{Unpolarized transverse momentum
  distributions from a global fit of Drell-Yan and semi-inclusive
  deep-inelastic scattering data}}, \bibinfo{journal}{JHEP}
  \bibinfo{volume}{10} (\bibinfo{year}{2022}) \bibinfo{pages}{127},
  \bibinfo{doi}{\doi{10.1007/JHEP10(2022)127}}, \eprint{2206.07598}.

\bibtype{Article}%
\bibitem{Barry:2023qqh}
\bibinfo{author}{P.~C. Barry}, \bibinfo{author}{L. Gamberg},
  \bibinfo{author}{W. Melnitchouk}, \bibinfo{author}{E. Moffat},
  \bibinfo{author}{D. Pitonyak}, \bibinfo{author}{A. Prokudin},
  \bibinfo{author}{N. Sato} (\bibinfo{collaboration}{Jefferson Lab Angular
  Momentum (JAM)}), \bibinfo{title}{{Tomography of pions and protons via
  transverse momentum dependent distributions}}, \bibinfo{journal}{Phys. Rev.
  D} \bibinfo{volume}{108} (\bibinfo{number}{9}) (\bibinfo{year}{2023})
  \bibinfo{pages}{L091504}, \bibinfo{doi}{\doi{10.1103/PhysRevD.108.L091504}},
  \eprint{2302.01192}.

\bibtype{Article}%
\bibitem{Isaacson:2023iui}
\bibinfo{author}{Joshua Isaacson}, \bibinfo{author}{Yao Fu},
  \bibinfo{author}{C.~P. Yuan}, \bibinfo{title}{{Improving resbos for the
  precision needs of the LHC}}, \bibinfo{journal}{Phys. Rev. D}
  \bibinfo{volume}{110} (\bibinfo{number}{7}) (\bibinfo{year}{2024})
  \bibinfo{pages}{073002}, \bibinfo{doi}{\doi{10.1103/PhysRevD.110.073002}},
  \eprint{2311.09916}.

\bibtype{Article}%
\bibitem{Aslan:2024nqg}
\bibinfo{author}{F. Aslan}, \bibinfo{author}{M. Boglione},
  \bibinfo{author}{J.~O. Gonzalez-Hernandez}, \bibinfo{author}{T. Rainaldi},
  \bibinfo{author}{T.~C. Rogers}, \bibinfo{author}{A. Simonelli},
  \bibinfo{title}{{Phenomenology of TMD parton distributions in Drell-Yan and
  Z0 boson production in a hadron structure oriented approach}},
  \bibinfo{journal}{Phys. Rev. D} \bibinfo{volume}{110} (\bibinfo{number}{7})
  (\bibinfo{year}{2024}) \bibinfo{pages}{074016},
  \bibinfo{doi}{\doi{10.1103/PhysRevD.110.074016}}, \eprint{2401.14266}.

\bibtype{Article}%
\bibitem{Bacchetta:2024qre}
\bibinfo{author}{Alessandro Bacchetta}, \bibinfo{author}{Valerio Bertone},
  \bibinfo{author}{Chiara Bissolotti}, \bibinfo{author}{Giuseppe Bozzi},
  \bibinfo{author}{Matteo Cerutti}, \bibinfo{author}{Filippo Delcarro},
  \bibinfo{author}{Marco Radici}, \bibinfo{author}{Lorenzo Rossi},
  \bibinfo{author}{Andrea Signori} (\bibinfo{collaboration}{MAP
  (Multi-dimensional Analyses of Partonic distributions)}),
  \bibinfo{title}{{Flavor dependence of unpolarized quark transverse momentum
  distributions from a global fit}}, \bibinfo{journal}{JHEP}
  \bibinfo{volume}{08} (\bibinfo{year}{2024}) \bibinfo{pages}{232},
  \bibinfo{doi}{\doi{10.1007/JHEP08(2024)232}}, \eprint{2405.13833}.

\bibtype{Article}%
\bibitem{Rossi:2025pwh}
\bibinfo{author}{Lorenzo Rossi}, \bibinfo{author}{Alessandro Bacchetta},
  \bibinfo{author}{Matteo Cerutti}, \bibinfo{author}{Marco Radici}
  (\bibinfo{collaboration}{MAP (Multi-dimensional Analyses of Partonic
  distributions)}), \bibinfo{title}{{New insights from the flavor dependence of
  quark transverse momentum distributions in the pion}},
  \bibinfo{journal}{Phys. Lett. B} \bibinfo{volume}{877} (\bibinfo{year}{2026})
  \bibinfo{pages}{140482}, \bibinfo{doi}{\doi{10.1016/j.physletb.2026.140482}},
  \eprint{2509.25098}.

\bibtype{Article}%
\bibitem{Aybat:2011zv}
\bibinfo{author}{S.Mert Aybat}, \bibinfo{author}{Ted~C. Rogers},
  \bibinfo{title}{{TMD Parton Distribution and Fragmentation Functions with QCD
  Evolution}}, \bibinfo{journal}{Phys.Rev.} \bibinfo{volume}{D83}
  (\bibinfo{year}{2011}) \bibinfo{pages}{114042}, \eprint{1101.5057}.

\bibtype{Article}%
\bibitem{Kulesza:2002rh}
\bibinfo{author}{Anna Kulesza}, \bibinfo{author}{George~F. Sterman},
  \bibinfo{author}{Werner Vogelsang}, \bibinfo{title}{{Joint resummation in
  electroweak boson production}}, \bibinfo{journal}{Phys.Rev.}
  \bibinfo{volume}{D66} (\bibinfo{year}{2002}) \bibinfo{pages}{014011},
  \eprint{hep-ph/0202251}.

\bibtype{Article}%
\bibitem{Kulesza:2003wn}
\bibinfo{author}{Anna Kulesza}, \bibinfo{author}{George~F. Sterman},
  \bibinfo{author}{Werner Vogelsang}, \bibinfo{title}{{Joint resummation for
  Higgs production}}, \bibinfo{journal}{Phys. Rev.} \bibinfo{volume}{D69}
  (\bibinfo{year}{2004}) \bibinfo{pages}{014012}, \eprint{hep-ph/0309264}.

\bibtype{Article}%
\bibitem{Catani:2000vq}
\bibinfo{author}{Stefano Catani}, \bibinfo{author}{Daniel de Florian},
  \bibinfo{author}{Massimiliano Grazzini}, \bibinfo{title}{{Universality of
  nonleading logarithmic contributions in transverse momentum distributions}},
  \bibinfo{journal}{Nucl. Phys. B} \bibinfo{volume}{596} (\bibinfo{year}{2001})
  \bibinfo{pages}{299--312},
  \bibinfo{doi}{\doi{10.1016/S0550-3213(00)00617-9}}, \eprint{hep-ph/0008184}.

\bibtype{Article}%
\bibitem{Catani:2003zt}
\bibinfo{author}{Stefano Catani}, \bibinfo{author}{Daniel de Florian},
  \bibinfo{author}{Massimiliano Grazzini}, \bibinfo{author}{Paolo Nason},
  \bibinfo{title}{{Soft gluon resummation for Higgs boson production at hadron
  colliders}}, \bibinfo{journal}{JHEP} \bibinfo{volume}{07}
  (\bibinfo{year}{2003}) \bibinfo{pages}{028},
  \bibinfo{doi}{\doi{10.1088/1126-6708/2003/07/028}}, \eprint{hep-ph/0306211}.

\bibtype{Article}%
\bibitem{Bozzi:2003jy}
\bibinfo{author}{G. Bozzi}, \bibinfo{author}{S. Catani}, \bibinfo{author}{D. de
  Florian}, \bibinfo{author}{M. Grazzini}, \bibinfo{title}{{The $q_T$ spectrum
  of the Higgs boson at the LHC in QCD perturbation theory}},
  \bibinfo{journal}{Phys.Lett.} \bibinfo{volume}{B564} (\bibinfo{year}{2003})
  \bibinfo{pages}{65--72}, \eprint{hep-ph/0302104}.

\bibtype{Article}%
\bibitem{Boglione:2023duo}
\bibinfo{author}{M. Boglione}, \bibinfo{author}{A. Simonelli},
  \bibinfo{title}{{Full treatment of the thrust distribution in single
  inclusive e{+}e{-} h X processes}}, \bibinfo{journal}{JHEP}
  \bibinfo{volume}{09} (\bibinfo{year}{2023}) \bibinfo{pages}{006},
  \bibinfo{doi}{\doi{10.1007/JHEP09(2023)006}}, \eprint{2306.02937}.

\bibtype{Article}%
\bibitem{Bozzi:2005wk}
\bibinfo{author}{Giuseppe Bozzi}, \bibinfo{author}{Stefano Catani},
  \bibinfo{author}{Daniel de Florian}, \bibinfo{author}{Massimiliano Grazzini},
  \bibinfo{title}{{Transverse-momentum resummation and the spectrum of the
  Higgs boson at the LHC}}, \bibinfo{journal}{Nucl. Phys. B}
  \bibinfo{volume}{737} (\bibinfo{year}{2006}) \bibinfo{pages}{73--120},
  \bibinfo{doi}{\doi{10.1016/j.nuclphysb.2005.12.022}},
  \eprint{hep-ph/0508068}.

\bibtype{Article}%
\bibitem{Vladimirov:2020umg}
\bibinfo{author}{Alexey~A. Vladimirov}, \bibinfo{title}{{Self-contained
  definition of the Collins-Soper kernel}}, \bibinfo{journal}{Phys. Rev. Lett.}
  \bibinfo{volume}{125} (\bibinfo{number}{19}) (\bibinfo{year}{2020})
  \bibinfo{pages}{192002}, \eprint{2003.02288}.

\bibtype{Article}%
\bibitem{LatticePartonLPC:2022eev}
\bibinfo{author}{Min-Huan Chu}, et al. (\bibinfo{collaboration}{Lattice Parton
  (LPC)}), \bibinfo{title}{{Nonperturbative determination of the Collins-Soper
  kernel from quasitransverse-momentum-dependent wave functions}},
  \bibinfo{journal}{Phys. Rev. D} \bibinfo{volume}{106} (\bibinfo{number}{3})
  (\bibinfo{year}{2022}) \bibinfo{pages}{034509},
  \bibinfo{doi}{\doi{10.1103/PhysRevD.106.034509}}, \eprint{2204.00200}.

\bibtype{Article}%
\bibitem{Avkhadiev:2023poz}
\bibinfo{author}{Artur Avkhadiev}, \bibinfo{author}{Phiala~E. Shanahan},
  \bibinfo{author}{Michael~L. Wagman}, \bibinfo{author}{Yong Zhao},
  \bibinfo{title}{{Collins-Soper kernel from lattice QCD at the physical pion
  mass}}, \bibinfo{journal}{Phys. Rev. D} \bibinfo{volume}{108}
  (\bibinfo{number}{11}) (\bibinfo{year}{2023}) \bibinfo{pages}{114505},
  \bibinfo{doi}{\doi{10.1103/PhysRevD.108.114505}}, \eprint{2307.12359}.

\bibtype{Article}%
\bibitem{Shu:2023cot}
\bibinfo{author}{Hai-Tao Shu}, \bibinfo{author}{Maximilian Schlemmer},
  \bibinfo{author}{Tobias Sizmann}, \bibinfo{author}{Alexey Vladimirov},
  \bibinfo{author}{Lisa Walter}, \bibinfo{author}{Michael Engelhardt},
  \bibinfo{author}{Andreas Sch{\"a}fer}, \bibinfo{author}{Yi-Bo Yang},
  \bibinfo{title}{{Universality of the Collins-Soper kernel in lattice
  calculations}}, \bibinfo{journal}{Phys. Rev. D} \bibinfo{volume}{108}
  (\bibinfo{number}{7}) (\bibinfo{year}{2023}) \bibinfo{pages}{074519},
  \bibinfo{doi}{\doi{10.1103/PhysRevD.108.074519}}, \eprint{2302.06502}.

\bibtype{Article}%
\bibitem{Avkhadiev:2024mgd}
\bibinfo{author}{Artur Avkhadiev}, \bibinfo{author}{Phiala~E. Shanahan},
  \bibinfo{author}{Michael~L. Wagman}, \bibinfo{author}{Yong Zhao},
  \bibinfo{title}{{Determination of the Collins-Soper Kernel from Lattice
  QCD}}, \bibinfo{journal}{Phys. Rev. Lett.} \bibinfo{volume}{132}
  (\bibinfo{number}{23}) (\bibinfo{year}{2024}) \bibinfo{pages}{231901},
  \bibinfo{doi}{\doi{10.1103/PhysRevLett.132.231901}}, \eprint{2402.06725}.

\bibtype{Article}%
\bibitem{Bollweg:2024zet}
\bibinfo{author}{Dennis Bollweg}, \bibinfo{author}{Xiang Gao},
  \bibinfo{author}{Swagato Mukherjee}, \bibinfo{author}{Yong Zhao},
  \bibinfo{title}{{Nonperturbative Collins-Soper kernel from chiral quarks with
  physical masses}}, \bibinfo{journal}{Phys. Lett. B} \bibinfo{volume}{852}
  (\bibinfo{year}{2024}) \bibinfo{pages}{138617},
  \bibinfo{doi}{\doi{10.1016/j.physletb.2024.138617}}, \eprint{2403.00664}.

\bibtype{Article}%
\bibitem{Avkhadiev:2025wps}
\bibinfo{author}{Artur Avkhadiev}, \bibinfo{author}{Valerio Bertone},
  \bibinfo{author}{Chiara Bissolotti}, \bibinfo{author}{Matteo Cerutti},
  \bibinfo{author}{Yang Fu}, \bibinfo{author}{Simone Rodini},
  \bibinfo{author}{Phiala Shanahan}, \bibinfo{author}{Michael Wagman},
  \bibinfo{author}{Yong Zhao}, \bibinfo{title}{{Extraction of the Collins-Soper
  Kernel from a Joint Analysis of Experimental and Lattice Data}},
  \bibinfo{journal}{Phys. Rev. Lett.} \bibinfo{volume}{136}
  (\bibinfo{number}{17}) (\bibinfo{year}{2026}) \bibinfo{pages}{171902},
  \bibinfo{doi}{\doi{10.1103/zphz-4k8q}}, \eprint{2510.26489}.

\bibtype{Article}%
\bibitem{ATLAS:2015iiu}
\bibinfo{author}{Georges Aad}, et al. (\bibinfo{collaboration}{ATLAS}),
  \bibinfo{title}{{Measurement of the transverse momentum and $\phi ^*_{\eta }$
  distributions of Drell{\textendash}Yan lepton pairs in
  proton{\textendash}proton collisions at $\sqrt{s}=8$ TeV with the ATLAS
  detector}}, \bibinfo{journal}{Eur. Phys. J. C} \bibinfo{volume}{76}
  (\bibinfo{number}{5}) (\bibinfo{year}{2016}) \bibinfo{pages}{291},
  \bibinfo{doi}{\doi{10.1140/epjc/s10052-016-4070-4}}, \eprint{1512.02192}.

\bibtype{Article}%
\bibitem{Efremov:2004tp}
\bibinfo{author}{A.~V. Efremov}, \bibinfo{author}{K. Goeke},
  \bibinfo{author}{S. Menzel}, \bibinfo{author}{A. Metz}, \bibinfo{author}{P.
  Schweitzer}, \bibinfo{title}{{Sivers effect in semi-inclusive DIS and in the
  Drell-Yan process}}, \bibinfo{journal}{Phys. Lett.} \bibinfo{volume}{B612}
  (\bibinfo{year}{2005}) \bibinfo{pages}{233--244}, \eprint{hep-ph/0412353}.

\bibtype{Article}%
\bibitem{Anselmino:2007fs}
\bibinfo{author}{M. Anselmino}, \bibinfo{author}{M. Boglione},
  \bibinfo{author}{U. D'Alesio}, \bibinfo{author}{A. Kotzinian},
  \bibinfo{author}{F. Murgia}, et al., \bibinfo{title}{{Transversity and
  Collins functions from SIDIS and $e^+e^-$ data}},
  \bibinfo{journal}{Phys.Rev.} \bibinfo{volume}{D75} (\bibinfo{year}{2007})
  \bibinfo{pages}{054032}, \eprint{hep-ph/0701006}.

\bibtype{Article}%
\bibitem{Anselmino:2008jk}
\bibinfo{author}{M. Anselmino}, \bibinfo{author}{M. Boglione},
  \bibinfo{author}{U. D'Alesio}, \bibinfo{author}{A. Kotzinian},
  \bibinfo{author}{F. Murgia}, \bibinfo{author}{A. Prokudin},
  \bibinfo{author}{S. Melis}, \bibinfo{title}{{Update on transversity and
  Collins functions from SIDIS and e+ e- data}}, \bibinfo{journal}{Nucl. Phys.
  B Proc. Suppl.} \bibinfo{volume}{191} (\bibinfo{year}{2009})
  \bibinfo{pages}{98--107},
  \bibinfo{doi}{\doi{10.1016/j.nuclphysbps.2009.03.117}}, \eprint{0812.4366}.

\bibtype{Article}%
\bibitem{Zhang:2008nu}
\bibinfo{author}{Bing Zhang}, \bibinfo{author}{Zhun Lu},
  \bibinfo{author}{Bo-Qiang Ma}, \bibinfo{author}{Ivan Schmidt},
  \bibinfo{title}{{Extracting Boer-Mulders functions from p+D Drell-Yan
  processes}}, \bibinfo{journal}{Phys. Rev. D} \bibinfo{volume}{77}
  (\bibinfo{year}{2008}) \bibinfo{pages}{054011},
  \bibinfo{doi}{\doi{10.1103/PhysRevD.77.054011}}, \eprint{0803.1692}.

\bibtype{Article}%
\bibitem{Barone:2009hw}
\bibinfo{author}{Vincenzo Barone}, \bibinfo{author}{Stefano Melis},
  \bibinfo{author}{Alexei Prokudin}, \bibinfo{title}{{The Boer-Mulders effect
  in unpolarized SIDIS: An Analysis of the COMPASS and HERMES data on the cos 2
  phi asymmetry}}, \bibinfo{journal}{Phys. Rev. D} \bibinfo{volume}{81}
  (\bibinfo{year}{2010}) \bibinfo{pages}{114026},
  \bibinfo{doi}{\doi{10.1103/PhysRevD.81.114026}}, \eprint{0912.5194}.

\bibtype{Article}%
\bibitem{Lu:2009ip}
\bibinfo{author}{Zhun Lu}, \bibinfo{author}{Ivan Schmidt},
  \bibinfo{title}{{Updating Boer-Mulders functions from unpolarized pd and pp
  Drell-Yan data}}, \bibinfo{journal}{Phys. Rev. D} \bibinfo{volume}{81}
  (\bibinfo{year}{2010}) \bibinfo{pages}{034023},
  \bibinfo{doi}{\doi{10.1103/PhysRevD.81.034023}}, \eprint{0912.2031}.

\bibtype{Article}%
\bibitem{Barone:2010gk}
\bibinfo{author}{Vincenzo Barone}, \bibinfo{author}{Stefano Melis},
  \bibinfo{author}{Alexei Prokudin}, \bibinfo{title}{{Azimuthal asymmetries in
  unpolarized Drell-Yan processes and the Boer-Mulders distributions of
  antiquarks}}, \bibinfo{journal}{Phys. Rev. D} \bibinfo{volume}{82}
  (\bibinfo{year}{2010}) \bibinfo{pages}{114025},
  \bibinfo{doi}{\doi{10.1103/PhysRevD.82.114025}}, \eprint{1009.3423}.

\bibtype{Article}%
\bibitem{Anselmino:2012aa}
\bibinfo{author}{M. Anselmino}, \bibinfo{author}{M. Boglione},
  \bibinfo{author}{S. Melis}, \bibinfo{title}{{A Strategy towards the
  extraction of the Sivers function with TMD evolution}},
  \bibinfo{journal}{Phys.Rev.} \bibinfo{volume}{D86} (\bibinfo{year}{2012})
  \bibinfo{pages}{014028}, \eprint{1204.1239}.

\bibtype{Article}%
\bibitem{Anselmino:2013vqa}
\bibinfo{author}{M. Anselmino}, \bibinfo{author}{M. Boglione},
  \bibinfo{author}{U. D'Alesio}, \bibinfo{author}{S. Melis},
  \bibinfo{author}{F. Murgia}, et al., \bibinfo{title}{{Simultaneous extraction
  of transversity and Collins functions from new SIDIS and $e^+e^-$ data}},
  \bibinfo{journal}{Phys.Rev.} \bibinfo{volume}{D87} (\bibinfo{year}{2013})
  \bibinfo{pages}{094019}, \eprint{1303.3822}.

\bibtype{Article}%
\bibitem{Anselmino:2015sxa}
\bibinfo{author}{M. Anselmino}, \bibinfo{author}{M. Boglione},
  \bibinfo{author}{U. D'Alesio}, \bibinfo{author}{J.~O. Gonzalez~Hernandez},
  \bibinfo{author}{S. Melis}, \bibinfo{author}{F. Murgia}, \bibinfo{author}{A.
  Prokudin}, \bibinfo{title}{{Collins functions for pions from SIDIS and new
  $e^+e^-$ data: a first glance at their transverse momentum dependence}},
  \bibinfo{journal}{Phys. Rev. D} \bibinfo{volume}{92} (\bibinfo{number}{11})
  (\bibinfo{year}{2015}) \bibinfo{pages}{114023},
  \bibinfo{doi}{\doi{10.1103/PhysRevD.92.114023}}, \eprint{1510.05389}.

\bibtype{Article}%
\bibitem{Kang:2015msa}
\bibinfo{author}{Zhong-Bo Kang}, \bibinfo{author}{Alexei Prokudin},
  \bibinfo{author}{Peng Sun}, \bibinfo{author}{Feng Yuan},
  \bibinfo{title}{{Extraction of Quark Transversity Distribution and Collins
  Fragmentation Functions with QCD Evolution}}, \bibinfo{journal}{Phys. Rev.}
  \bibinfo{volume}{D93} (\bibinfo{number}{1}) (\bibinfo{year}{2016})
  \bibinfo{pages}{014009}, \eprint{1505.05589}.

\bibtype{Article}%
\bibitem{Kang:2014zza}
\bibinfo{author}{Zhong-Bo Kang}, \bibinfo{author}{Alexei Prokudin},
  \bibinfo{author}{Peng Sun}, \bibinfo{author}{Feng Yuan},
  \bibinfo{title}{{Nucleon tensor charge from Collins azimuthal asymmetry
  measurements}}, \bibinfo{journal}{Phys. Rev. D} \bibinfo{volume}{91}
  (\bibinfo{year}{2015}) \bibinfo{pages}{071501},
  \bibinfo{doi}{\doi{10.1103/PhysRevD.91.071501}}, \eprint{1410.4877}.

\bibtype{Article}%
\bibitem{Barone:2015ksa}
\bibinfo{author}{V. Barone}, \bibinfo{author}{M. Boglione},
  \bibinfo{author}{J.~O. Gonzalez~Hernandez}, \bibinfo{author}{S. Melis},
  \bibinfo{title}{{Phenomenological analysis of azimuthal asymmetries in
  unpolarized semi-inclusive deep inelastic scattering}},
  \bibinfo{journal}{Phys. Rev.} \bibinfo{volume}{D91} (\bibinfo{number}{7})
  (\bibinfo{year}{2015}) \bibinfo{pages}{074019}, \eprint{1502.04214}.

\bibtype{Article}%
\bibitem{Anselmino:2015fty}
\bibinfo{author}{M. Anselmino}, \bibinfo{author}{M. Boglione},
  \bibinfo{author}{U. D'Alesio}, \bibinfo{author}{J.~O. Gonzalez~Hernandez},
  \bibinfo{author}{S. Melis}, \bibinfo{author}{F. Murgia}, \bibinfo{author}{A.
  Prokudin}, \bibinfo{title}{{Extracting the Kaon Collins function from
  $e^+e^-$ hadron pair production data}}, \bibinfo{journal}{Phys. Rev. D}
  \bibinfo{volume}{93} (\bibinfo{number}{3}) (\bibinfo{year}{2016})
  \bibinfo{pages}{034025}, \bibinfo{doi}{\doi{10.1103/PhysRevD.93.034025}},
  \eprint{1512.02252}.

\bibtype{Article}%
\bibitem{Anselmino:2016uie}
\bibinfo{author}{M. Anselmino}, \bibinfo{author}{M. Boglione},
  \bibinfo{author}{U. D'Alesio}, \bibinfo{author}{F. Murgia},
  \bibinfo{author}{A. Prokudin}, \bibinfo{title}{{Study of the sign change of
  the Sivers function from STAR Collaboration W/Z production data}},
  \bibinfo{journal}{JHEP} \bibinfo{volume}{04} (\bibinfo{year}{2017})
  \bibinfo{pages}{046}, \eprint{1612.06413}.

\bibtype{Article}%
\bibitem{Lin:2017stx}
\bibinfo{author}{Huey-Wen Lin}, \bibinfo{author}{W. Melnitchouk},
  \bibinfo{author}{Alexei Prokudin}, \bibinfo{author}{N. Sato},
  \bibinfo{author}{H. Shows}, \bibinfo{title}{{First Monte Carlo Global
  Analysis of Nucleon Transversity with Lattice QCD Constraints}},
  \bibinfo{journal}{Phys. Rev. Lett.} \bibinfo{volume}{120}
  (\bibinfo{number}{15}) (\bibinfo{year}{2018}) \bibinfo{pages}{152502},
  \eprint{1710.09858}.

\bibtype{Article}%
\bibitem{Christova:2020ahe}
\bibinfo{author}{E. Christova}, \bibinfo{author}{D. Kotlorz},
  \bibinfo{author}{E. Leader}, \bibinfo{title}{{New study of the Boer-Mulders
  function: Implications for the quark and hadron transverse momenta}},
  \bibinfo{journal}{Phys. Rev. D} \bibinfo{volume}{102} (\bibinfo{number}{1})
  (\bibinfo{year}{2020}) \bibinfo{pages}{014035},
  \bibinfo{doi}{\doi{10.1103/PhysRevD.102.014035}}, \eprint{2004.02117}.

\bibtype{Article}%
\bibitem{DAlesio:2020vtw}
\bibinfo{author}{Umberto D'Alesio}, \bibinfo{author}{Carlo Flore},
  \bibinfo{author}{Alexei Prokudin}, \bibinfo{title}{{Role of the Soffer bound
  in determination of transversity and the tensor charge}},
  \bibinfo{journal}{Phys. Lett.} \bibinfo{volume}{B803} (\bibinfo{year}{2020})
  \bibinfo{pages}{135347}, \eprint{2001.01573}.

\bibtype{Article}%
\bibitem{Bhattacharya:2021twu}
\bibinfo{author}{Shohini Bhattacharya}, \bibinfo{author}{Zhong-Bo Kang},
  \bibinfo{author}{Andreas Metz}, \bibinfo{author}{Gregory Penn},
  \bibinfo{author}{Daniel Pitonyak}, \bibinfo{title}{{First global QCD analysis
  of the TMD $g_{1T}$ from semi-inclusive DIS data}}, \bibinfo{journal}{Phys.
  Rev. D} \bibinfo{volume}{105} (\bibinfo{number}{3}) (\bibinfo{year}{2022})
  \bibinfo{pages}{034007}, \bibinfo{doi}{\doi{10.1103/PhysRevD.105.034007}},
  \eprint{2110.10253}.

\bibtype{Article}%
\bibitem{Zeng:2022lbo}
\bibinfo{author}{Chunhua Zeng}, \bibinfo{author}{Tianbo Liu},
  \bibinfo{author}{Peng Sun}, \bibinfo{author}{Yuxiang Zhao},
  \bibinfo{title}{{Toward three-dimensional nucleon structures at the
  Electron-Ion Collider in China: A study of the Sivers function}},
  \bibinfo{journal}{Phys. Rev. D} \bibinfo{volume}{106} (\bibinfo{number}{9})
  (\bibinfo{year}{2022}) \bibinfo{pages}{094039},
  \bibinfo{doi}{\doi{10.1103/PhysRevD.106.094039}}, \eprint{2208.14620}.

\bibtype{Article}%
\bibitem{Horstmann:2022xkk}
\bibinfo{author}{Malin Horstmann}, \bibinfo{author}{Andreas Schafer},
  \bibinfo{author}{Alexey Vladimirov}, \bibinfo{title}{{Study of the
  worm-gear-T function g1T with semi-inclusive DIS data}},
  \bibinfo{journal}{Phys. Rev. D} \bibinfo{volume}{107} (\bibinfo{number}{3})
  (\bibinfo{year}{2023}) \bibinfo{pages}{034016},
  \bibinfo{doi}{\doi{10.1103/PhysRevD.107.034016}}, \eprint{2210.07268}.

\bibtype{Article}%
\bibitem{Zeng:2023nnb}
\bibinfo{author}{Chunhua Zeng}, \bibinfo{author}{Hongxin Dong},
  \bibinfo{author}{Tianbo Liu}, \bibinfo{author}{Peng Sun},
  \bibinfo{author}{Yuxiang Zhao}, \bibinfo{title}{{Role of sea quarks in the
  nucleon transverse spin}}, \bibinfo{journal}{Phys. Rev. D}
  \bibinfo{volume}{109} (\bibinfo{number}{5}) (\bibinfo{year}{2024})
  \bibinfo{pages}{056002}, \bibinfo{doi}{\doi{10.1103/PhysRevD.109.056002}},
  \eprint{2310.15532}.

\bibtype{Article}%
\bibitem{Zeng:2024gun}
\bibinfo{author}{Chunhua Zeng}, \bibinfo{author}{Hongxin Dong},
  \bibinfo{author}{Tianbo Liue}, \bibinfo{author}{Peng Sun},
  \bibinfo{author}{Yuxiang Zhao}, \bibinfo{title}{{Global analysis of Sivers
  and Collins asymmetries within the TMD factorization}}
  (\bibinfo{year}{2024}), \eprint{2412.18324}.

\bibtype{Article}%
\bibitem{Yang:2024drd}
\bibinfo{author}{Ke Yang}, \bibinfo{author}{Tianbo Liu}, \bibinfo{author}{Peng
  Sun}, \bibinfo{author}{Yuxiang Zhao}, \bibinfo{author}{Bo-Qiang Ma}
  (\bibinfo{collaboration}{Transverse Nucleon Tomography}),
  \bibinfo{title}{{First Extraction of Transverse-Momentum Dependent Helicity
  Distributions}}, \bibinfo{journal}{Phys. Rev. Lett.} \bibinfo{volume}{134}
  (\bibinfo{number}{12}) (\bibinfo{year}{2025}) \bibinfo{pages}{121902},
  \bibinfo{doi}{\doi{10.1103/PhysRevLett.134.121902}}, \eprint{2409.08110}.

\bibtype{Article}%
\bibitem{Yang:2024bfz}
\bibinfo{author}{Ke Yang}, \bibinfo{author}{Tianbo Liu}, \bibinfo{author}{Peng
  Sun}, \bibinfo{author}{Yuxiang Zhao}, \bibinfo{author}{Bo-Qiang Ma},
  \bibinfo{title}{{Extraction of transhelicity worm-gear distributions and
  opportunities at the Electron-Ion Collider in China}},
  \bibinfo{journal}{Phys. Rev. D} \bibinfo{volume}{110} (\bibinfo{number}{3})
  (\bibinfo{year}{2024}) \bibinfo{pages}{034036},
  \bibinfo{doi}{\doi{10.1103/PhysRevD.110.034036}}, \eprint{2403.12795}.

\bibtype{Article}%
\bibitem{Bacchetta:2024yzl}
\bibinfo{author}{Alessandro Bacchetta}, \bibinfo{author}{Alessia Bongallino},
  \bibinfo{author}{Matteo Cerutti}, \bibinfo{author}{Marco Radici},
  \bibinfo{author}{Lorenzo Rossi} (\bibinfo{collaboration}{MAP
  (Multi-dimensional Analyses of Partonic distributions)}),
  \bibinfo{title}{{Exploring the Three-Dimensional Momentum Distribution of
  Longitudinally Polarized Quarks in the Proton}}, \bibinfo{journal}{Phys. Rev.
  Lett.} \bibinfo{volume}{134} (\bibinfo{number}{12}) (\bibinfo{year}{2025})
  \bibinfo{pages}{121901}, \bibinfo{doi}{\doi{10.1103/PhysRevLett.134.121901}},
  \eprint{2409.18078}.

\bibtype{Article}%
\bibitem{Nocera:2014gqa}
\bibinfo{author}{Emanuele~R. Nocera}, \bibinfo{author}{Richard~D. Ball},
  \bibinfo{author}{Stefano Forte}, \bibinfo{author}{Giovanni Ridolfi},
  \bibinfo{author}{Juan Rojo} (\bibinfo{collaboration}{NNPDF}),
  \bibinfo{title}{{A first unbiased global determination of polarized PDFs and
  their uncertainties}}, \bibinfo{journal}{Nucl. Phys.} \bibinfo{volume}{B887}
  (\bibinfo{year}{2014}) \bibinfo{pages}{276--308},
  \bibinfo{doi}{\doi{10.1016/j.nuclphysb.2014.08.008}}, \eprint{1406.5539}.

\bibtype{Article}%
\bibitem{Ethier:2020way}
\bibinfo{author}{Jacob~J. Ethier}, \bibinfo{author}{Emanuele~R. Nocera},
  \bibinfo{title}{{Parton Distributions in Nucleons and Nuclei}},
  \bibinfo{journal}{Ann. Rev. Nucl. Part. Sci.} \bibinfo{volume}{70}
  (\bibinfo{year}{2020}) \bibinfo{pages}{43--76},
  \bibinfo{doi}{\doi{10.1146/annurev-nucl-011720-042725}}, \eprint{2001.07722}.

\bibtype{Article}%
\bibitem{Bertone:2024taw}
\bibinfo{author}{Valerio Bertone}, \bibinfo{author}{Amedeo Chiefa},
  \bibinfo{author}{Emanuele~R. Nocera} (\bibinfo{collaboration}{MAP
  (Multi-dimensional Analyses of Partonic distributions)}),
  \bibinfo{title}{{Helicity-dependent parton distribution functions at
  next-to-next-to-leading order accuracy from inclusive and semi-inclusive
  deep-inelastic scattering data}}, \bibinfo{journal}{Phys. Lett. B}
  \bibinfo{volume}{865} (\bibinfo{year}{2025}) \bibinfo{pages}{139497},
  \bibinfo{doi}{\doi{10.1016/j.physletb.2025.139497}}, \eprint{2404.04712}.

\bibtype{Article}%
\bibitem{Borsa:2024mss}
\bibinfo{author}{Ignacio Borsa}, \bibinfo{author}{Marco Stratmann},
  \bibinfo{author}{Werner Vogelsang}, \bibinfo{author}{Daniel de Florian},
  \bibinfo{author}{Rodolfo Sassot}, \bibinfo{title}{{Next-to-Next-to-Leading
  Order Global Analysis of Polarized Parton Distribution Functions}},
  \bibinfo{journal}{Phys. Rev. Lett.} \bibinfo{volume}{133}
  (\bibinfo{number}{15}) (\bibinfo{year}{2024}) \bibinfo{pages}{151901},
  \bibinfo{doi}{\doi{10.1103/PhysRevLett.133.151901}}, \eprint{2407.11635}.

\bibtype{Article}%
\bibitem{Hunt-Smith:2024khs}
\bibinfo{author}{N.~T. Hunt-Smith}, \bibinfo{author}{C. Cocuzza},
  \bibinfo{author}{W. Melnitchouk}, \bibinfo{author}{N. Sato},
  \bibinfo{author}{A.~W. Thomas}, \bibinfo{author}{M.~J. White}
  (\bibinfo{collaboration}{JAM}), \bibinfo{title}{{New Data-Driven Constraints
  on the Sign of Gluon Polarization in the Proton}}, \bibinfo{journal}{Phys.
  Rev. Lett.} \bibinfo{volume}{133} (\bibinfo{number}{16})
  (\bibinfo{year}{2024}) \bibinfo{pages}{161901},
  \bibinfo{doi}{\doi{10.1103/PhysRevLett.133.161901}}, \eprint{2403.08117}.

\bibtype{Article}%
\bibitem{Cocuzza:2025qvf}
\bibinfo{author}{C. Cocuzza}, \bibinfo{author}{N.~T. Hunt-Smith},
  \bibinfo{author}{W. Melnitchouk}, \bibinfo{author}{N. Sato},
  \bibinfo{author}{A.~W. Thomas} (\bibinfo{collaboration}{JAM Collaboration
  (Spin PDF Analysis Group)}), \bibinfo{title}{{Global QCD analysis of spin
  PDFs in the proton with high-x and lattice constraints}},
  \bibinfo{journal}{Phys. Rev. D} \bibinfo{volume}{112} (\bibinfo{number}{11})
  (\bibinfo{year}{2025}) \bibinfo{pages}{114017},
  \bibinfo{doi}{\doi{10.1103/6fn9-1wqb}}, \eprint{2506.13616}.

\bibtype{Article}%
\bibitem{deFlorian:2024utd}
\bibinfo{author}{Daniel de Florian}, \bibinfo{author}{Stefano Forte},
  \bibinfo{author}{Werner Vogelsang}, \bibinfo{title}{{Higgs production at RHIC
  and the positivity of the gluon helicity distribution}},
  \bibinfo{journal}{Phys. Rev. D} \bibinfo{volume}{109} (\bibinfo{number}{7})
  (\bibinfo{year}{2024}) \bibinfo{pages}{074007},
  \bibinfo{doi}{\doi{10.1103/PhysRevD.109.074007}}, \eprint{2401.10814}.

\bibtype{Article}%
\bibitem{Jaffe:1991kp}
\bibinfo{author}{R.~L. Jaffe}, \bibinfo{author}{Xiang-Dong Ji},
  \bibinfo{title}{{Chiral odd parton distributions and polarized Drell-Yan}},
  \bibinfo{journal}{Phys. Rev. Lett.} \bibinfo{volume}{67}
  (\bibinfo{year}{1991}) \bibinfo{pages}{552--555}.

\bibtype{Article}%
\bibitem{Goldstein:1974ym}
\bibinfo{author}{Gary~R. Goldstein}, \bibinfo{author}{Michael~J. Moravcsik},
  \bibinfo{title}{{Optimally Simple Connection Between the Reaction Matrix and
  the Observables}}, \bibinfo{journal}{Annals Phys.} \bibinfo{volume}{98}
  (\bibinfo{year}{1976}) \bibinfo{pages}{128}.

\bibtype{Article}%
\bibitem{Herczeg:2001vk}
\bibinfo{author}{P. Herczeg}, \bibinfo{title}{{Beta decay beyond the standard
  model}}, \bibinfo{journal}{Prog. Part. Nucl. Phys.} \bibinfo{volume}{46}
  (\bibinfo{year}{2001}) \bibinfo{pages}{413--457},
  \bibinfo{doi}{\doi{10.1016/S0146-6410(01)00149-1}}.

\bibtype{Article}%
\bibitem{Erler:2004cx}
\bibinfo{author}{Jens Erler}, \bibinfo{author}{Michael~J. Ramsey-Musolf},
  \bibinfo{title}{{Low energy tests of the weak interaction}},
  \bibinfo{journal}{Prog. Part. Nucl. Phys.} \bibinfo{volume}{54}
  (\bibinfo{year}{2005}) \bibinfo{pages}{351--442},
  \bibinfo{doi}{\doi{10.1016/j.ppnp.2004.08.001}}, \eprint{hep-ph/0404291}.

\bibtype{Article}%
\bibitem{Cirigliano:2013xha}
\bibinfo{author}{Vincenzo Cirigliano}, \bibinfo{author}{Susan Gardner},
  \bibinfo{author}{Barry Holstein}, \bibinfo{title}{{Beta Decays and
  Non-Standard Interactions in the LHC Era}}, \bibinfo{journal}{Prog. Part.
  Nucl. Phys.} \bibinfo{volume}{71} (\bibinfo{year}{2013})
  \bibinfo{pages}{93--118}, \bibinfo{doi}{\doi{10.1016/j.ppnp.2013.03.005}},
  \eprint{1303.6953}.

\bibtype{Article}%
\bibitem{Courtoy:2015haa}
\bibinfo{author}{Aurore Courtoy}, \bibinfo{author}{Stefan Bae\ss{}ler},
  \bibinfo{author}{Mart\'\i{}n Gonz\'alez-Alonso}, \bibinfo{author}{Simonetta
  Liuti}, \bibinfo{title}{{Beyond-Standard-Model Tensor Interaction and Hadron
  Phenomenology}}, \bibinfo{journal}{Phys. Rev. Lett.} \bibinfo{volume}{115}
  (\bibinfo{year}{2015}) \bibinfo{pages}{162001}, \eprint{1503.06814}.

\bibtype{Article}%
\bibitem{Bhattacharya:2016zcn}
\bibinfo{author}{Tanmoy Bhattacharya}, \bibinfo{author}{Vincenzo Cirigliano},
  \bibinfo{author}{Saul Cohen}, \bibinfo{author}{Rajan Gupta},
  \bibinfo{author}{Huey-Wen Lin}, \bibinfo{author}{Boram Yoon},
  \bibinfo{title}{{Axial, Scalar and Tensor Charges of the Nucleon from
  2+1+1-flavor Lattice QCD}}, \bibinfo{journal}{Phys. Rev.}
  \bibinfo{volume}{D94} (\bibinfo{number}{5}) (\bibinfo{year}{2016})
  \bibinfo{pages}{054508}, \bibinfo{doi}{\doi{10.1103/PhysRevD.94.054508}},
  \eprint{1606.07049}.

\bibtype{Article}%
\bibitem{Yamanaka:2017mef}
\bibinfo{author}{N. Yamanaka}, \bibinfo{author}{B.~K. Sahoo},
  \bibinfo{author}{N. Yoshinaga}, \bibinfo{author}{T. Sato},
  \bibinfo{author}{K. Asahi}, \bibinfo{author}{B.~P. Das},
  \bibinfo{title}{{Probing exotic phenomena at the interface of nuclear and
  particle physics with the electric dipole moments of diamagnetic atoms: A
  unique window to hadronic and semi-leptonic CP violation}},
  \bibinfo{journal}{Eur. Phys. J. A} \bibinfo{volume}{53} (\bibinfo{number}{3})
  (\bibinfo{year}{2017}) \bibinfo{pages}{54}, \eprint{1703.01570}.

\bibtype{Article}%
\bibitem{Gonzalez-Alonso:2018omy}
\bibinfo{author}{Martin Gonz\'alez-Alonso}, \bibinfo{author}{Oscar
  Naviliat-Cuncic}, \bibinfo{author}{Nathal Severijns}, \bibinfo{title}{{New
  physics searches in nuclear and neutron $\beta$ decay}},
  \bibinfo{journal}{Prog. Part. Nucl. Phys.} \bibinfo{volume}{104}
  (\bibinfo{year}{2019}) \bibinfo{pages}{165--223}, \eprint{1803.08732}.

\bibtype{Article}%
\bibitem{Smail:2021hza}
\bibinfo{author}{R.~E. Smail}, \bibinfo{author}{Roger Horsley},
  \bibinfo{author}{Yoshifumi Nakamura}, \bibinfo{author}{Holger Perlt},
  \bibinfo{author}{Dirk Pleiter}, \bibinfo{author}{P.~E.~L. Rakow},
  \bibinfo{author}{Gerrit Schierholz}, \bibinfo{author}{Hinnerk Stuben},
  \bibinfo{author}{R.~D. Young}, \bibinfo{author}{James Zanotti},
  \bibinfo{title}{{Tensor Charges and their Impact on Physics Beyond the
  Standard Model}}, \bibinfo{journal}{PoS} \bibinfo{volume}{LATTICE2021}
  (\bibinfo{year}{2022}) \bibinfo{pages}{494},
  \bibinfo{doi}{\doi{10.22323/1.396.0494}}, \eprint{2112.05330}.

\bibtype{Article}%
\bibitem{Artru:1989zv}
\bibinfo{author}{Xavier Artru}, \bibinfo{author}{Mustapha Mekhfi},
  \bibinfo{title}{{Transversely Polarized Parton Densities, their Evolution and
  their Measurement}}, \bibinfo{journal}{Z. Phys.} \bibinfo{volume}{C45}
  (\bibinfo{year}{1990}) \bibinfo{pages}{669}.

\bibtype{Article}%
\bibitem{Soffer:1994ww}
\bibinfo{author}{Jacques Soffer}, \bibinfo{title}{{Positivity constraints for
  spin dependent parton distributions}}, \bibinfo{journal}{Phys. Rev. Lett.}
  \bibinfo{volume}{74} (\bibinfo{year}{1995}) \bibinfo{pages}{1292--1294},
  \eprint{hep-ph/9409254}.

\bibtype{Article}%
\bibitem{Barone:1997fh}
\bibinfo{author}{Vincenzo Barone}, \bibinfo{title}{{On the QCD evolution of the
  transversity distribution}}, \bibinfo{journal}{Phys. Lett.}
  \bibinfo{volume}{B409} (\bibinfo{year}{1997}) \bibinfo{pages}{499--502},
  \eprint{hep-ph/9703343}.

\bibtype{Article}%
\bibitem{Vogelsang:1997ak}
\bibinfo{author}{Werner Vogelsang}, \bibinfo{title}{{Next-to-leading order
  evolution of transversity distributions and Soffer's inequality}},
  \bibinfo{journal}{Phys. Rev.} \bibinfo{volume}{D57} (\bibinfo{year}{1998})
  \bibinfo{pages}{1886--1894}, \eprint{hep-ph/9706511}.

\bibtype{Article}%
\bibitem{Courtoy:2012ry}
\bibinfo{author}{Aurore Courtoy}, \bibinfo{author}{Alessandro Bacchetta},
  \bibinfo{author}{Marco Radici}, \bibinfo{author}{Andrea Bianconi},
  \bibinfo{title}{{First extraction of Interference Fragmentation Functions
  from $e^+e^-$ data}}, \bibinfo{journal}{Phys. Rev. D} \bibinfo{volume}{85}
  (\bibinfo{year}{2012}) \bibinfo{pages}{114023},
  \bibinfo{doi}{\doi{10.1103/PhysRevD.85.114023}}, \eprint{1202.0323}.

\bibtype{Article}%
\bibitem{Radici:2015mwa}
\bibinfo{author}{Marco Radici}, \bibinfo{author}{A. Courtoy},
  \bibinfo{author}{Alessandro Bacchetta}, \bibinfo{author}{Marco Guagnelli},
  \bibinfo{title}{{Improved extraction of valence transversity distributions
  from inclusive dihadron production}}, \bibinfo{journal}{JHEP}
  \bibinfo{volume}{05} (\bibinfo{year}{2015}) \bibinfo{pages}{123},
  \eprint{1503.03495}.

\bibtype{Article}%
\bibitem{Radici:2018iag}
\bibinfo{author}{Marco Radici}, \bibinfo{author}{Alessandro Bacchetta},
  \bibinfo{title}{{First Extraction of Transversity from a Global Analysis of
  Electron-Proton and Proton-Proton Data}}, \bibinfo{journal}{Phys. Rev. Lett.}
  \bibinfo{volume}{120} (\bibinfo{number}{19}) (\bibinfo{year}{2018})
  \bibinfo{pages}{192001}, \eprint{1802.05212}.

\bibtype{Article}%
\bibitem{Cocuzza:2023oam}
\bibinfo{author}{C. Cocuzza}, \bibinfo{author}{A. Metz}, \bibinfo{author}{D.
  Pitonyak}, \bibinfo{author}{A. Prokudin}, \bibinfo{author}{N. Sato},
  \bibinfo{author}{R. Seidl} (\bibinfo{collaboration}{JAM}),
  \bibinfo{title}{{Transversity Distributions and Tensor Charges of the
  Nucleon: Extraction from Dihadron Production and Their Universal Nature}},
  \bibinfo{journal}{Phys. Rev. Lett.} \bibinfo{volume}{132}
  (\bibinfo{number}{9}) (\bibinfo{year}{2024}) \bibinfo{pages}{091901},
  \bibinfo{doi}{\doi{10.1103/PhysRevLett.132.091901}}, \eprint{2306.12998}.

\bibtype{Article}%
\bibitem{Cocuzza:2023vqs}
\bibinfo{author}{C. Cocuzza}, \bibinfo{author}{A. Metz}, \bibinfo{author}{D.
  Pitonyak}, \bibinfo{author}{A. Prokudin}, \bibinfo{author}{N. Sato},
  \bibinfo{author}{R. Seidl} (\bibinfo{collaboration}{Jefferson Lab Angular
  Momentum (JAM)}), \bibinfo{title}{{First simultaneous global QCD analysis of
  dihadron fragmentation functions and transversity parton distribution
  functions}}, \bibinfo{journal}{Phys. Rev. D} \bibinfo{volume}{109}
  (\bibinfo{number}{3}) (\bibinfo{year}{2024}) \bibinfo{pages}{034024},
  \bibinfo{doi}{\doi{10.1103/PhysRevD.109.034024}}, \eprint{2308.14857}.

\bibtype{Article}%
\bibitem{Metz:2002iz}
\bibinfo{author}{A. Metz}, \bibinfo{title}{{Gluon-exchange in spin-dependent
  fragmentation}}, \bibinfo{journal}{Phys. Lett. B} \bibinfo{volume}{549}
  (\bibinfo{year}{2002}) \bibinfo{pages}{139--145},
  \bibinfo{doi}{\doi{10.1016/S0370-2693(02)02899-X}}, \eprint{hep-ph/0209054}.

\bibtype{Article}%
\bibitem{Collins:2004nx}
\bibinfo{author}{John~C. Collins}, \bibinfo{author}{Andreas Metz},
  \bibinfo{title}{{Universality of soft and collinear factors in
  hard-scattering factorization}}, \bibinfo{journal}{Phys. Rev. Lett.}
  \bibinfo{volume}{93} (\bibinfo{year}{2004}) \bibinfo{pages}{252001},
  \bibinfo{doi}{\doi{10.1103/PhysRevLett.93.252001}}, \eprint{hep-ph/0408249}.

\bibtype{Article}%
\bibitem{Yuan:2007nd}
\bibinfo{author}{Feng Yuan}, \bibinfo{title}{{Azimuthal asymmetric distribution
  of hadrons inside a jet at hadron collider}},
  \bibinfo{journal}{Phys.Rev.Lett.} \bibinfo{volume}{100}
  (\bibinfo{year}{2008}) \bibinfo{pages}{032003}, \eprint{0709.3272}.

\bibtype{Article}%
\bibitem{Metz:2012ct}
\bibinfo{author}{A. Metz}, \bibinfo{author}{D. Pitonyak},
  \bibinfo{title}{{Fragmentation contribution to the transverse single-spin
  asymmetry in proton-proton collisions}}, \bibinfo{journal}{Phys.Lett.}
  \bibinfo{volume}{B723} (\bibinfo{year}{2013}) \bibinfo{pages}{365--370},
  \eprint{1212.5037}.

\bibtype{Article}%
\bibitem{Kanazawa:2014dca}
\bibinfo{author}{Koichi Kanazawa}, \bibinfo{author}{Yuji Koike},
  \bibinfo{author}{Andreas Metz}, \bibinfo{author}{Daniel Pitonyak},
  \bibinfo{title}{{Towards an explanation of transverse single-spin asymmetries
  in proton-proton collisions: the role of fragmentation in collinear
  factorization}}, \bibinfo{journal}{Phys.Rev.} \bibinfo{volume}{D89}
  (\bibinfo{number}{11}) (\bibinfo{year}{2014}) \bibinfo{pages}{111501},
  \eprint{1404.1033}.

\bibtype{Article}%
\bibitem{Gamberg:2017gle}
\bibinfo{author}{Leonard Gamberg}, \bibinfo{author}{Zhong-Bo Kang},
  \bibinfo{author}{Daniel Pitonyak}, \bibinfo{author}{Alexei Prokudin},
  \bibinfo{title}{{Phenomenological constraints on $A_N$ in $p^\uparrow p\to
  \pi\, X$ from Lorentz invariance relations}}, \bibinfo{journal}{Phys. Lett.
  B} \bibinfo{volume}{770} (\bibinfo{year}{2017}) \bibinfo{pages}{242--251},
  \eprint{1701.09170}.

\bibtype{Article}%
\bibitem{Alexandrou:2019brg}
\bibinfo{author}{C. Alexandrou}, \bibinfo{author}{S. Bacchio},
  \bibinfo{author}{M. Constantinou}, \bibinfo{author}{J. Finkenrath},
  \bibinfo{author}{K. Hadjiyiannakou}, \bibinfo{author}{K. Jansen},
  \bibinfo{author}{G. Koutsou}, \bibinfo{author}{A. Vaquero Aviles-Casco},
  \bibinfo{title}{{Nucleon axial, tensor, and scalar charges and $\sigma$-terms
  in lattice QCD}}, \bibinfo{journal}{Phys. Rev. D} \bibinfo{volume}{102}
  (\bibinfo{number}{5}) (\bibinfo{year}{2020}) \bibinfo{pages}{054517},
  \eprint{1909.00485}.

\bibtype{Article}%
\bibitem{Gupta:2018lvp}
\bibinfo{author}{Rajan Gupta}, \bibinfo{author}{Boram Yoon},
  \bibinfo{author}{Tanmoy Bhattacharya}, \bibinfo{author}{Vincenzo Cirigliano},
  \bibinfo{author}{Yong-Chull Jang}, \bibinfo{author}{Huey-Wen Lin},
  \bibinfo{title}{{Flavor diagonal tensor charges of the nucleon from
  (2+1+1)-flavor lattice QCD}}, \bibinfo{journal}{Phys. Rev. D}
  \bibinfo{volume}{98} (\bibinfo{number}{9}) (\bibinfo{year}{2018})
  \bibinfo{pages}{091501}, \bibinfo{doi}{\doi{10.1103/PhysRevD.98.091501}},
  \eprint{1808.07597}.

\bibtype{Article}%
\bibitem{Gupta:2018qil}
\bibinfo{author}{Rajan Gupta}, \bibinfo{author}{Yong-Chull Jang},
  \bibinfo{author}{Boram Yoon}, \bibinfo{author}{Huey-Wen Lin},
  \bibinfo{author}{Vincenzo Cirigliano}, \bibinfo{author}{Tanmoy Bhattacharya},
  \bibinfo{title}{{Isovector Charges of the Nucleon from 2+1+1-flavor Lattice
  QCD}}, \bibinfo{journal}{Phys. Rev.} \bibinfo{volume}{D98}
  (\bibinfo{year}{2018}) \bibinfo{pages}{034503}, \eprint{1806.09006}.

\bibtype{Article}%
\bibitem{Schafer:1999kn}
\bibinfo{author}{A. Sch\"afer}, \bibinfo{author}{O.~V. Teryaev},
  \bibinfo{title}{{Sum rules for the T - odd fragmentation functions}},
  \bibinfo{journal}{Phys. Rev.} \bibinfo{volume}{D61} (\bibinfo{year}{2000})
  \bibinfo{pages}{077903}, \eprint{hep-ph/9908412}.

\bibtype{Article}%
\bibitem{Meissner:2010cc}
\bibinfo{author}{S. Meissner}, \bibinfo{author}{A. Metz}, \bibinfo{author}{D.
  Pitonyak}, \bibinfo{title}{{Momentum sum rules for fragmentation functions}},
  \bibinfo{journal}{Phys. Lett.} \bibinfo{volume}{B690} (\bibinfo{year}{2010})
  \bibinfo{pages}{296--303}, \eprint{1002.4393}.

\bibtype{Article}%
\bibitem{Burkardt:2002ks}
\bibinfo{author}{Matthias Burkardt}, \bibinfo{title}{{Impact parameter
  dependent parton distributions and transverse single spin asymmetries}},
  \bibinfo{journal}{Phys. Rev.} \bibinfo{volume}{D66} (\bibinfo{year}{2002})
  \bibinfo{pages}{114005}, \eprint{hep-ph/0209179}.

\bibtype{Article}%
\bibitem{Burkardt:2003uw}
\bibinfo{author}{Matthias Burkardt}, \bibinfo{title}{{Chromodynamic lensing and
  transverse single spin asymmetries}}, \bibinfo{journal}{Nucl. Phys.}
  \bibinfo{volume}{A735} (\bibinfo{year}{2004}) \bibinfo{pages}{185--199},
  \eprint{hep-ph/0302144}.

\bibtype{Article}%
\bibitem{Kang:2012em}
\bibinfo{author}{Zhong-Bo Kang}, \bibinfo{author}{Jian-Wei Qiu},
  \bibinfo{title}{{QCD evolution of naive-time-reversal-odd parton distribution
  functions}}, \bibinfo{journal}{Phys. Lett. B} \bibinfo{volume}{713}
  (\bibinfo{year}{2012}) \bibinfo{pages}{273--276},
  \bibinfo{doi}{\doi{10.1016/j.physletb.2012.06.021}}, \eprint{1205.1019}.

\bibtype{Article}%
\bibitem{Gautheron:2010wva}
\bibinfo{author}{F Gautheron}, et al. (\bibinfo{collaboration}{COMPASS}),
  \bibinfo{title}{{COMPASS-II Proposal}}  (\bibinfo{year}{2010}).

\bibtype{Article}%
\bibitem{Bradamante:2018ick}
\bibinfo{author}{Franco Bradamante} (\bibinfo{collaboration}{COMPASS}),
  \bibinfo{title}{{The future SIDIS measurement on transversely polarized
  deuterons by the COMPASS Collaboration}}, \bibinfo{journal}{PoS}
  \bibinfo{volume}{SPIN2018} (\bibinfo{year}{2018}) \bibinfo{pages}{045},
  \eprint{1812.07281}.

\bibtype{Article}%
\bibitem{Pobylitsa:2003ty}
\bibinfo{author}{P.~V. Pobylitsa}, \bibinfo{title}{{Transverse momentum
  dependent parton distributions in large $N_c$ QCD}}  (\bibinfo{year}{2003}),
  \eprint{hep-ph/0301236}.

\bibtype{Article}%
\bibitem{Burkardt:2004ur}
\bibinfo{author}{Matthias Burkardt}, \bibinfo{title}{{Sivers mechanism for
  gluons}}, \bibinfo{journal}{Phys. Rev.} \bibinfo{volume}{D69}
  (\bibinfo{year}{2004}) \bibinfo{pages}{091501}, \eprint{hep-ph/0402014}.

\bibtype{Article}%
\bibitem{Lorce:2015lna}
\bibinfo{author}{C\'edric Lorc\'e}, \bibinfo{title}{{The light-front
  gauge-invariant energy-momentum tensor}}, \bibinfo{journal}{JHEP}
  \bibinfo{volume}{08} (\bibinfo{year}{2015}) \bibinfo{pages}{045},
  \eprint{1502.06656}.

\bibtype{Article}%
\bibitem{Burkardt:2005hp}
\bibinfo{author}{Matthias Burkardt}, \bibinfo{title}{{Transverse deformation of
  parton distributions and transversity decomposition of angular momentum}},
  \bibinfo{journal}{Phys. Rev. D} \bibinfo{volume}{72} (\bibinfo{year}{2005})
  \bibinfo{pages}{094020}, \eprint{hep-ph/0505189}.

\bibtype{Article}%
\bibitem{Burkardt:2007xm}
\bibinfo{author}{Matthias Burkardt}, \bibinfo{author}{Brian Hannafious},
  \bibinfo{title}{{Are all Boer-Mulders functions alike?}},
  \bibinfo{journal}{Phys. Lett.} \bibinfo{volume}{B658} (\bibinfo{year}{2008})
  \bibinfo{pages}{130--137}, \eprint{0705.1573}.

\bibtype{Article}%
\bibitem{Bacchetta:2008xw}
\bibinfo{author}{Alessandro Bacchetta}, \bibinfo{author}{Daniel Boer},
  \bibinfo{author}{Markus Diehl}, \bibinfo{author}{Piet~J. Mulders},
  \bibinfo{title}{{Matches and mismatches in the descriptions of semi-inclusive
  processes at low and high transverse momentum}}, \bibinfo{journal}{JHEP}
  \bibinfo{volume}{08} (\bibinfo{year}{2008}) \bibinfo{pages}{023},
  \bibinfo{doi}{\doi{10.1088/1126-6708/2008/08/023}}, \eprint{0803.0227}.

\bibtype{Article}%
\bibitem{Liu:2021boj}
\bibinfo{author}{Xiaonan Liu}, \bibinfo{author}{Bo-Qiang Ma},
  \bibinfo{title}{{Boer{\textendash}Mulders function of the pion and
  pretzelosity distribution of the proton in the polarized pion-proton
  Drell{\textendash}Yan process at COMPASS}}, \bibinfo{journal}{Eur. Phys. J.
  C} \bibinfo{volume}{81} (\bibinfo{number}{7}) (\bibinfo{year}{2021})
  \bibinfo{pages}{635}, \bibinfo{doi}{\doi{10.1140/epjc/s10052-021-09457-2}},
  \eprint{2111.02766}.

\bibtype{Article}%
\bibitem{Boer:2011kf}
\bibinfo{author}{Daniel Boer}, \bibinfo{author}{Wilco~J. den Dunnen},
  \bibinfo{author}{Cristian Pisano}, \bibinfo{author}{Marc Schlegel},
  \bibinfo{author}{Werner Vogelsang}, \bibinfo{title}{{Linearly Polarized
  Gluons and the Higgs Transverse Momentum Distribution}},
  \bibinfo{journal}{Phys.Rev.Lett.} \bibinfo{volume}{108}
  (\bibinfo{year}{2012}) \bibinfo{pages}{032002}, \eprint{1109.1444}.

\bibtype{Article}%
\bibitem{Boer:2012bt}
\bibinfo{author}{Daniel Boer}, \bibinfo{author}{Cristian Pisano},
  \bibinfo{title}{{Polarized gluon studies with charmonium and bottomonium at
  LHCb and AFTER}}, \bibinfo{journal}{Phys. Rev.} \bibinfo{volume}{D86}
  (\bibinfo{year}{2012}) \bibinfo{pages}{094007}, \eprint{1208.3642}.

\bibtype{Article}%
\bibitem{Lansberg:2017tlc}
\bibinfo{author}{Jean-Philippe Lansberg}, \bibinfo{author}{Cristian Pisano},
  \bibinfo{author}{Marc Schlegel}, \bibinfo{title}{{Associated production of a
  dilepton and a $\Upsilon(J/\psi)$ at the LHC as a probe of gluon transverse
  momentum dependent distributions}}, \bibinfo{journal}{Nucl. Phys.}
  \bibinfo{volume}{B920} (\bibinfo{year}{2017}) \bibinfo{pages}{192--210},
  \eprint{1702.00305}.

\bibtype{Article}%
\bibitem{Sun:2011iw}
\bibinfo{author}{Peng Sun}, \bibinfo{author}{Bo-Wen Xiao},
  \bibinfo{author}{Feng Yuan}, \bibinfo{title}{{Gluon Distribution Functions
  and Higgs Boson Production at Moderate Transverse Momentum}},
  \bibinfo{journal}{Phys. Rev.} \bibinfo{volume}{D84} (\bibinfo{year}{2011})
  \bibinfo{pages}{094005}, \eprint{1109.1354}.

\bibtype{Article}%
\bibitem{Echevarria:2015uaa}
\bibinfo{author}{Miguel~G. Echevarria}, \bibinfo{author}{Tomas Kasemets},
  \bibinfo{author}{Piet~J. Mulders}, \bibinfo{author}{Cristian Pisano},
  \bibinfo{title}{{QCD evolution of (un)polarized gluon TMDPDFs and the Higgs
  $q_T$-distribution}}, \bibinfo{journal}{JHEP} \bibinfo{volume}{07}
  (\bibinfo{year}{2015}) \bibinfo{pages}{158},
  \bibinfo{doi}{\doi{10.1007/JHEP07(2015)158}}, \bibinfo{note}{[Erratum: JHEP
  05, 073 (2017)]}, \eprint{1502.05354}.

\bibtype{Article}%
\bibitem{Balazs:2006cc}
\bibinfo{author}{Csaba Balazs}, \bibinfo{author}{Edmond~L. Berger},
  \bibinfo{author}{Pavel~M. Nadolsky}, \bibinfo{author}{C.~P. Yuan},
  \bibinfo{title}{{All-orders resummation for diphoton production at hadron
  colliders}}, \bibinfo{journal}{Phys. Lett.} \bibinfo{volume}{B637}
  (\bibinfo{year}{2006}) \bibinfo{pages}{235--240}, \eprint{hep-ph/0603037}.

\bibtype{Article}%
\bibitem{Qiu:2011ai}
\bibinfo{author}{Jian-Wei Qiu}, \bibinfo{author}{Marc Schlegel},
  \bibinfo{author}{Werner Vogelsang}, \bibinfo{title}{{Probing Gluonic
  Spin-Orbit Correlations in Photon Pair Production}},
  \bibinfo{journal}{Phys.Rev.Lett.} \bibinfo{volume}{107}
  (\bibinfo{year}{2011}) \bibinfo{pages}{062001}, \eprint{1103.3861}.

\bibtype{Article}%
\bibitem{Ma:2012hh}
\bibinfo{author}{J.~P. Ma}, \bibinfo{author}{J.~X. Wang}, \bibinfo{author}{S.
  Zhao}, \bibinfo{title}{{Transverse momentum dependent factorization for
  quarkonium production at low transverse momentum}}, \bibinfo{journal}{Phys.
  Rev.} \bibinfo{volume}{D88} (\bibinfo{number}{1}) (\bibinfo{year}{2013})
  \bibinfo{pages}{014027}, \eprint{1211.7144}.

\bibtype{Article}%
\bibitem{Lansberg:2017dzg}
\bibinfo{author}{Jean-Philippe Lansberg}, \bibinfo{author}{Cristian Pisano},
  \bibinfo{author}{Florent Scarpa}, \bibinfo{author}{Marc Schlegel},
  \bibinfo{title}{{Pinning down the linearly-polarised gluons inside
  unpolarised protons using quarkonium-pair production at the LHC}},
  \bibinfo{journal}{Phys. Lett.} \bibinfo{volume}{B784} (\bibinfo{year}{2018})
  \bibinfo{pages}{217--222}, \bibinfo{note}{[Erratum: Phys.
  Lett.B791,420(2019)]}, \eprint{1710.01684}.

\bibtype{Article}%
\bibitem{Scarpa:2019fol}
\bibinfo{author}{Florent Scarpa}, \bibinfo{author}{Dani\"el Boer},
  \bibinfo{author}{Miguel~G. Echevarria}, \bibinfo{author}{Jean-Philippe
  Lansberg}, \bibinfo{author}{Cristian Pisano}, \bibinfo{author}{Marc
  Schlegel}, \bibinfo{title}{{Studies of gluon TMDs and their evolution using
  quarkonium-pair production at the LHC}}, \bibinfo{journal}{Eur. Phys. J. C}
  \bibinfo{volume}{80} (\bibinfo{number}{2}) (\bibinfo{year}{2020})
  \bibinfo{pages}{87}, \bibinfo{doi}{\doi{10.1140/epjc/s10052-020-7619-1}},
  \eprint{1909.05769}.

\bibtype{Article}%
\bibitem{Boer:2014tka}
\bibinfo{author}{Dani\"el Boer}, \bibinfo{author}{Wilco~J. den Dunnen},
  \bibinfo{title}{{TMD evolution and the Higgs transverse momentum
  distribution}}, \bibinfo{journal}{Nucl. Phys. B} \bibinfo{volume}{886}
  (\bibinfo{year}{2014}) \bibinfo{pages}{421--435}, \eprint{1404.6753}.

\bibtype{Article}%
\bibitem{Aaij:2011yc}
\bibinfo{author}{R. Aaij}, et al. (\bibinfo{collaboration}{LHCb}),
  \bibinfo{title}{{Observation of $J/\psi$ pair production in $pp$ collisions
  at $\sqrt{s}=7 TeV$}}, \bibinfo{journal}{Phys. Lett. B} \bibinfo{volume}{707}
  (\bibinfo{year}{2012}) \bibinfo{pages}{52--59}, \eprint{1109.0963}.

\bibtype{Article}%
\bibitem{Aaij:2016bqq}
\bibinfo{author}{Roel Aaij}, et al. (\bibinfo{collaboration}{LHCb}),
  \bibinfo{title}{{Measurement of the J/$\psi$ pair production cross-section in
  pp collisions at $ \sqrt{s}=13 $ TeV}}, \bibinfo{journal}{JHEP}
  \bibinfo{volume}{06} (\bibinfo{year}{2017}) \bibinfo{pages}{047},
  \bibinfo{note}{[Erratum: JHEP 10, 068 (2017)]}, \eprint{1612.07451}.

\bibtype{Article}%
\bibitem{Khachatryan:2014iia}
\bibinfo{author}{Vardan Khachatryan}, et al. (\bibinfo{collaboration}{CMS}),
  \bibinfo{title}{{Measurement of Prompt $J/\psi$ Pair Production in pp
  Collisions at $ \sqrt{s} $ = 7 Tev}}, \bibinfo{journal}{JHEP}
  \bibinfo{volume}{09} (\bibinfo{year}{2014}) \bibinfo{pages}{094},
  \eprint{1406.0484}.

\bibtype{Article}%
\bibitem{Aaboud:2016fzt}
\bibinfo{author}{Morad Aaboud}, et al. (\bibinfo{collaboration}{ATLAS}),
  \bibinfo{title}{{Measurement of the prompt J/ $\psi $ pair production
  cross-section in pp collisions at $\sqrt{s} = 8$ TeV with the ATLAS
  detector}}, \bibinfo{journal}{Eur. Phys. J. C} \bibinfo{volume}{77}
  (\bibinfo{number}{2}) (\bibinfo{year}{2017}) \bibinfo{pages}{76},
  \eprint{1612.02950}.

\bibtype{Article}%
\bibitem{Boer:2015vso}
\bibinfo{author}{Dani\"el Boer}, \bibinfo{author}{C\'edric Lorc\'e},
  \bibinfo{author}{Cristian Pisano}, \bibinfo{author}{Jian Zhou},
  \bibinfo{title}{{The gluon Sivers distribution: status and future
  prospects}}, \bibinfo{journal}{Adv. High Energy Phys.} \bibinfo{volume}{2015}
  (\bibinfo{year}{2015}) \bibinfo{pages}{371396}, \eprint{1504.04332}.

\bibtype{Article}%
\bibitem{Anedda:2026cox}
\bibinfo{author}{Simone Anedda}, \bibinfo{author}{Valerio Bertone},
  \bibinfo{author}{Giuseppe Bozzi}, \bibinfo{author}{Matteo Cerutti},
  \bibinfo{title}{{A first extraction of gluon TMDs from Higgs data at the
  LHC}}  (\bibinfo{year}{2026}), \eprint{2605.28216}.

\bibtype{Article}%
\bibitem{Boer:2010zf}
\bibinfo{author}{Daniel Boer}, \bibinfo{author}{Stanley~J. Brodsky},
  \bibinfo{author}{Piet~J. Mulders}, \bibinfo{author}{Cristian Pisano},
  \bibinfo{title}{{Direct Probes of Linearly Polarized Gluons inside
  Unpolarized Hadrons}}, \bibinfo{journal}{Phys.Rev.Lett.}
  \bibinfo{volume}{106} (\bibinfo{year}{2011}) \bibinfo{pages}{132001},
  \eprint{1011.4225}.

\bibtype{Article}%
\bibitem{Kang:2020xgk}
\bibinfo{author}{Zhong-Bo Kang}, \bibinfo{author}{Jared Reiten},
  \bibinfo{author}{Ding~Yu Shao}, \bibinfo{author}{John Terry},
  \bibinfo{title}{{QCD evolution of the gluon Sivers function in heavy flavor
  dijet production at the Electron-Ion Collider}}, \bibinfo{journal}{JHEP}
  \bibinfo{volume}{05} (\bibinfo{year}{2021}) \bibinfo{pages}{286},
  \eprint{2012.01756}.

\bibtype{Article}%
\bibitem{delCastillo:2020omr}
\bibinfo{author}{Rafael~F. del Castillo}, \bibinfo{author}{Miguel~G.
  Echevarria}, \bibinfo{author}{Yiannis Makris}, \bibinfo{author}{Ignazio
  Scimemi}, \bibinfo{title}{{TMD factorization for dijet and heavy-meson pair
  in DIS}}, \bibinfo{journal}{JHEP} \bibinfo{volume}{01} (\bibinfo{year}{2021})
  \bibinfo{pages}{088}, \eprint{2008.07531}.

\bibtype{Article}%
\bibitem{Zhang:2017uiz}
\bibinfo{author}{Guang-Peng Zhang}, \bibinfo{title}{{Back-to-back heavy quark
  pair production in Semi-inclusive DIS}}, \bibinfo{journal}{JHEP}
  \bibinfo{volume}{11} (\bibinfo{year}{2017}) \bibinfo{pages}{069},
  \eprint{1709.08970}.

\bibtype{Article}%
\bibitem{Zheng:2018ssm}
\bibinfo{author}{Liang Zheng}, \bibinfo{author}{E.~C. Aschenauer},
  \bibinfo{author}{J.~H. Lee}, \bibinfo{author}{Bo-Wen Xiao},
  \bibinfo{author}{Zhong-Bao Yin}, \bibinfo{title}{{Accessing the gluon Sivers
  function at a future electron-ion collider}}, \bibinfo{journal}{Phys. Rev. D}
  \bibinfo{volume}{98} (\bibinfo{number}{3}) (\bibinfo{year}{2018})
  \bibinfo{pages}{034011}, \eprint{1805.05290}.

\bibtype{Article}%
\bibitem{EuropeanMuon:1983wih}
\bibinfo{author}{J.~J. Aubert}, et al. (\bibinfo{collaboration}{European
  Muon}), \bibinfo{title}{{The ratio of the nucleon structure functions $F_2^N$
  for iron and deuterium}}, \bibinfo{journal}{Phys. Lett. B}
  \bibinfo{volume}{123} (\bibinfo{year}{1983}) \bibinfo{pages}{275--278}.

\bibtype{Article}%
\bibitem{Stirling:1993gc}
\bibinfo{author}{W.~J. Stirling}, \bibinfo{author}{M.~R. Whalley},
  \bibinfo{title}{{A Compilation of Drell-Yan cross-sections}},
  \bibinfo{journal}{J. Phys. G} \bibinfo{volume}{19} (\bibinfo{year}{1993})
  \bibinfo{pages}{D1--D102}.

\bibtype{Article}%
\bibitem{HERMES:2007plz}
\bibinfo{author}{A. Airapetian}, et al. (\bibinfo{collaboration}{HERMES}),
  \bibinfo{title}{{Hadronization in semi-inclusive deep-inelastic scattering on
  nuclei}}, \bibinfo{journal}{Nucl. Phys. B} \bibinfo{volume}{780}
  (\bibinfo{year}{2007}) \bibinfo{pages}{1--27}, \eprint{0704.3270}.

\bibtype{Inproceedings}%
\bibitem{Burkert:2008rj}
\bibinfo{author}{Volker~D. Burkert}, \bibinfo{title}{{CLAS12 and its initial
  Science Program at the Jefferson Lab Upgrade}}, in: \bibinfo{booktitle}{{CLAS
  12 RICH Detector Workshop}} \bibinfo{year}{2008}, \eprint{0810.4718}.

\bibtype{Article}%
\bibitem{CLAS:2021jhm}
\bibinfo{author}{S. Moran}, et al. (\bibinfo{collaboration}{CLAS}),
  \bibinfo{title}{{Measurement of charged-pion production in deep-inelastic
  scattering off nuclei with the CLAS detector}}, \bibinfo{journal}{Phys. Rev.
  C} \bibinfo{volume}{105} (\bibinfo{number}{1}) (\bibinfo{year}{2022})
  \bibinfo{pages}{015201}, \bibinfo{doi}{\doi{10.1103/PhysRevC.105.015201}},
  \eprint{2109.09951}.

\bibtype{Article}%
\bibitem{NuSea:1999egr}
\bibinfo{author}{M.~A. Vasilev}, et al. (\bibinfo{collaboration}{NuSea}),
  \bibinfo{title}{{Parton energy loss limits and shadowing in Drell-Yan dimuon
  production}}, \bibinfo{journal}{Phys. Rev. Lett.} \bibinfo{volume}{83}
  (\bibinfo{year}{1999}) \bibinfo{pages}{2304--2307}, \eprint{hep-ex/9906010}.

\bibtype{Article}%
\bibitem{Alde:1990im}
\bibinfo{author}{D.~M. Alde}, et al., \bibinfo{title}{{Nuclear dependence of
  dimuon production at 800 GeV. FNAL-772 experiment}}, \bibinfo{journal}{Phys.
  Rev. Lett.} \bibinfo{volume}{64} (\bibinfo{year}{1990})
  \bibinfo{pages}{2479--2482}.

\bibtype{Article}%
\bibitem{Leung:2018tql}
\bibinfo{author}{Yue~Hang Leung} (\bibinfo{collaboration}{PHENIX}),
  \bibinfo{title}{{PHENIX measurements of charm, bottom, and Drell-Yan via
  dimuons in p+p and p+Au collisions at $\sqrt{s_{\rm NN}}$ = 200 GeV}},
  \bibinfo{journal}{PoS} \bibinfo{volume}{HardProbes2018}
  (\bibinfo{year}{2018}) \bibinfo{pages}{160}.

\bibtype{Article}%
\bibitem{CMS:2015zlj}
\bibinfo{author}{Vardan Khachatryan}, et al. (\bibinfo{collaboration}{CMS}),
  \bibinfo{title}{{Study of Z boson production in pPb collisions at $\sqrt
  {s_{NN}} = 5.02$ TeV}}, \bibinfo{journal}{Phys. Lett. B}
  \bibinfo{volume}{759} (\bibinfo{year}{2016}) \bibinfo{pages}{36--57},
  \eprint{1512.06461}.

\bibtype{Article}%
\bibitem{ATLAS:2015mwq}
\bibinfo{author}{Georges Aad}, et al. (\bibinfo{collaboration}{ATLAS}),
  \bibinfo{title}{{$Z$ boson production in $p+$Pb collisions at
  $\sqrt{s_{NN}}=5.02$ TeV measured with the ATLAS detector}},
  \bibinfo{journal}{Phys. Rev. C} \bibinfo{volume}{92} (\bibinfo{number}{4})
  (\bibinfo{year}{2015}) \bibinfo{pages}{044915}, \eprint{1507.06232}.

\bibtype{Article}%
\bibitem{Alrashed:2021csd}
\bibinfo{author}{Mishary Alrashed}, \bibinfo{author}{Daniele Anderle},
  \bibinfo{author}{Zhong-Bo Kang}, \bibinfo{author}{John Terry},
  \bibinfo{author}{Hongxi Xing}, \bibinfo{title}{{Three-dimensional imaging in
  nuclei}}, \bibinfo{journal}{Phys. Rev. Lett.} \bibinfo{volume}{129}
  (\bibinfo{number}{24}) (\bibinfo{year}{2022}) \bibinfo{pages}{242001},
  \bibinfo{doi}{\doi{10.1103/PhysRevLett.129.242001}}, \eprint{2107.12401}.

\end{thebibliography*}

\end{document}